\documentclass[a4paper,11pt]{article}
\pdfoutput=1

\usepackage{jheppub}
\usepackage[T1]{fontenc}
\usepackage[utf8]{inputenc}
\usepackage{lmodern}
\usepackage{graphicx,array,booktabs}
\usepackage{caption}
\usepackage{enumitem}\setlist[itemize]{leftmargin=2.2em,labelsep=.6em,itemsep=2pt}

\numberwithin{equation}{section}
\newcommand{\SU}{\mathrm{SU}}\newcommand{\USp}{\mathrm{USp}}\newcommand{\U}{\mathrm{U}}
\newcommand{\At}{\tilde A}\newcommand{\Qt}{\tilde Q}
\newcommand{\Tr}{\mathrm{Tr}}\newcommand{\Pf}{\mathrm{Pf}}
\newcommand{\Ph}{\hat P}

\usepackage{tikz}
\usetikzlibrary{calc,decorations.markings,arrows.meta}
\definecolor{su}{RGB}{236,160,150}\definecolor{usp}{RGB}{185,209,232}
\tikzset{su/.style={circle,draw,fill=su,line width=.6pt,minimum size=9.5mm,inner sep=0pt,font=\footnotesize},
 usp/.style={circle,draw,fill=usp,line width=.6pt,minimum size=9.5mm,inner sep=0pt,font=\footnotesize},
 fl/.style={rectangle,draw,fill=white,line width=.6pt,minimum size=4.6mm,inner sep=1.5pt,font=\footnotesize},
 lb/.style={font=\footnotesize,inner sep=1.8pt},nm/.style={font=\scriptsize,inner sep=0pt},
 ln/.style={line width=.6pt},
 fw/.style={ln,decoration={markings,mark=at position .58 with {\arrow{Stealth[length=1.7mm]}}},postaction={decorate}},
 bw/.style={ln,decoration={markings,mark=at position .42 with {\arrowreversed{Stealth[length=1.7mm]}}},postaction={decorate}},
 mv/.style={-{Stealth[length=2.2mm]},line width=.7pt}}
\newcommand{\asy}[5]{\coordinate (tmp) at ($(#1)+(#2:11.5mm)$);\draw[#4] (#1)--(tmp);
 \draw[ln,fill=white] ($(tmp)+(-1.1mm,-2.2mm)$) rectangle ++(2.2mm,2.2mm);\draw[ln,fill=white] ($(tmp)+(-1.1mm,0)$) rectangle ++(2.2mm,2.2mm);
 \node[lb,#5=1.3mm] at (tmp) {#3};}

\newcommand{\W}[4]{\node[anchor=north,text width=#2,align=flush center,font=\footnotesize,inner sep=0pt] at (#1) {(#3)\\[3pt]#4};}

\newsavebox{\paperdiagramBox}
\newenvironment{paperdiagram}[1][]%
  {\def\paperdiagramwidth{#1}%
   \begin{lrbox}{\paperdiagramBox}\normalfont\normalsize\ignorespaces}%
  {\unskip\end{lrbox}%
   \setlength{\fboxsep}{2pt}%
   \sbox{\paperdiagramBox}{\colorbox{white}{\usebox{\paperdiagramBox}}}%
   \ifx\paperdiagramwidth\empty
     \raisebox{\depth}{\usebox{\paperdiagramBox}}%
   \else
     \resizebox{\paperdiagramwidth}{!}{\raisebox{\depth}{\usebox{\paperdiagramBox}}}%
   \fi}

\title{Global symmetry enhancements  with  antisymmetrics}
\author{Antonio Amariti}
\affiliation{INFN, Sezione di Milano, Via Celoria 16, I-20133 Milano, Italy}
\emailAdd{antonio.amariti@mi.infn.it}

\abstract{We study the global symmetry enhancement in 4d $\mathcal N=1$ $\SU(N)$ gauge theories with a conjugate pair of two-index antisymmetric tensors and four pairs of conjugate fundamentals. The enhancement originates from the self-dualities of these models.
We obtain such self-dualities by first finding dualities with symplectic gauge theories. These dualities are obtained through tensor deconfinement and they can be used to make the self-dualities of the original $\SU(N)$ theory manifest.
For $N=2n$ this gives a derivation of the self-dualities proposed in the literature, while for $N=2n+1$ we find a new one.
The self-dualities obtained along these lines give rise to the global symmetry enhancement after flipping some of the gauge invariant operators. For $N=2n$ our choices of the flippers lead to $D_6$ enhancement when $n$ is even and to $D_5\times A_1$ enhancement when $n$ is odd, while for $N=2n+1$ the global symmetry is enhanced to $A_7\times A_1$. The self-dualities and the global symmetry enhancement survive the 4d/3d reduction, generating effective dualities in presence of finite size effects from $S^1$.
Further real mass flows lead to a network of dualities among theories with (special) unitary and symplectic gauge groups.}
\begin{document}
\maketitle
\flushbottom

\section{Introduction}
\label{sec:intro}

The global symmetry of a 4d $\mathcal N=1$ gauge theory can be larger at the infrared fixed point than in the UV Lagrangian. 
In various examples the origin of this global symmetry enhancement is a self-duality, i.e. a duality between two theories with the same gauge group 
and the same charged matter, but with different charges and gauge singlets. 
Despite the fact that a self-duality is not in general  a symmetry,  the two dual theories can become identical when some of the gauge invariant operators are flipped.
In this case the duality acts as a symmetry at the fixed point. 

The combined action of this new symmetry with the ones of the original action generates the Weyl group of a larger global symmetry \cite{Dimofte:2012pd,Razamat:2017hda,Razamat:2017wsk,Razamat:2018gbu,Hwang:2020ddr}. 
In 4d $\mathcal{N}=1$ supersymmetric gauge theories a well known realization of such mechanism originates from $\USp(2n)$ with an antisymmetric and eight fundamentals \cite{Csaki:1996eu,Csaki:1997cu}, where the self-dualities are associated to the Weyl group of $E_7$ \cite{Rains:2005lkc,Spiridonov:2008zr,Spiridonov:2009za}. This structure is visible also in three dimensions, where the reduction of the model gives a large set of $\mathcal N=2$ dualities \cite{Benvenuti:2018tale,Amariti:2018wht}, that is organized by the parabolic subgroups of $W(E_7)$ (see \cite{vandeBult:thesis} for details).

In this paper we study the same mechanism of global symmetry enhancement for special unitary gauge groups, considering $\SU(N)$ with an antisymmetric flavor and four fundamental flavors\footnote{Here and in the following  a flavor for an $\SU(N)$ gauge group refers to a pair of fields in conjugate representations.}. 
Observe that when considering $\SU(2n)$ a vev for one of the antisymmetrics triggers a Higgs flow to the $\USp(2n)$ model with the  $E_7$ enhancement discussed above, and it motivates the search for a similar structure in our case.
Furthermore, self-dualities for some of the models considered here have been discussed in \cite{Csaki:1997cu,Spiridonov:2009za,Razamat:2017wsk,Razamat:2018gbu}. After flipping some of the gauge invariant operators, the enhancement of the global symmetry to $\mathrm{SO}(12)\times\SU(2)\times\U(1)^2$ for $\SU(4)$ was found in \cite{Razamat:2017wsk}, while an enhancement to $\mathrm{SO}(12)\times\U(1)^3$ was argued for generic $n>2$ in \cite{Razamat:2018gbu}. A derivation from more elementary dualities is however available only for $\SU(4)$ and for some of these self-dualities \cite{Amariti:2025zgj}. Such derivation is based on the deconfinement of the antisymmetrics \cite{Berkooz:1995km,Pouliot:1995me,Luty:1996cg} and more recently this technique has been applied in an iterative way to derive various ordinary dualities and generate new ones. This program has  started in \cite{Pasquetti:2019uop,Pasquetti:2019tix}, and many dualities with rank-two matter have been  then derived starting from more elementary ones \cite{Benvenuti:2020gvy,Bajeot:2022kwt,Bottini:2022vpy,Bajeot:2022lah}. The derivation for $\SU(4)$ however does not extend to $n>2$, because the ranks of the auxiliary gauge groups change under the duality and one cannot go back to $\SU(2n)$ along the same steps. On the other hand, a different self-duality, where the singlets are $16$ baryonic operators, was derived for both $N=2n$ and $N=2n+1$ in \cite{Amariti:2025zgj}. For $\SU(2n+1)$ this is the only one that is available in the literature, because the analog of the self-dualities of $\SU(2n)$ does not match the anomalies \cite{Csaki:1997cu}.

Here we follow a different strategy. The self-dualities that we want to derive relate fields that are in conjugate representations of $\SU(N)$, and for this reason they cannot be visible as symmetries in this description. We then look for a dual description with symplectic gauge groups, where these fields are in the same representation and can be permuted. For $\SU(2n)$ we find a quiver with gauge group $\USp(2n-2)\times\SU(2)$, while for $\SU(2n+1)$ we find $\USp(2n)$ with an antisymmetric and ten fundamentals. Both the dualities are derived for each $n$ by deconfining the antisymmetrics, and by using only Seiberg \cite{Seiberg:1994pq} and IP \cite{Intriligator:1995ne} duality. Along the derivation we also make contact with the quivers with two symplectic groups that were proposed in \cite{Bajeot:2022wmu} starting from dualities between 5d theories on a circle \cite{Hayashi:2015vhy,Zafrir:2018hkr}, and for $\SU(5)$ we recover the dual theory of \cite{Csaki:1997cu}.

The self-dualities are obtained from the symplectic duals, acting by permutation on their fields and then dualizing back to $\SU(2n)$ or $\SU(2n+1)$. The results are different in the two cases, and we discuss them separately.
In the $\SU(2n)$ case we derive the self-dualities proposed in \cite{Csaki:1997cu,Spiridonov:2009za,Razamat:2017wsk,Razamat:2018gbu}. One of them, together with the permutations of the flavors, generates the Weyl group of $D_6$. The enhancement of the global symmetry depends on the choice of the flippers and on the parity of $n$. For $n$ even we find $\mathrm{SO}(12)\times\U(1)^3$, with a further enhancement to $\mathrm{SO}(12)\times\SU(2)\times\U(1)^2$ for $\SU(4)$. For $n$ odd our choice of flippers leads instead to an enhancement to $\mathrm{SO}(10)\times\SU(2)\times\U(1)^3$.

On the other hand in the $\SU(2n+1)$ case we find a second self-duality, in addition to the one of \cite{Amariti:2025zgj}, which  mixes the two sets of flavors and modifies the charges of the antisymmetrics.
This is the main difference with respect to the case of $\SU(2n)$. By combining the two self-dualities with the permutations of the flavors we obtain $70$ theories with gauge group $\SU(2n+1)$. There is also a second difference. For $\SU(2n)$ the self-duality with $16$ baryonic singlets and the ones that generate $W(D_6)$ require different flippers, and they cannot become symmetries of the same theory. For $\SU(2n+1)$ instead there is a choice of the flippers that is compatible with both the self-dualities. They are then symmetries of the same fixed point, where the global symmetry is enhanced to $\SU(8)\times\SU(2)\times\U(1)$ for each $n$.

A further natural question regards the circle reduction of the self-dualities and the fate of the enhancement. One expects a rich structure, in analogy with the one found in \cite{Benvenuti:2018tale,Amariti:2018wht} for the $E_7$ case. We first compactify the dual theories on a circle, where the KK monopole generates a superpotential and the dualities are preserved \cite{Aharony:2013dha}. We then turn on real masses, that trigger in some cases a Higgs flow in the dual theory. In order to keep track of the monopole superpotentials we use the double scaling limit of \cite{Amariti:2015mirrors,Amariti:2024scaling}, where the real masses and the vevs of the Coulomb branch scale with the inverse radius. A real mass corresponds to a direction in the Cartan subalgebra of the global symmetry, and the 4d Weyl group acts on these directions. The elements that leave the chosen direction fixed give self-dualities of the 3d theory. They form a parabolic subgroup, whose Dynkin diagram is obtained by removing some of the nodes of the original one. The remaining elements of the Weyl group map the real mass to a different direction. The vacuum of the dual theory can then lie at a different point of the Coulomb branch, with a different unbroken gauge group. For $\SU(2n)$ the first flow is $W(D_6)\to W(A_5)$, and it relates $\SU(2n)$ with three flavors to $\mathrm S(\U(n)\times\U(n))$ with a pair of bifundamentals. For $\SU(2n+1)$ it is $W(A_7\times A_1)\to W(A_5\times A_1)$, and it relates $\SU(2n+1)$ with two fundamentals and four antifundamentals to $\USp(2n)$ with an antisymmetric and eight fundamentals and to $\mathrm S(\U(n+1)\times\U(n))$. In both cases the quivers with unitary gauge groups have linear monopole superpotentials \cite{Benini:2017dud,Amariti:2017monopole}. Also the pattern of the enhancements is similar to the one found in 4d. For $\SU(2n)$ the invariance of the partition function suggests an enhancement to $\SU(6)\times\U(1)^3$ for $n$ even and to $\SU(5)\times\U(1)^4$ for $n$ odd, while for $\SU(2n+1)$ the enhanced symmetry is $\SU(6)\times\SU(2)\times\U(1)^2$ for each $n$, and it is manifest in the symplectic theory. By turning on further real masses we finally obtain a rich network of dualities among theories with special unitary, unitary and symplectic gauge groups and Chern--Simons terms.

The paper is organized as follows. In section \ref{sec:model} we introduce the models and we review the known self-dualities. In section \ref{sec:duals} we derive the symplectic duals, that are used in sections \ref{sec:even} and \ref{sec:odd} to discuss the self-dualities and the enhancement of the global symmetry, first for $\SU(2n)$ and then for $\SU(2n+1)$. In section \ref{sec:3d} we study the reduction to 3d, and in section \ref{sec:conclusions} we conclude by pointing out some open questions. In appendix \ref{app:quiver} we derive a duality between symplectic quivers that is used in section \ref{sec:duals}, and in appendix \ref{app:identities} we give the 3d integral identities.

\section{The models and the known self-dualities}
\label{sec:model}

In this section we introduce the $\SU(N)$ models and review the self-dualities that have been proposed in the literature.

\subsection{$\SU(N)$ with an antisymmetric flavor and four fundamental flavors}
\label{sec:model-op}

\begin{figure}[tb]
\centering
\begingroup
\begin{paperdiagram}
\begin{tikzpicture}
\begin{scope}
\node[su] (g) at (0,0) {$2n$};\asy{g}{145}{$A$}{bw}{left}\asy{g}{35}{$\tilde A$}{fw}{right}
\node[fl] (q) at (-1.3,-1.9) {4};\node[fl] (t) at (1.3,-1.9) {4};
\draw[fw] (q)--node[lb,above left]{$Q$}(g);\draw[bw] (t)--node[lb,above right]{$\Qt$}(g);
\node[anchor=north,font=\footnotesize] at (0,-2.5) {(a)\ \ $W=0$};
\end{scope}
\draw[mv] (2.7,-.6)--(4.1,-.6);\draw[mv] (4.1,-.6)--(2.7,-.6);
\begin{scope}[shift={(6.9,0)}]
\node[su] (g) at (0,0) {$2n$};\asy{g}{145}{$A'$}{bw}{left}\asy{g}{35}{$\tilde A'$}{fw}{right}
\node[fl] (q) at (-1.3,-1.9) {4};\node[fl] (t) at (1.3,-1.9) {4};
\draw[bw] (q)--node[lb,above left]{$Q'$}(g);\draw[fw] (t)--node[lb,above right]{$\Qt'$}(g);
\draw[fw] (q)--node[lb,above]{$M_j$}(t);
\node[anchor=north,font=\footnotesize] at (0,-2.5) {(b)\ \ $W=\sum_{j=0}^{n-1}M_j\,\Qt'(\tilde A'A')^{n-1-j}Q'$};
\end{scope}
\end{tikzpicture}
\end{paperdiagram}%
\endgroup
\caption{(a) The electric theory. Circles are gauge groups and boxes are flavor groups. (b) The dual theory (i) of Table \ref{tab:known}, where the dual fields are denoted by a prime. The singlets $M_j$ connect the two flavor groups, and each term of the superpotential corresponds to a closed path in the quiver.}
\label{fig:selfdual}
\end{figure}
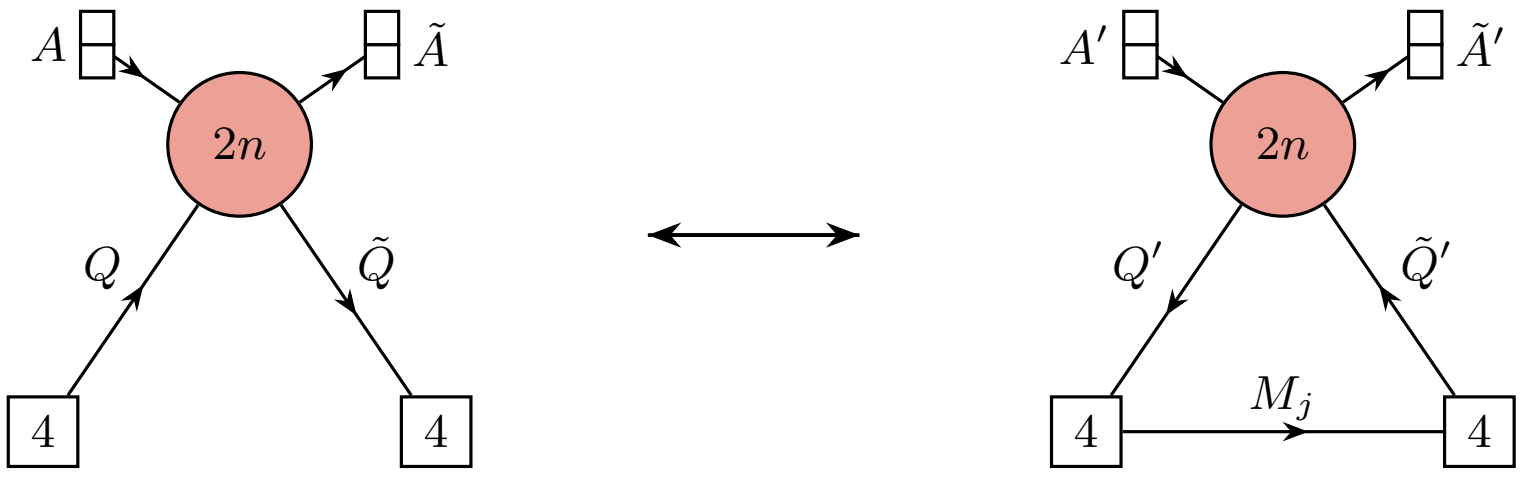

We consider 4d $\mathcal N=1$ $\SU(N)$ gauge theories with an antisymmetric $(A,\At)$ and four fundamental $(Q,\Qt)$ flavors, with vanishing superpotential (see Figure \ref{fig:selfdual}(a)). These theories are asymptotically free for any value of $N$, and their non-anomalous global symmetry is
\begin{equation}
\label{eq:symele}
\SU(4)_Q\times\SU(4)_T\times\U(1)_b\times\U(1)_x\times\U(1)_z\times\U(1)_R\,.
\end{equation}
Under the baryonic symmetry $\U(1)_b$ the fields $Q$ and $A$ have charges $1$ and $2$, and the conjugate fields have opposite charges. The symmetry $\U(1)_x$ acts with the same charges on $(Q,A)$ and on $(\Qt,\At)$, that are $(n-1,-2)$ for $\SU(2n)$ and $(2n-1,-4)$ for $\SU(2n+1)$. The symmetry $\U(1)_z$ acts with these charges on $(\Qt,\At)$, and with the opposite ones on $(Q,A)$. In the following we also make use of the symmetry $\U(1)_f\subset\SU(4)_Q\times\SU(4)_T$, that acts with charge $1$ on two of the $Q$ and two of the $\Qt$, and with charge $-1$ on the other flavors. The other  charges can be read from the quivers and from the superpotentials. For small $N$ the symmetry of the Lagrangian is larger than the one in \eqref{eq:symele}. Indeed for $N=3$ the model becomes SQCD with five flavors while for $N=4$ a combination of the abelian factors is enhanced to $\SU(2)$.

The gauge invariant operators are listed in Table \ref{tab:invariants}. In both cases $N=2n$ and $N=2n+1$ there are the mesons $M_j$, dressed by powers of $\At A$, and the operators $P_l$, that contain two quarks. The difference stays in the baryons, that are made only of $A$ and $Q$. We denote them by $B_k$, where $k$ is the power of $A$. The conjugate operators, where $A$ and $Q$ are exchanged with $\At$ and $\Qt$, are denoted by $\tilde P_l$ and $\tilde B_k$, and we omit them in the table.

\begin{table}[tb]
\centering\footnotesize\setlength{\tabcolsep}{3pt}\renewcommand{\arraystretch}{1.3}
\begin{tabular}[t]{@{}l|c|c|c@{}}
$\SU(2n)$ & range & rep. & $\#$\\\hline
$\Tr(A\At)^l$ & $1\le l\le n-1$ & $(\mathbf1,\mathbf1)$ & $n-1$\\
$M_j=\Qt(\At A)^jQ$ & $0\le j\le n-1$ & $(\mathbf4,\mathbf4)$ & $16n$\\
$P_l=\At(A\At)^lQ^2$ & $0\le l\le n-2$ & $(\mathbf6,\mathbf1)$ & $6(n-1)$\\
$B_n=\Pf A$ & & $(\mathbf1,\mathbf1)$ & $1$\\
$B_{n-1}=A^{n-1}Q^2$ & & $(\mathbf6,\mathbf1)$ & $6$\\
$B_{n-2}=A^{n-2}Q^4$ & & $(\mathbf1,\mathbf1)$ & $1$
\end{tabular}\hfill
\begin{tabular}[t]{@{}l|c|c|c@{}}
$\SU(2n+1)$ & range & rep. & $\#$\\\hline
$\Tr(A\At)^l$ & $1\le l\le n$ & $(\mathbf1,\mathbf1)$ & $n$\\
$M_j=\Qt(\At A)^jQ$ & $0\le j\le n-1$ & $(\mathbf4,\mathbf4)$ & $16n$\\
$P_l=\At(A\At)^lQ^2$ & $0\le l\le n-1$ & $(\mathbf6,\mathbf1)$ & $6n$\\
$B_n=A^nQ$ & & $(\mathbf4,\mathbf1)$ & $4$\\
$B_{n-1}=A^{n-1}Q^3$ & & $(\overline{\mathbf4},\mathbf1)$ & $4$
\end{tabular}
\caption{Gauge invariant operators of the two models, with their representations under $\SU(4)_Q\times\SU(4)_T$. The operator $B_{n-2}$ is present for $n\ge2$.}
\label{tab:invariants}
\end{table}

\subsection{The known self-dualities}
\label{sec:model-known}

Here we survey the various proposals that appeared in the literature for the self-dualities of the models considered above, by distinguishing the cases $N=2n$ and $N=2n+1$.

We begin with the case $N=2n$. For $n=1$ the model is $\SU(2)$ with eight fundamentals and two decoupled singlets. In this case the self-dualities are well known, and they are associated to the Weyl group of $E_7$ \cite{Rains:2005lkc,Spiridonov:2008zr,Dimofte:2012pd}. The known self-dualities for $n\geq2$ are summarized in Table \ref{tab:known}. For $n=2$ three self-dual theories were found in \cite{Csaki:1997cu}, where a generalization to arbitrary $n$ with singlets $M_j$, $P_l$ and $\tilde P_l$ was also discussed. For generic $n$ the field content of (i)--(iii) is the one given in \cite{Spiridonov:2009za}. In addition, two other self-dualities were discussed more recently in \cite{Razamat:2017wsk,Razamat:2018gbu,Amariti:2025zgj}. In each case the dual theory is $\SU(2n)$ with the same charged matter content, but the fields transform in a different way under the global symmetry. This is because some of the gauge invariant operators of the electric theory appear in the dual superpotential as singlets, flipping the dual operators with opposite charges. For instance, in (i) the dual quarks are in the conjugate representations of the two $\SU(4)$ groups. The singlets are the mesons $M_j$, that couple to the dual mesons as in Figure \ref{fig:selfdual}(b), while the baryons are mapped to themselves. In (ii) the two antisymmetrics are exchanged, together with the abelian charges of $Q$ and $\Qt$. The singlets are the operators $P_l$, $B_{n-1}$ and their conjugates, while the mesons $M_j$ are mapped to the dual mesons.

\begin{table}[tb]
\centering\small\renewcommand{\arraystretch}{1.35}
\setlength{\tabcolsep}{5pt}
\begin{tabular}{@{}c|l|l|c|l|l@{}}
 & dual fields & singlets & $\#$ & $n=2$ & generic $n$\\\hline
(i) & conjugate rep. of the two $\SU(4)$ & $M_j$ & $16n$ & \cite{Csaki:1997cu} & \cite{Spiridonov:2009za}\\
(ii) & $A$ and $\At$ exchanged & $P_l$, $\tilde P_l$, $B_{n-1}$, $\tilde B_{n-1}$ & $12n$ & \cite{Csaki:1997cu} & \cite{Spiridonov:2009za}\\
(iii) & (i) and (ii) together & $M_j$, $P_l$, $\tilde P_l$, $B_{n-1}$, $\tilde B_{n-1}$ & $28n$ & \cite{Csaki:1997cu} & \cite{Spiridonov:2009za}\\
(iv) & opposite charge under $\U(1)_f$ & the ones of (iii) with charge $\pm2$ & $12n$ & \cite{Razamat:2017wsk} & \cite{Razamat:2018gbu}\\
(v) & opposite charge under $\U(1)_b$ & $B_n$, $B_{n-1}$, $B_{n-2}$ and conjugates & $16$ & \cite{Amariti:2025zgj} & \cite{Amariti:2025zgj}
\end{tabular}
\caption{The self-dualities of $\SU(2n)$ in the literature. The singlets of (iv) are the operators with charge $\pm2$ under $\U(1)_f$.}
\label{tab:known}
\end{table}

There are various arguments in favor of the existence of such self-dualities. The self-dualities (i)--(iv) are supported by anomaly matching and operator mappings. The first three have also been formulated as conjectural identities between superconformal indices \cite{Spiridonov:2009za}, while the matching of the indices for (iv) was checked for $\SU(4)$ in \cite{Razamat:2017wsk}. A derivation from elementary dualities is available only in some cases. The self-duality (iv) is the one that is related to the enhancement of the global symmetry. By flipping some of the gauge invariant operators one can find a theory that is mapped to itself by this self-duality. This mechanism gives the enhancement to $\mathrm{SO}(12)\times\SU(2)\times\U(1)^2$ for $\SU(4)$ \cite{Razamat:2017wsk} and was argued to lead to $\mathrm{SO}(12)\times\U(1)^3$ for generic $n>2$ \cite{Razamat:2018gbu}. The self-duality (v) is of a different type, because it modifies the charges of the antisymmetrics without exchanging them, and it was derived in \cite{Amariti:2025zgj} for each $n$.

In the same paper the first three cases were derived for $n=2$, by deconfining the antisymmetrics \cite{Berkooz:1995km,Pouliot:1995me,Luty:1996cg} through two auxiliary symplectic gauge groups. For $\SU(4)$ these groups are $\USp(2)$ with eight fundamentals, that are mapped to $\USp(2)$ by IP duality, and one can go back to $\SU(4)$ along the same steps. For $n>2$ instead the ranks of the symplectic groups change under the duality, and this strategy does not apply. As we will see below, the crucial aspect of our analysis, that allows us to overcome this obstruction, consists of using the same elementary dualities with a different aim. Indeed we do not try to return to $\SU(2n)$, but we look for a description where the self-dualities are manifest symmetries.

We now turn to the case $N=2n+1$, where much less is known. For $n=1$ the model is $\SU(3)$ SQCD with five flavors, that is dual to $\SU(2)$ with five flavors \cite{Seiberg:1994pq}, and for $n=2$ a dual theory with gauge group $\USp(4)$, an antisymmetric and ten fundamentals was found in \cite{Csaki:1997cu}. A dual description of $\SU(2n+1)$ with gauge group $\SU(2n+2)$ was also obtained in \cite{Csaki:1997cu} by Higgsing the electric side of the self-duality of $\SU(2n+2)$. One could try to construct the analog of (i), but the anomalies do not match \cite{Csaki:1997cu}. A solution of this problem was announced in \cite{Spiridonov:2009za}, but to our knowledge it has not been published. For generic $n$ the only self-duality that is available in the literature is then the analog of (v), where the dual fields have opposite baryonic charge and the singlets are the $16$ baryons $B_n$, $B_{n-1}$, $\tilde B_n$ and $\tilde B_{n-1}$ \cite{Amariti:2025zgj}. Below we derive a second self-duality for generic $n$. Together with the one of \cite{Amariti:2025zgj} and with the permutations of the flavors, it generates the Weyl group of $\SU(8)\times\SU(2)$.

Finally, for generic $N$ there are also two dual quivers with two symplectic gauge groups, that were proposed in \cite{Bajeot:2022wmu} starting from dualities between 5d theories on a circle \cite{Hayashi:2015vhy,Zafrir:2018hkr}. As we will see, they are closely related to the dual theories that we derive in the next section.

\section{The symplectic duals}
\label{sec:duals}

Some of the self-dualities  summarized above mix the charges of $Q$ with the ones of $\Qt$. In $\SU(N)$ these fields are in conjugate representations, and a symmetry that exchanges them cannot be manifest. In this section we derive dual theories with symplectic gauge groups, where the fields that correspond to $Q$ and $\Qt$ are in the same representation and this obstruction is absent. The dual gauge groups obtained here are $\USp(2n-2)\times\SU(2)$ for $\SU(2n)$ and $\USp(2n)$ for $\SU(2n+1)$ and they are obtained through tensor deconfinement and sequential dualities.
\subsection{Tensor deconfinement}
\label{sec:deconf}

We start our analysis by deconfining each antisymmetric, trading it for a symplectic gauge group \cite{Berkooz:1995km,Pouliot:1995me,Luty:1996cg}. In the recent past the sequential application of this procedure has allowed to prove many exact results, first in 3d \cite{Pasquetti:2019uop,Pasquetti:2019tix,Benvenuti:2020gvy} and then in 4d \cite{Bajeot:2022kwt,Bottini:2022vpy,Bajeot:2022lah}. Here we use a version of this procedure where some of the fundamentals are composite as well, as in \cite{Bajeot:2022kwt,Bottini:2022vpy}.

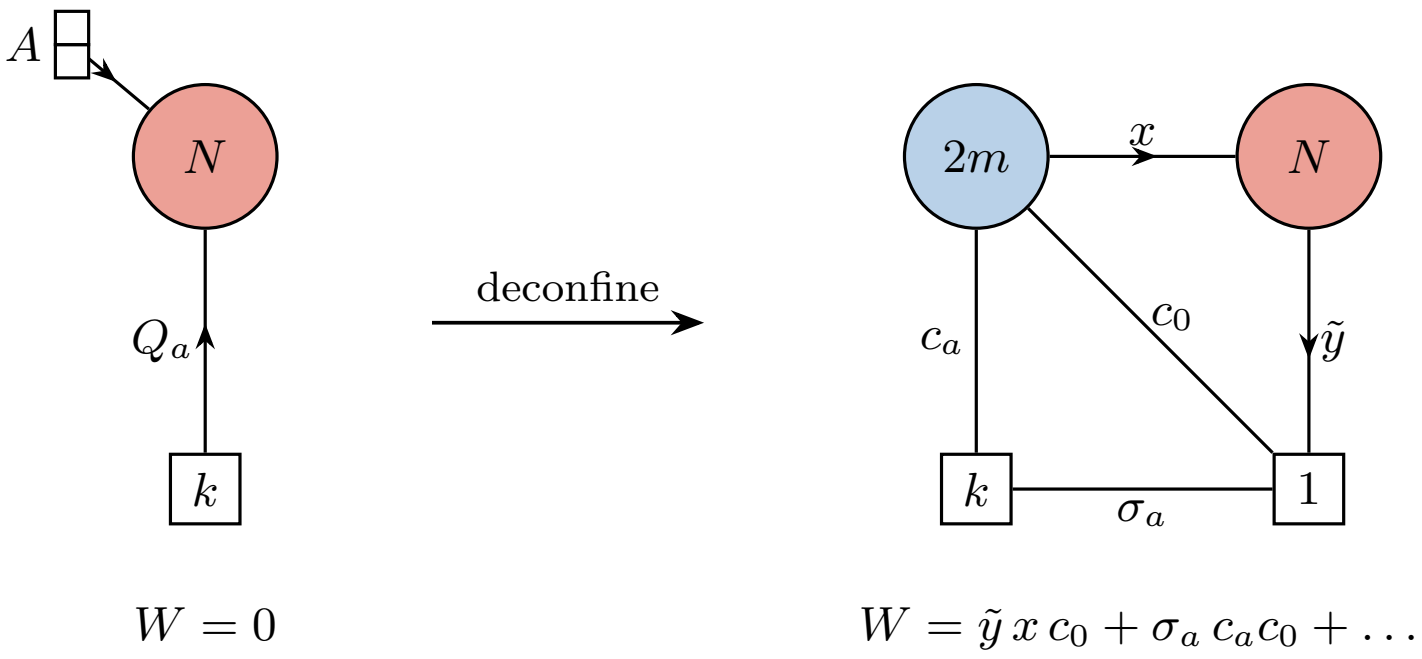
\begin{figure}[tb]
\centering
\begingroup
\begin{paperdiagram}
\begin{tikzpicture}
\node[su] (h) at (0,0) {$N$};\asy{h}{140}{$A$}{bw}{left}\node[fl] (q) at (0,-2.2) {$k$};\draw[fw] (q)--node[lb,left]{$Q_a$}(h);
\node[anchor=north,font=\footnotesize] at (0,-2.85) {$W=0$};
\draw[mv] (1.5,-1.1)--node[above,font=\scriptsize]{deconfine}(3.3,-1.1);
\begin{scope}[shift={(5.1,0)}]
\node[usp] (u) at (0,0) {$2m$};\node[su] (g) at (2.2,0) {$N$};\draw[fw] (u)--node[lb,above]{$x$}(g);
\node[fl] (c) at (0,-2.2) {$k$};\node[fl] (y) at (2.2,-2.2) {1};
\draw[ln] (c)--node[lb,left]{$c_a$}(u);\draw[ln] (y)--node[lb,above right=-2pt]{$c_0$}(u);\draw[bw] (y)--node[lb,right]{$\tilde y$}(g);\draw[ln] (c)--node[lb,below]{$\sigma_a$}(y);
\node[anchor=north,font=\footnotesize] at (1.1,-2.85) {$W=\tilde y\,x\,c_0+\sigma_a\,c_a c_0+\dots$};
\end{scope}
\end{tikzpicture}
\end{paperdiagram}%
\endgroup
\caption{Deconfinement of $A$ and of $k$ fundamentals of $\SU(N)$. Red circles are special unitary groups, and blue circles are symplectic groups. There is one box for each flavor group, so that the cubic terms of the superpotential correspond to the triangles. For $k=2$ there is one more singlet, that flips $c_1c_2$.}
\label{fig:deconf}
\end{figure}

We deconfine an antisymmetric as in the quiver in Figure \ref{fig:deconf}, where the group $\USp(2m)$ has $2m+4$ fundamentals, denoted in the figure as $x$, $c_{a=1,\dots,k}$ and $c_0$. The number of fundamentals fixes $m$ in terms of $N$ and $k$, and we choose
\begin{equation}
\label{eq:mk}
\SU(2n):\quad m=n-1\,,\ k=1\,,\qquad\qquad\SU(2n+1):\quad m=n\,,\ k=2\,.
\end{equation}
The singlets $\sigma_a$ flip the mesons $c_a c_0$. For $k=2$ an additional singlet flips $c_1c_2$. With this matter content the symplectic group confines. The mesons $x\,c_0$ are massive with $\tilde y$, and the flipped mesons are massive with their flippers. After confining the symplectic node we are  left with the original model, where $A=xx$, the $k$ fundamentals $Q_a$ correspond to $x\,c_a$ and the superpotential is vanishing. The conjugate field $\At$ is deconfined in the same way, by a second symplectic group with fields $\tilde x$, $\tilde c_a$, $\tilde c_0$, $y$ and $\tilde\sigma_a$. In this way $k$ of the four flavors are composite, and they are recovered when the symplectic nodes confine, while the other $4-k$ are elementary.

\begin{figure}[tb]
\centering
\begingroup
\begin{paperdiagram}
\begin{tikzpicture}
\node[usp] (l) at (-1.5,0) {$2m$};\node[usp] (r) at (1.5,0) {$2m$};\node[fl] (s) at (0,-1.7) {2};
\draw[ln] (l)--node[lb,above]{$\varphi$}(r);\draw[ln] (l)--node[lb,below left=-1pt]{$\chi_L$}(s);\draw[ln] (r)--node[lb,below right=-1pt]{$\chi_R$}(s);
\node[fl] (a) at (-3.2,0) {4};\node[fl] (b) at (3.2,0) {4};\draw[ln] (a)--node[lb,above]{$q_L$}(l);\draw[ln] (b)--node[lb,above]{$q_R$}(r);
\node[anchor=north,font=\footnotesize] at (0,-2.2) {$W=\varphi\,\chi_L\,\chi_R$};
\draw[mv] (4.2,-.5)--(5.5,-.5);\draw[mv] (5.5,-.5)--(4.2,-.5);
\begin{scope}[shift={(8.2,0)}]
\node[usp] (u) at (0,0) {$2m$};\asy{u}{90}{$X$}{ln}{right}
\node[fl] (a) at (-1.7,0) {4};\node[fl] (b) at (1.7,0) {4};\node[fl] (s) at (0,-1.7) {2};
\draw[ln] (a)--node[lb,above]{$p_L$}(u);\draw[ln] (b)--node[lb,above]{$p_R$}(u);\draw[ln] (s)--node[lb,right]{$\Ph$}(u);
\node[anchor=north,font=\footnotesize] at (0,-2.2) {$W=\Ph X\Ph+\dots$};
\end{scope}
\end{tikzpicture}
\end{paperdiagram}%
\endgroup
\caption{The duality for the quiver with two symplectic groups. The dots are the terms with the singlets in \eqref{eq:WTS}.}
\label{fig:aux}
\end{figure}
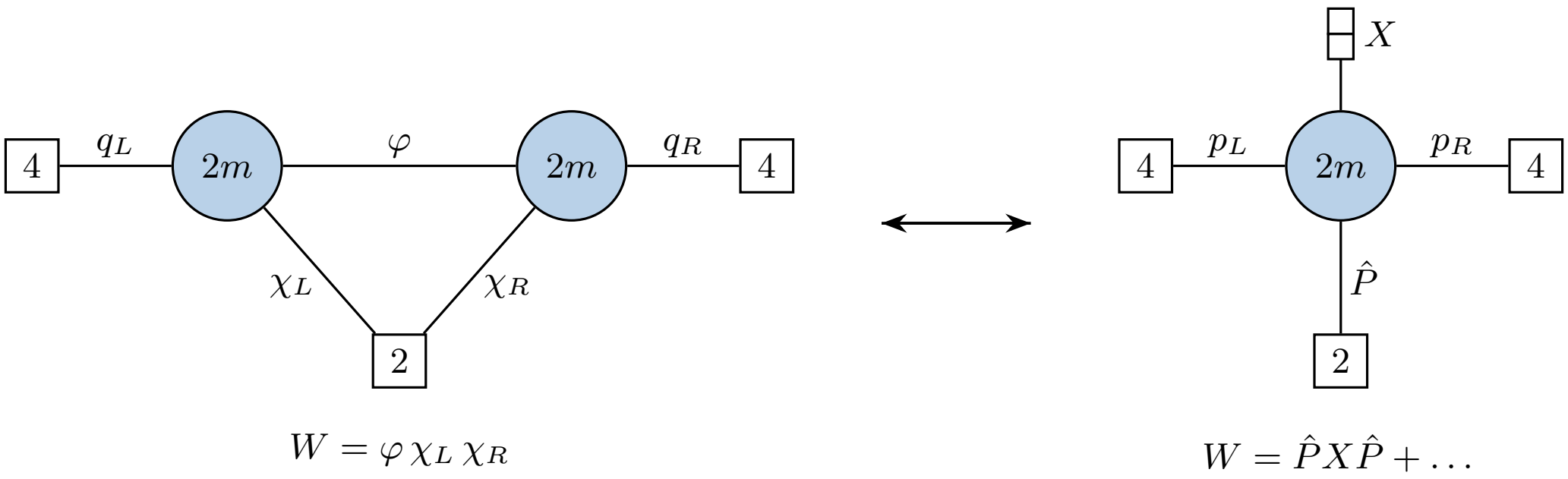

After the deconfinement of the antisymmetrics the unitary node has only fundamentals and antifundamentals, and we can apply Seiberg duality to it. There are $2n+2$ flavors for $\SU(2n)$ and $2n+3$ for $\SU(2n+1)$, and in both cases the dual gauge group is $\SU(2)$. The bifundamentals combine into a meson $\varphi$ that connects the two symplectic groups, and the dual quarks connect each of these symplectic nodes to the Seiberg dual  $\SU(2)$ node. We now need a duality that acts on the two symplectic nodes together. The $\SU(2)$ node is a spectator in this step, and we first discuss the duality where we treat this $\SU(2)$ node as a flavor symmetry, as in Figure \ref{fig:aux}. In the next subsections we apply it to the full quivers, where $\SU(2)$ is gauged.

The first theory has gauge group $\USp(2m)_L\times\USp(2m)_R$ and
\begin{equation}
\label{eq:WQ}
W=\varphi\,\chi_L\,\chi_R\,.
\end{equation}
The dual theory has a single gauge group $\USp(2m)$, with an antisymmetric $X$, that includes the trace, and
\begin{equation}
\label{eq:WTS}
W=\Ph X\Ph+\sum_{j=0}^{m-1}\Big(S_L^{(j)}\,p_LX^{m-1-j}p_L+S_R^{(j)}\,p_RX^{m-1-j}p_R\Big)\,,
\end{equation}
where the indices are contracted with the invariant tensors of the two $\SU(4)$ groups that rotate $q_L$ and $q_R$. The operators of the two theories are mapped as
\begin{equation}
\label{eq:mapQ}
\begin{gathered}
S_L^{(j)}=q_L(\varphi\varphi)^jq_L\,,\qquad S_R^{(j)}=q_R(\varphi\varphi)^jq_R\,,\qquad q_L\,\varphi(\varphi\varphi)^jq_R\leftrightarrow p_LX^jp_R\,,\\
q_L\,\chi_L\leftrightarrow\Ph\,p_L\,,\qquad q_R\,\chi_R\leftrightarrow\Ph\,p_R\,,\qquad\Tr(\varphi\varphi)^j\leftrightarrow\Tr X^j\,.
\end{gathered}
\end{equation}
In the first theory the fields $q_L$ and $q_R$ are charged under different gauge groups. In the dual theory instead the eight fundamentals $(p_L,p_R)$ are equivalent, and this is the origin of the hidden symmetries that we discuss below. This duality can be obtained from the star-triangle duality of \cite{Pasquetti:2019hxf}, where strongly coupled theories play the role of the bifundamentals. The integral identity associated to the star-triangle duality was proven in \cite{Rains:2014kernel}, and a field theory derivation, by induction on the rank and by using IP duality, was given in \cite{Benvenuti:2024kfz}. In appendix \ref{app:quiver} we apply an analogous strategy to the quiver of Figure \ref{fig:aux}, and we derive the duality directly for each $m$. We now use it to derive the duals of $\SU(2n)$ and of $\SU(2n+1)$.

\subsection{$\SU(2n)$}
\label{sec:even-duality}

\begin{figure}[!t]
\centering
\begingroup
\begin{paperdiagram}[\textwidth]
\begin{tikzpicture}
\begin{scope}
\node[usp] (l) at (-2.8,0) {$2n{-}2$};\node[su] (g) at (0,0) {$2n$};\node[usp] (r) at (2.8,0) {$2n{-}2$};
\draw[fw] (l)--node[lb,above]{$x$}(g);\draw[fw] (g)--node[lb,above]{$\tilde x$}(r);
\node[fl] (q) at (-.9,1.6) {3};\node[fl] (t) at (.9,1.6) {3};\draw[fw] (q)--node[lb,left]{$Q$}(g);\draw[bw] (t)--node[lb,right]{$\Qt$}(g);
\node[fl] (c) at (-3.4,-1.9) {1};\node[fl] (cy) at (-1.4,-1.9) {1};\node[fl] (d) at (3.4,-1.9) {1};\node[fl] (dy) at (1.4,-1.9) {1};
\draw[ln] (c)--node[lb,left]{$c_1$}(l);\draw[ln] (cy)--node[lb,left]{$c_0$}(l);\draw[bw] (cy)--node[lb,left=1pt]{$\tilde y$}(g);\draw[ln] (c)--node[lb,below]{$\sigma$}(cy);
\draw[ln] (d)--node[lb,right]{$\tilde c_1$}(r);\draw[ln] (dy)--node[lb,right]{$\tilde c_0$}(r);\draw[fw] (dy)--node[lb,right=1pt]{$y$}(g);\draw[ln] (d)--node[lb,below]{$\tilde\sigma$}(dy);
\W{0,-2.6}{7.4cm}{a}{$W=\tilde y\,x\,c_0+y\,\tilde x\,\tilde c_0+\sigma\,c_1c_0+\tilde\sigma\,\tilde c_1\tilde c_0$}
\end{scope}
\draw[mv] (3.7,0)--node[above,font=\scriptsize]{Seiberg}(5.1,0);
\begin{scope}[shift={(8.9,1)}]
\node[usp] (l) at (-1.7,0) {$2n{-}2$};\node[usp] (r) at (1.7,0) {$2n{-}2$};\node[usp] (s) at (0,-1.9) {2};
\draw[ln] (l)--node[lb,above]{$\varphi$}(r);\draw[ln] (l)--node[lb,above right=-2pt]{$\chi$}(s);\draw[ln] (r)--node[lb,above left=-2pt]{$\tilde\chi$}(s);
\node[fl] (c) at (-1.8,-1.9) {1};\node[fl] (d) at (1.8,-1.9) {1};\node[fl] (t) at (-3.2,-3.2) {3};\node[fl] (q) at (3.2,-3.2) {3};
\draw[ln] (c)--node[lb,right=-1pt,pos=.6]{$c_1$}(l);\draw[ln] (c)--node[lb,below,pos=.42]{$\tilde e$}(s);\draw[ln] (d)--node[lb,left=-1pt,pos=.6]{$\tilde c_1$}(r);\draw[ln] (d)--node[lb,below,pos=.42]{$e$}(s);
\draw[ln] (t)--node[lb,left]{$\tilde\eta$}(l);\draw[ln] (t)--node[lb,below right=-1pt]{$\tilde d$}(s);\draw[ln] (q)--node[lb,right]{$\eta$}(r);\draw[ln] (q)--node[lb,below left=-1pt]{$d$}(s);
\draw[ln] (t)--node[lb,below]{$M$}(q);
\W{0,-3.85}{8.6cm}{b}{$W=\varphi\,\chi\,\tilde\chi+\eta\,d\,\tilde\chi+\tilde\eta\,\tilde d\,\chi+\sigma\,c_1\chi\,\tilde e+\tilde\sigma\,\tilde c_1\tilde\chi\,e+M\,d\,\tilde d+\dots$}
\end{scope}
\draw[mv] (7.2,-4.55)--node[above left=-2pt,font=\scriptsize]{Figure 3}(5.6,-5.7);
\begin{scope}[shift={(3,-5.3)}]
\node[usp] (u) at (0,0) {$2n{-}2$};\node[usp] (s) at (0,-2.4) {2};\asy{u}{90}{$X$}{ln}{right}\draw[ln] (u)--node[lb,right=-1pt]{$\Ph$}(s);
\node[fl] (c) at (-1.5,-1.2) {1};\node[fl] (d) at (1.5,-1.2) {1};\node[fl] (t) at (-3.3,-1.2) {3};\node[fl] (q) at (3.3,-1.2) {3};
\draw[ln] (c)--node[lb,right=-1pt,pos=.35]{$\tilde w$}(u);\draw[ln] (c)--node[lb,right=-1pt,pos=.35]{$\tilde e$}(s);\draw[ln] (d)--node[lb,left=-1pt,pos=.35]{$w$}(u);\draw[ln] (d)--node[lb,left=-1pt,pos=.35]{$e$}(s);
\draw[ln] (t)--node[lb,above]{$\tilde p$}(u);\draw[ln] (t)--node[lb,below]{$\tilde d$}(s);\draw[ln] (q)--node[lb,above]{$p$}(u);\draw[ln] (q)--node[lb,below]{$d$}(s);
\W{0,-3.2}{9cm}{c}{$W=\Ph X\Ph+p\,\Ph\,d+\tilde p\,\Ph\,\tilde d+\sigma\,\tilde w\,\Ph\,\tilde e+\tilde\sigma\,w\,\Ph\,e+\dots$}
\end{scope}
\end{tikzpicture}
\end{paperdiagram}%
\endgroup
\caption{Derivation of the dual of $\SU(2n)$. The dots are the terms with the singlets discussed in the text.}
\label{fig:even}
\end{figure}
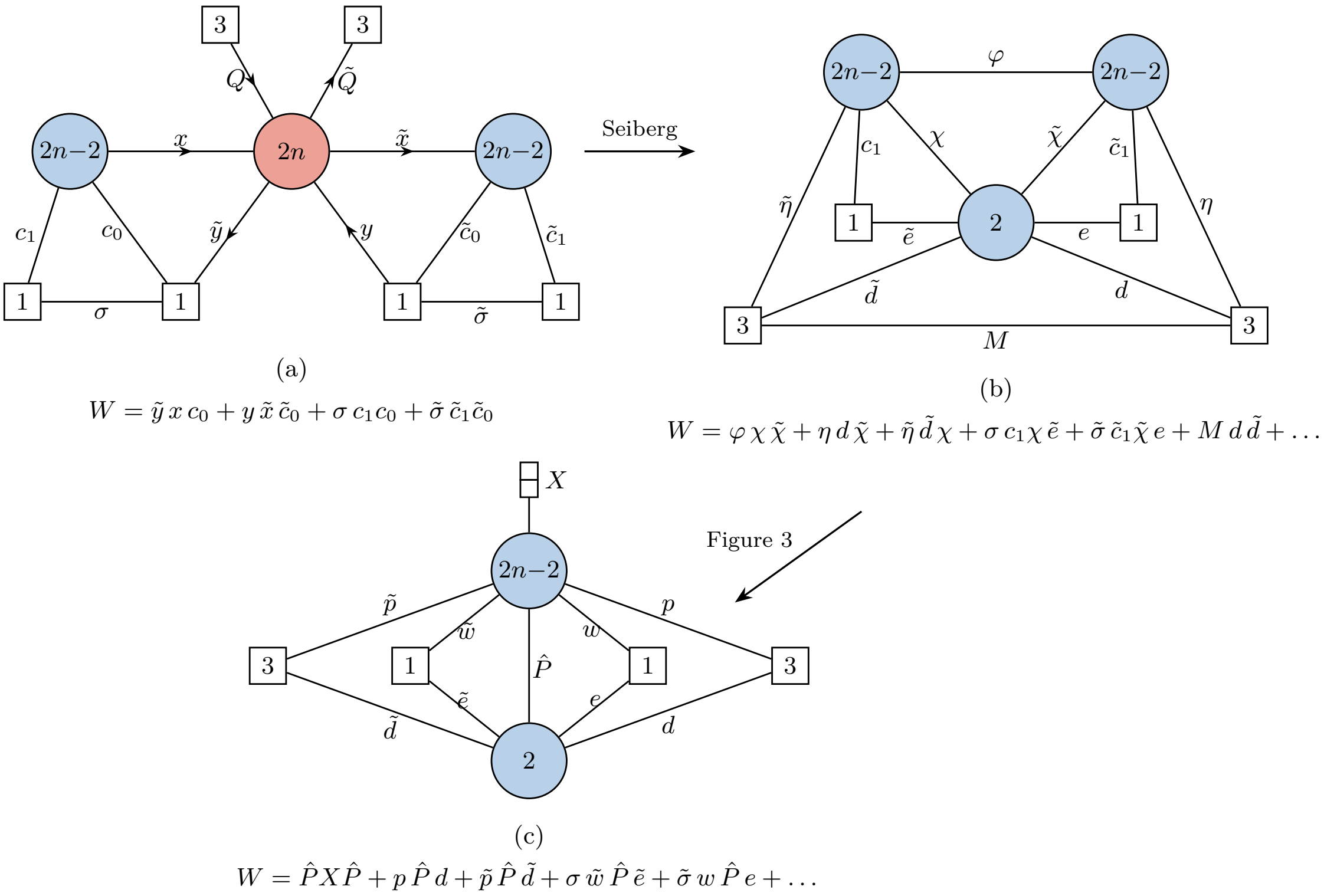

In this case there is one composite flavor, that we denote by $Q_4$ and $\Qt_4$, while $Q$ and $\Qt$ are the three elementary ones. The derivation is shown in Figure \ref{fig:even}, and it consists of the following steps.

\begin{itemize}
\item[(a)] We deconfine $A=xx$ and $\At=\tilde x\tilde x$, with $Q_4=x\,c_1$ and $\Qt_4=\tilde x\,\tilde c_1$.
\item[(b)] The unitary node has now $2n+2$ flavors, and Seiberg duality gives $\SU(2)$. We denote by $(\chi,d,e)$ and $(\tilde\chi,\tilde d,\tilde e)$ the dual quarks of $(x,Q,y)$ and $(\tilde x,\Qt,\tilde y)$. The light mesons are $\varphi=\tilde xx$, $\eta=\tilde xQ$, $\tilde\eta=\Qt x$ and the singlets
\begin{equation}
\label{eq:Esing1}
M=\Qt Q\,,\qquad B=\tilde yQ\,,\qquad\tilde B=\Qt y\,,\qquad t=\tilde yy\,,
\end{equation}
that couple to $d\,\tilde d$, $d\,\tilde e$, $\tilde d\,e$ and $e\,\tilde e$. The mesons $\tilde yx$ and $\tilde xy$ are instead massive with $c_0$ and $\tilde c_0$, that are replaced by $\chi\,\tilde e$ and $\tilde\chi\,e$ in the superpotential.
\item[(c)] The two symplectic nodes form the quiver in Figure \ref{fig:aux} with $m=n-1$, $q_L=(\tilde\eta,c_1)$ and $q_R=(\eta,\tilde c_1)$, where the $\SU(2)$ symmetry of $(\chi,\tilde\chi)$ is gauged. We can then use the duality, with $p_L=(\tilde p,\tilde w)$ and $p_R=(p,w)$. Because of the gauging the field $\Ph$ is now a bifundamental.
\end{itemize}

We conclude that $\SU(2n)$ is dual to $\USp(2n-2)\times\SU(2)$ with superpotential
\begin{equation}
\label{eq:EWmag}
\begin{aligned}
W={}&\Ph X\Ph+p\,\Ph\,d+\tilde p\,\Ph\,\tilde d+\sigma\,\tilde w\,\Ph\,\tilde e+\tilde\sigma\,w\,\Ph\,e+M\,d\,\tilde d+B\,d\,\tilde e+\tilde B\,\tilde d\,e+t\,e\,\tilde e\\
&+\sum_{l=0}^{n-2}\big(S_R^{(l)}\,p_RX^{n-2-l}p_R+S_L^{(l)}\,p_LX^{n-2-l}p_L\big)\,.
\end{aligned}
\end{equation}
There are $12n+6$ singlets. By following them along the derivation we can identify the corresponding electric operators in terms of those listed in Table \ref{tab:invariants}.
\begin{equation}
\label{eq:Esinglets}
\begin{gathered}
M=(M_0)_{ik}\,,\qquad B=(B_{n-1})_{i4}\,,\qquad\tilde B=(\tilde B_{n-1})_{i4}\,,\\
t=(A^{n-1}Q_4)_a(\At^{n-1}\Qt_4)^a\,,\qquad\sigma=B_n\,,\qquad\tilde\sigma=\tilde B_n\,,\\
S_R^{(l)}=\big\{(M_l)_{4i}\,,\ (P_l)_{ik}\big\}\,,\qquad S_L^{(l)}=\big\{(M_l)_{i4}\,,\ (\tilde P_l)_{ik}\big\}\,,
\end{gathered}
\end{equation}
with $i,k=1,2,3$. In $(M_j)_{ab}=\Qt_a(\At A)^jQ_b$ the first flavor index refers to $\Qt$.

The color indices in the field  $t$,  in the second line of \eqref{eq:Esinglets},
are contracted with the epsilon tensor of $\SU(2n)$, leaving one free index. Indeed, when the two symplectic groups in Figure \ref{fig:even}(a) confine, the equations of motion of the mesons $xc_0$ and $\tilde x\tilde c_0$ in the Pfaffian superpotentials give $\tilde y\sim A^{n-1}Q_4$ and $y\sim\At^{n-1}\Qt_4$, respectively. Expanding the product of the two epsilon tensors we recover $(M_{n-1})_{44}$ together with mesons $(M_j)_{44}$ with $j<n-1$ multiplied by traces of powers of $A\At$.

Up to IP duality on one of the nodes and the choice of some of the singlets, this quiver was discussed in \cite{Bajeot:2022wmu}, starting from a duality between 5d theories \cite{Zafrir:2018hkr}. The duality was tested there by matching the central charges. The first two steps above were also used in \cite{Bajeot:2022wmu}, to study the singlets in a larger family of quivers. The duality of Figure \ref{fig:aux} gives the last step, and we obtain a derivation for each $n$.

The symmetries of the dual theory are more transparent in the absence of singlets. If we flip the operators in \eqref{eq:Esinglets} the singlets are moved to the electric side, and the superpotential of the dual theory reduces to
\begin{equation}
\label{eq:WV}
W=\Ph X\Ph+p\,\Ph\,d+\tilde p\,\Ph\,\tilde d\,.
\end{equation}
The six doublets $(d,\tilde d)$ and the six fundamentals $(p,\tilde p)$ are now equivalent, although they come from fields with a different origin in the unitary theory, and the manifest symmetry is
\begin{equation}
\label{eq:symV}
\SU(6)\times\SU(2)_e\times\SU(2)_w\times\U(1)^2\times\U(1)_R\,,
\end{equation}
where the two $\SU(2)$ factors rotate $(e,\tilde e)$ and $(w,\tilde w)$. The baryonic symmetry of the electric theory is the Cartan subgroup of $\SU(2)_e$.

\subsection{$\SU(2n+1)$}
\label{sec:odd-duality}

\begin{figure}[!t]
\centering
\begingroup
\begin{paperdiagram}[\textwidth]
\begin{tikzpicture}
\begin{scope}
\node[usp] (u) at (0,0) {$2n$};\node[usp] (s) at (0,-2.4) {2};\asy{u}{90}{$X$}{ln}{right}\draw[ln] (u)--node[lb,right=-1pt]{$\Ph$}(s);
\node[fl] (t) at (-1.9,-1.2) {2};\node[fl] (q) at (1.9,-1.2) {2};
\draw[ln] (t)--node[lb,above=1pt]{$p_{\tilde\eta}$}(u);\draw[ln] (t)--node[lb,below]{$\tilde d$}(s);\draw[ln] (q)--node[lb,above=1pt]{$p_\eta$}(u);\draw[ln] (q)--node[lb,below]{$d$}(s);
\node[fl] (c) at (-1.9,.5) {2};\node[fl] (ct) at (1.9,.5) {2};\draw[ln] (c)--node[lb,above]{$p_c$}(u);\draw[ln] (ct)--node[lb,above]{$p_{\tilde c}$}(u);
\node[fl] (e) at (1.6,-3) {1};\node[fl] (et) at (-1.6,-3) {1};\draw[ln] (e)--node[lb,below]{$e$}(s);\draw[ln] (et)--node[lb,below]{$\tilde e$}(s);
\W{0,-3.5}{5.4cm}{c}{$W=\Ph X\Ph+p_\eta\,\Ph\,d+p_{\tilde\eta}\,\Ph\,\tilde d+\dots$}
\end{scope}
\draw[mv] (2.6,-1.2)--node[above,font=\scriptsize]{IP}(3.7,-1.2);
\begin{scope}[shift={(6.4,0)}]
\node[usp] (w) at (-1.3,-.6) {$2n$};\node[usp] (u) at (1.3,-.6) {$2n$};\node[fl] (s) at (0,-2.3) {2};
\draw[ln] (w)--node[lb,above]{$h$}(u);\draw[ln] (w)--node[lb,below left=-2pt]{$\rho$}(s);\draw[ln] (u)--node[lb,below right=-2pt]{$\kappa$}(s);
\foreach \i/\x/\l/\t in {a/-1.8/{p_c}/w,b/-.8/{p_{\tilde c}}/w,c/.8/{\delta}/u,d/1.8/{\tilde\delta}/u} {\node[fl] (\i) at (\x,1) {2};\draw[ln] (\i)--(\t);\node[lb,above] at (\i.north) {$\l$};}
\W{0,-3.5}{4cm}{d}{$W=h\,\rho\,\kappa+\dots$}
\end{scope}
\draw[mv] (8.5,-1.2)--node[above,font=\scriptsize]{Figure 3}(10.2,-1.2);
\begin{scope}[shift={(12.8,-.2)}]
\node[usp] (u) at (0,0) {$2n$};\asy{u}{90}{$X$}{ln}{right}
\node[fl] (a) at (-2,-.6) {1};\node[fl] (t) at (-.9,-2) {4};\node[fl] (q) at (.9,-2) {4};\node[fl] (b) at (2,-.6) {1};
\draw[ln] (a)--node[lb,above]{$\Ph_1$}(u);\draw[ln] (b)--node[lb,above]{$\Ph_2$}(u);\draw[ln] (t)--node[lb,left=-1pt]{$p_T$}(u);\draw[ln] (q)--node[lb,right=-1pt]{$p_Q$}(u);
\draw[ln] (a)--node[lb,below left=-1pt]{$\tilde B_n$}(t);\draw[ln] (t)--node[lb,below]{$M_j$}(q);\draw[ln] (q)--node[lb,below right=-1pt]{$B_n$}(b);
\W{0,-3.3}{5.2cm}{e}{$W=\Ph_1X\Ph_2+B_n\,\Ph_2\,p_Q+\tilde B_n\,\Ph_1\,p_T+\sum_jM_j\,p_QX^{n-1-j}p_T$}
\end{scope}
\end{tikzpicture}
\end{paperdiagram}%
\endgroup
\caption{Derivation of the dual of $\SU(2n+1)$. The theory (c) is obtained as in Figure \ref{fig:even}. In (d) the flavor group $\SU(2)$ rotates $\rho=(\rho_1,\rho_2)$ and $\kappa=(\kappa_1,\kappa_2)$.}
\label{fig:odd}
\end{figure}
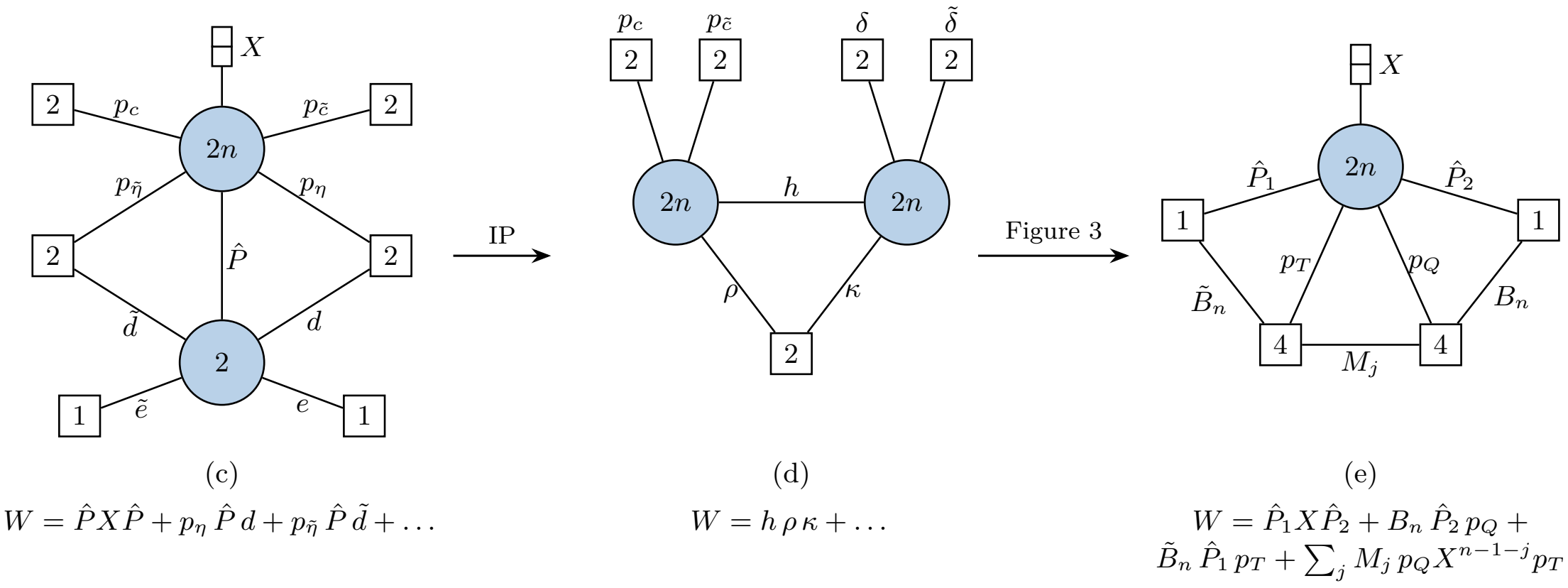

For $\SU(2n+1)$ we proceed in the same way. The only difference is that there are now two composite flavors $Q_a=x\,c_a$, $\Qt_a=\tilde x\,\tilde c_a$ and two elementary ones $Q_i$, $\Qt_i$, and that the symplectic groups have rank $n$. The first two steps are the same as in Figure \ref{fig:even}. The unitary node has $2n+3$ flavors, and Seiberg duality gives again $\SU(2)$. The remaining steps are shown in Figure \ref{fig:odd}. In this case also the $\SU(2)$ node can be dualized, and the final theory has a single gauge group.

\begin{itemize}
\item[(c)] We use again the duality of Figure \ref{fig:aux}, now with $m=n$, $q_L=(\tilde\eta_i,c_a)$ and $q_R=(\eta_i,\tilde c_a)$, and the gauge group becomes $\USp(2n)\times\SU(2)$. We denote the dual fundamentals by $p_L=(p_{\tilde\eta},p_c)$ and $p_R=(p_\eta,p_{\tilde c})$. The singlets $S^{(0)}$ that correspond to $c_1c_2$ and $\tilde c_1\tilde c_2$ are massive with their flippers. There are two pairs $(d,p_\eta)$ and $(\tilde d,p_{\tilde\eta})$, while the other fundamentals are coupled to $\Ph$ only through the singlets $\sigma_a$ and $\tilde\sigma_a$.
\item[(d)] The $\SU(2)$ node has $2n+6$ doublets, and IP duality gives $\USp(2n)$. The dual quarks of $(\Ph,d,\tilde d,e,\tilde e)$ are $(h,\delta,\tilde\delta,\kappa)$. The field $X$ and the components $p_\eta$ and $p_{\tilde\eta}$ are massive with some of the mesons, and they are replaced by $hh$, $h\,\delta$ and $h\,\tilde\delta$. The light mesons are $\rho=(\Ph\,e,\Ph\,\tilde e)$, $d\,d$, $\tilde d\,\tilde d$, $d\,e$ and $\tilde d\,\tilde e$.
\item[(e)] We have still obtained  the quiver in Figure \ref{fig:aux}, with $q_L=(p_c,p_{\tilde c})$ and $q_R=(\delta,\tilde\delta)$, and we can use the duality once more. The fundamentals $p_Q$ correspond to $(p_c,\delta)$ and $p_T$ to $(p_{\tilde c},\tilde\delta)$.
\end{itemize}

Next we keep track of the singlets. In (c) and (d) the operators $p_c(hh)^jp_c$ and $\tilde\delta(hh)^j\tilde\delta$, with $0\le j\le n-1$, are flipped once each, by the singlets $S^{(j)}$ and by $\tilde d\,\tilde d$, and the same holds for $p_{\tilde c}$, $\delta$ and $d\,d$. By \eqref{eq:mapQ} the same operators are elementary singlets in (e), and they become massive together with their flippers. As a result there are $8n$ singlets left from (c) and $8n$ new ones in (e), that together form the $16n$ singlets $M_j$. The remaining ones are $\sigma_a$, $\tilde\sigma_a$, $d\,e$ and $\tilde d\,\tilde e$, that form $B_n$ and $\tilde B_n$. We conclude that $\SU(2n+1)$ is dual to $\USp(2n)$ with an antisymmetric, ten fundamentals and superpotential
\begin{equation}
\label{eq:Wmag}
W=\Ph_1X\Ph_2+\sum_{j=0}^{n-1}M_j\,p_QX^{n-1-j}p_T+B_n\,\Ph_2\,p_Q+\tilde B_n\,\Ph_1\,p_T\,,
\end{equation}
where the singlets correspond to the mesons and to the baryons with one quark of the electric theory.

For small $n$ we recover known results. For $n=1$ this is Seiberg duality for $\SU(3)$ with five flavors, and for $n=2$ it is the duality of \cite{Csaki:1997cu}. For generic $n$ the intermediate quiver (d) is, up to the singlets, the dual theory proposed in \cite{Bajeot:2022wmu}, starting from a duality between 5d theories \cite{Hayashi:2015vhy}, and tested there by matching the 't Hooft anomalies and the central charges. The first steps above give a derivation also for this duality.

Also in this case we can move the singlets to the electric side. If we flip $M_j$, $B_n$ and $\tilde B_n$ the dual theory has $W=\Ph_1X\Ph_2$ and no singlets, and the manifest symmetry is
\begin{equation}
\label{eq:symT}
\SU(8)\times\SU(2)\times\U(1)\times\U(1)_R\,,
\end{equation}
where $\SU(8)$ rotates $(p_Q,p_T)$ and $\SU(2)$ rotates $\Ph_{1,2}$. The baryonic symmetry of the electric theory is the Cartan subgroup of $\SU(2)$.

\section{$\SU(2n)$}
\label{sec:even}

In this section we use the dual quiver of section \ref{sec:even-duality} to study the $\SU(2n)$ case. We first show how the self-dualities in Table \ref{tab:known} are obtained, and we then discuss when they are promoted to symmetries of the IR fixed point.

\subsection{The self-dualities and the Weyl group of $D_6$}
\label{sec:even-D6}

\begin{figure}[tb]
\centering
\begingroup
\begin{paperdiagram}
\begin{tikzpicture}
\node[usp] (u) at (0,0) {$2n{-}2$};\node[usp] (s) at (2.8,0) {2};\asy{u}{90}{$X$}{ln}{right}\draw[ln] (u)--node[lb,above]{$\Ph$}(s);
\node[fl] (f) at (1.4,-1.7) {6};\draw[ln] (f)--node[lb,below left=-1pt]{$(p,\tilde p)$}(u);\draw[ln] (f)--node[lb,below right=-1pt]{$(d,\tilde d)$}(s);
\node[fl] (w) at (-1.8,0) {2};\draw[ln] (w)--node[lb,above]{$(w,\tilde w)$}(u);\node[fl] (e) at (4.5,0) {2};\draw[ln] (e)--node[lb,above]{$(e,\tilde e)$}(s);
\end{tikzpicture}
\end{paperdiagram}%
\endgroup
\caption{The dual theory of $\SU(2n)$, when the operators in \eqref{eq:Esinglets} are flipped. The superpotential is $W=\Ph X\Ph+(p,\tilde p)\,\Ph\,(d,\tilde d)$. The boxes are the factors of the manifest symmetry $\SU(6)\times\SU(2)_w\times\SU(2)_e$.}
\label{fig:V}
\end{figure}
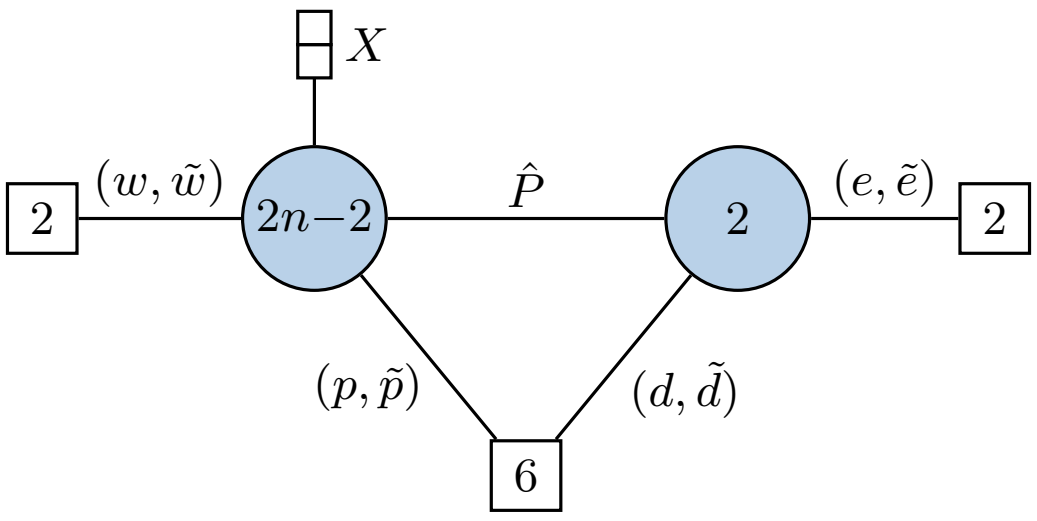

We start from $\SU(2n)$ where the operators in \eqref{eq:Esinglets} are flipped, so that there are no singlets in the dual theory. The dual theory is shown in Figure \ref{fig:V}, and it is mapped to itself by the permutations of the fields that are in the same box, that are the six pairs $(d,p)$ and $(\tilde d,\tilde p)$, the two doublets $e$ and $\tilde e$ and the two fundamentals $w$ and $\tilde w$. On the electric side only a part of these transformations is visible, corresponding to  the permutations of the three flavors $Q$ and of the three flavors $\Qt$.

\begin{figure}[tb]
\centering
\begingroup
\definecolor{ca}{RGB}{255,214,140}\definecolor{cb}{RGB}{178,223,178}
\tikzset{bx/.style={fl,minimum size=5mm}}
\newcommand{\el}[5]{\begin{scope}[shift={(#1)}]\node[su] (g) at (0,0) {$2n$};\asy{g}{145}{$#2$}{bw}{left}\asy{g}{35}{$#3$}{fw}{right}
\node[bx] (q) at (-1.1,-1.5) {4};\node[bx] (t) at (1.1,-1.5) {4};\draw[fw] (q)--node[lb,left]{$#4$}(g);\draw[bw] (t)--node[lb,right]{$#5$}(g);\end{scope}}
\newcommand{\du}[5]{\begin{scope}[shift={(#1)}]\node[usp] (u) at (0,1.25) {$2n{-}2$};\node[usp] (s) at (0,-1.25) {2};\draw[ln] (u)--node[lb,right=-2pt,pos=.5]{$\Ph$}(s);
\node[bx] (a) at (-2.2,0) {2};\node[bx,#2] (b) at (-1.1,0) {1};\node[bx,#3] (c) at (1.1,0) {1};\node[bx] (e) at (2.2,0) {2};
\foreach \k in {a,b,c,e} {\draw[ln] (\k)--(u);\draw[ln] (\k)--(s);}
\node[lb,left=1pt] at (a.west) {$d_{1,2}$};\node[lb,left=-1pt] at (b.west) {$#4$};\node[lb,right=-1pt] at (c.east) {$#5$};\node[lb,right=1pt] at (e.east) {$\tilde d_{1,2}$};\end{scope}}
\begin{paperdiagram}
\begin{tikzpicture}
\el{0,4.2}{A}{\At}{Q}{\Qt}\el{8,4.2}{A'}{\At'}{Q'}{\Qt'}
\du{0,-1}{fill=ca}{fill=cb}{d_3}{\tilde d_3}\du{8,-1}{fill=cb}{fill=ca}{\tilde d_3}{d_3}
\draw[mv,<->] (0,2.2)--node[lb,right]{duality}(0,1.0);\draw[mv,<->] (8,2.2)--node[lb,right]{duality}(8,1.0);
\draw[mv,<->] (3.4,-1)--node[lb,above]{permutation}(4.6,-1);\draw[mv,<->,dashed] (2.4,4.2)--node[lb,above]{self-duality}(5.6,4.2);
\end{tikzpicture}
\end{paperdiagram}%
\endgroup
\caption{The construction of the self-dualities. The vertical arrows are the dualities of section \ref{sec:duals}, and the lower one is a permutation of fields in the same box of the dual theory. The figure shows the exchange that generates the Weyl group of $D_6$ together with the permutations of the flavors, where the four boxes contain the fields $(d_{1,2},p_{1,2})$, $(d_3,p_3)$, $(\tilde d_{1,2},\tilde p_{1,2})$ and $(\tilde d_3,\tilde p_3)$.}
\label{fig:scheme}
\end{figure}
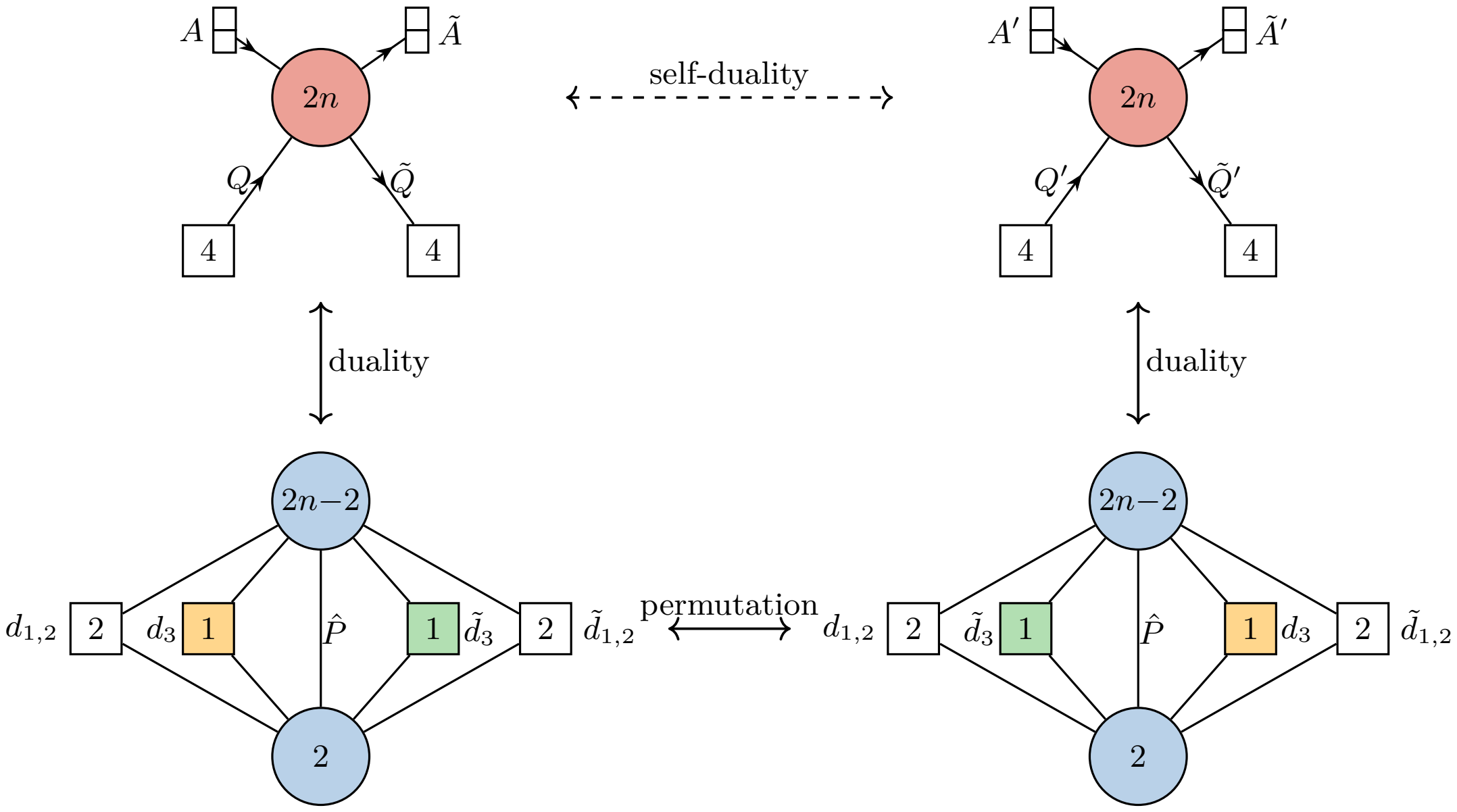

The construction of the self-dualities is shown in Figure \ref{fig:scheme}. We first dualize $\SU(2n)$, then we apply a permutation that is not manifest on the electric side, and then we go back to the unitary theory along the steps of the previous section. We obtain again $\SU(2n)$ with the same charged matter, but the fields that play the role of $Q$ and $\Qt$ are now different, and also the set of the flipped operators is different. We can remove the flippers on the electric side by flipping them once more. On the dual side some of the new singlets become massive with the original flippers, while the others couple to composite operators. We thus obtain a duality between the electric theory with $W=0$ and a magnetic theory with the same gauge-charged matter and a superpotential involving the remaining singlets.

The simplest permutation of this type is the exchange of one of the pairs $(d,p)$ with one of the pairs $(\tilde d,\tilde p)$. On the electric side the flavors are then divided into two groups $\mathrm I$ and $\mathrm{II}$, where each of them contains two $Q$ and two $\Qt$, and we can always relabel the flavors such that $\mathrm I=\{Q_{1,2};\Qt_{1,2}\}$ and $\mathrm{II}=\{Q_{3,4};\Qt_{3,4}\}$. The exchange reverses the charge under $\U(1)_f$, i.e. $1$ for $\mathrm I$ and $-1$ for $\mathrm{II}$. By following the operators we find $12n$ singlets, that are the components of
\begin{equation}
\label{eq:D6singlets}
\begin{gathered}
M_j=\Qt(\At A)^jQ\,,\qquad P_l=\At(A\At)^lQ^2\,,\qquad\tilde P_l=A(\At A)^l\Qt^2\,,\\
B_{n-1}=A^{n-1}Q^2\,,\qquad\tilde B_{n-1}=\At^{n-1}\Qt^2\,,
\end{gathered}
\end{equation}
with $0\le j\le n-1$ and $0\le l\le n-2$, where the two flavors belong to the same group. The electric theory has $W=0$, while the dual theory is $\SU(2n)$ with charged fields $A'$, $\At'$, $Q'$ and $\Qt'$, with these singlets and with superpotential
\begin{equation}
\label{eq:WD6}
\begin{aligned}
W=\sum_{\mathrm I,\mathrm{II}}\Big[&\sum_{j=0}^{n-1}M_j\,\Qt'(\At'A')^{n-1-j}Q'+\sum_{l=0}^{n-2}\Big(P_l\,A'(\At'A')^{n-2-l}\Qt'^{\,2}+\tilde P_l\,\At'(A'\At')^{n-2-l}Q'^{\,2}\Big)\\
&+B_{n-1}\,\At'^{\,n-1}\Qt'^{\,2}+\tilde B_{n-1}\,A'^{\,n-1}Q'^{\,2}\Big]\,,
\end{aligned}
\end{equation}
where in each term all the flavors are in the same group. This is the self-duality (iv) of Table \ref{tab:known}, and we have derived it for each $n$ by using only Seiberg and IP duality.

This self-duality does not commute with the permutations of the flavors, and together they generate a larger group. In order to identify it we look at the action on the abelian charges. The charges under $\U(1)_b$, $\U(1)_x$, $\U(1)_z$ and $\U(1)_R$ are the same in the two theories, and only the ones under the Cartan subgroups of $\SU(4)_Q$ and $\SU(4)_T$ are modified. These groups are locally isomorphic to $\mathrm{SO}(6)$, and the products $Q_iQ_j$ and $\Qt_i\Qt_j$ are in the vector representation. It is then useful to choose the Cartan subgroups
\begin{equation}
\label{eq:abcoord}
\prod_{i=1}^3\U(1)_{a_i}\subset\SU(4)_Q\,,\qquad\prod_{i=1}^3\U(1)_{\tilde a_i}\subset\SU(4)_T\,,
\end{equation}
where $Q_1Q_{i+1}$ has charge $1$ under $\U(1)_{a_i}$ and it is neutral under the other two factors. The product of the other two quarks has the opposite charge, and the same holds for $\Qt$ and $\U(1)_{\tilde a_i}$. For instance $Q_1Q_2$ and $Q_3Q_4$ have charges $1$ and $-1$ under $\U(1)_{a_1}$. If we denote the charges by $a_i$ and $\tilde a_i$, the charge under $\U(1)_f$ is $2(a_1+\tilde a_1)$. The self-duality reverses this combination, while $a_1-\tilde a_1$ and the other charges are invariant. This corresponds to
\begin{equation}
\label{eq:reflection}
a_1\to-\tilde a_1\,,\qquad\tilde a_1\to-a_1\,.
\end{equation}
The permutations of the $Q_i$ act on the three charges $a_i$ as permutations, together with the changes of an even number of signs, and the permutations of the $\Qt_i$ act in the same way on $\tilde a_i$. These transformations do not mix the two sets of charges, while the self-duality exchanges a charge of the first set with a charge of the second one. By combining them we obtain all the permutations of the six charges $(a_i,\tilde a_i)$, together with the changes of an even number of signs. This is the Weyl group of $\mathrm{SO}(12)$, that is $W(D_6)$, and it has order $2^5\,6!=23040$ for each $n$. The self-duality (i) is the element that reverses all the six charges.

We are left with the exchanges of $e$ with $\tilde e$ and of $w$ with $\tilde w$. The exchange $e\leftrightarrow\tilde e$ reverses the charge under $\U(1)_b$, while it preserves $\SU(4)_Q\times\SU(4)_T$ and the other abelian charges. In this case we recover the self-duality (v), that was derived in \cite{Amariti:2025zgj}. The singlets are the $16$ baryons, and the superpotential of the dual theory is
\begin{equation}
\label{eq:Wnew1}
\begin{aligned}
W={}&B_n\,A'^{\,n-2}Q'^{\,4}+B_{n-1}\,A'^{\,n-1}Q'^{\,2}+B_{n-2}\,\Pf A'\\
&+\tilde B_n\,\At'^{\,n-2}\Qt'^{\,4}+\tilde B_{n-1}\,\At'^{\,n-1}\Qt'^{\,2}+\tilde B_{n-2}\,\Pf\At'\,.
\end{aligned}
\end{equation}
If we exchange at the same time $w$ with $\tilde w$, also the charge under $\U(1)_z$ is reversed. In this way we obtain (ii), where the two antisymmetrics are exchanged, and by combining it with (i) we obtain (iii). We conclude that all the self-dualities of $\SU(2n)$ in Table \ref{tab:known} are permutations of the fields of the dual quiver, up to the permutations of the electric flavors.

\subsection{Global symmetry enhancement}
\label{sec:even-enh}

We now discuss when these self-dualities give rise to a larger symmetry. A self-duality becomes a symmetry when the theory is mapped to itself, including the flippers \cite{Razamat:2017hda,Razamat:2017wsk,Razamat:2018gbu,Hwang:2020ddr}, and we then have to understand which sets of flippers are left invariant. For this purpose, in Table \ref{tab:enheven} we organize the operators and their flippers in representations of $\mathrm{SO}(12)\times\SU(2)_e\times\SU(2)_w$, where $\mathrm{SO}(12)\supset\mathrm{SO}(6)\times\mathrm{SO}(6)\simeq\SU(4)_Q\times\SU(4)_T$ and the Cartan subgroup of $\mathrm{SO}(12)$ is generated by the six abelian symmetries in \eqref{eq:abcoord}. The operators appearing in Table \ref{tab:enheven} account for only half of each representation, with the exception of $\Tr(A\At)^k$. The other half is made of flippers, which have the same charges under all the other symmetries. Here $\mathrm{Flip}[\mathcal O]$ represents the singlet that flips the operator $\mathcal O$.

\begin{table}[tb]
\centering\small\renewcommand{\arraystretch}{1.35}
\begin{tabular}{@{}l|ccc|c@{}}
operators and flippers & $\mathrm{SO}(12)$ & $\SU(2)_e$ & $\SU(2)_w$ & range\\\hline
$B_{n-1}$,\ $\mathrm{Flip}[\tilde B_{n-1}]$ & $\mathbf{12}$ & $\mathbf2$ & $1$ & \\[-3pt]
$\tilde B_{n-1}$,\ $\mathrm{Flip}[B_{n-1}]$ & & & & \\\hline
$P_l$,\ $\mathrm{Flip}[\tilde P_{n-2-l}]$ & $\mathbf{12}$ & $1$ & $\mathbf2$ & $0\le l\le n-2$\\[-3pt]
$\tilde P_l$,\ $\mathrm{Flip}[P_{n-2-l}]$ & & & & \\\hline
$M_j$,\ $\mathrm{Flip}[M_{n-1-j}]$ & $\mathbf{32}$ & $1$ & $1$ & $0\le j\le n-1$\\\hline
$B_n$,\ $\tilde B_n$,\ $\mathrm{Flip}[B_{n-2}]$,\ $\mathrm{Flip}[\tilde B_{n-2}]$ & $1$ & $\mathbf2$ & $\mathbf2$ & \\\hline
$\Tr(A\At)^k$ & $1$ & $1$ & $1$ & $1\le k\le n-1$
\end{tabular}
\caption{Operators and flippers of $\SU(2n)$ in representations of $\mathrm{SO}(12)\times\SU(2)_e\times\SU(2)_w$. In the first two representations each line is a vector of $\mathrm{SO}(12)$, and the two lines have opposite weight under $\SU(2)_e$ or $\SU(2)_w$ respectively.}
\label{tab:enheven}
\end{table}

An operator and its flipper have opposite weights, and only one of them is present at the fixed point. We can then identify the self-dualities that map the theory to itself by looking for the reflections that leave this set of weights invariant. Whenever a self-duality is a symmetry of the fixed point, it maps conserved currents into conserved currents. By acting with the self-dualities on the currents of the manifest non-abelian symmetry we can then identify additional currents and reconstruct the enhanced symmetry algebra.

For instance, if the choice of the flippers preserves both $\SU(4)_Q\times\SU(4)_T$ and the self-duality in \eqref{eq:reflection}, we can reconstruct the root system of $D_6$. The roots of the manifest $\SU(4)_Q\times\SU(4)_T$ symmetry are $\pm a_i\pm a_j$ and $\pm\tilde a_i\pm\tilde a_j$, with $i<j$. The self-duality in \eqref{eq:reflection} maps the root $a_1-a_2$ into $-\tilde a_1-a_2$. By permuting the flavors we then obtain all the roots of the form $\pm a_i\pm\tilde a_j$. Together with the original 24 roots these 36 additional roots form the root system of $D_6$.

From the table we see that there are two possibilities. If a representation contains the flippers of different operators, as for the mesons $M_j$ with $j\neq n-1-j$, there is no problem, because we can flip all the operators that are in it, or none of them. We choose to flip $B_n$, $\tilde B_n$, the mesons $M_j$ with $2j<n-1$ and the operators $P_l$, $\tilde P_l$ with $2l<n-2$. If instead a representation contains an operator together with its own flipper, we have to choose half of the weights, and this choice determines the enhancement. This happens for $B_{n-1}$ and $\tilde B_{n-1}$, for $P_l$ and $\tilde P_l$ with $l=\frac{n-2}2$ and for $M_j$ with $j=\frac{n-1}2$. As we now show, the result depends on the parity of $n$.

For $n$ even there are no mesons of this type. We flip $B_{n-1}$ and $P_{(n-2)/2}$. The operators that are left, together with the flippers, form two vectors of $\mathrm{SO}(12)$, that are the second lines of the first two representations in the table, and we have
\begin{equation}
\label{eq:enhSO12}
\SU(4)_Q\times\SU(4)_T\times\U(1)^3\ \longrightarrow\ \mathrm{SO}(12)\times\U(1)^3\,.
\end{equation}
This is the enhancement proposed in \cite{Razamat:2018gbu}, where all the $P_l$ and none of the $\tilde P_l$ are flipped. The case of $\SU(4)$ is special, because $A$ and $\At$ are in the same representation and they form a doublet of $\SU(2)$. The products of two antisymmetrics form a triplet containing $B_2$, $\tilde B_2$ and $\Tr(A\At)$. With our choice only the first two are flipped, and the $\SU(2)$ symmetry is broken. However, the third one violates the unitarity bound, as we discuss at the end of this section, and it decouples. The $\SU(2)$ symmetry is then restored at the fixed point, and we have
\begin{equation}
\label{eq:enhSU4}
\SU(4)_Q\times\SU(4)_T\times\U(1)^3\ \longrightarrow\ \mathrm{SO}(12)\times\SU(2)\times\U(1)^2\qquad\text{for }\SU(4)\,.
\end{equation}
This is the symmetry found in \cite{Razamat:2017wsk}, where the full triplet is flipped from the beginning, and $M_1$ is flipped instead of $M_0$.

When $n$ is odd there are also the mesons $M_{(n-1)/2}$, that have $R$-charge one and can therefore enter the superpotential through a marginal quadratic deformation. This case was already discussed in \cite{Razamat:2018gbu}, where these mesons were left unflipped and the enhancement to $\mathrm{SO}(12)$ was argued to hold also for $n$ odd, with an explicit check for $n=3$.

We have some difficulty in reconciling this result with the cubic anomalies of the two $\SU(4)$ groups. Indeed, following the prescription in (C.2) of \cite{Razamat:2018gbu}, there are $(n-1)/2$ flippers of the mesons in the $(\overline{\mathbf4},\overline{\mathbf4})$, while all the other flippers are in real representations of $\SU(4)_Q\times\SU(4)_T$. Normalizing the cubic anomaly of the fundamental representation to one we have
\begin{equation*}
\Tr\,\SU(4)_Q^3=\Tr\,\SU(4)_T^3=
2\,.
\end{equation*}
Both anomalies should vanish if the symmetry enhances to $\mathrm{SO}(12)$, because the latter has no cubic invariant. Observe that for $n$ even there are instead $n/2$ flippers of the mesons and both anomalies vanish.

The same obstruction can be understood from Table \ref{tab:enheven}. The mesons $M_{(n-1)/2}$ account for only half of the weights of the pseudoreal representation $\mathbf{32}$ of $\mathrm{SO}(12)$, and the other half corresponds to their own flippers.

Here we make a different choice. In addition to the operators discussed above we flip $B_{n-1}$ and the components of $M_{(n-1)/2}$ containing $\Qt_3$ and $\Qt_4$. The latter choice breaks $\SU(4)_T$ to $\SU(2)^2\times\U(1)_{\tilde a_1}$, while the two additional antifundamentals of $\SU(4)_Q$ cancel its cubic anomaly. The eight remaining components of the mesons and the eight flippers transform respectively as $(\mathbf4,\mathbf2,\mathbf1)$ and $(\overline{\mathbf4},\mathbf1,\mathbf2)$ under $\SU(4)_Q\times\SU(2)^2$, and together they form a chiral spinor of $\mathrm{SO}(10)$.

In terms of the charges in \eqref{eq:abcoord} the roots of the two $\SU(2)$ groups are $\pm\tilde a_2\pm\tilde a_3$. The self-dualities associated to the reflections with respect to the roots $\pm a_i\pm\tilde a_j$, with $i=1,2,3$ and $j=2,3$, preserve our choice of the flippers. By acting with these self-dualities on the currents of the manifest symmetry we then obtain the 24 additional roots that, together with the 16 roots of $\SU(4)_Q\times\SU(2)^2$, form the root system of $D_5$.

There is a further enhancement that can be understood from the symplectic dual of section \ref{sec:even-duality}. Indeed, while for $n$ even we had to distinguish $P_{(n-2)/2}$ from $\tilde P_{(n-2)/2}$, for $n$ odd we flip both $P_l$ and $\tilde P_l$ for $2l<n-2$. We now show that with this choice the $\SU(2)_w$ symmetry of \eqref{eq:symV} is manifest also in the presence of the singlets.

Let us consider the couplings of $w$ and $\tilde w$ in \eqref{eq:EWmag}. The singlets $\sigma$ and $\tilde\sigma$ become massive with the flippers of $B_n$ and $\tilde B_n$. The other couplings involve the components $(P_l)_{ij}$ and $(\tilde P_l)_{ij}$ of $S_R^{(l)}$ and $S_L^{(l)}$, respectively, with $i,j=1,2,3$. On the other hand, by \eqref{eq:mapQ} the components containing the fourth flavor are mapped as
\begin{equation}
\label{eq:fourthP}
(P_l)_{i4}\ \longleftrightarrow\ p_iX^l\tilde w\,,
\qquad
(\tilde P_l)_{i4}\ \longleftrightarrow\ \tilde p_iX^lw\,.
\end{equation}
When we flip $P_l$ and $\tilde P_l$ for $2l<n-2$, the singlets $(P_l)_{ij}$ and $(\tilde P_l)_{ij}$ in this range become massive with their flippers. The flippers of $(P_l)_{i4}$ couple instead to $p_iX^l\tilde w$, while the singlets $(P_{n-2-l})_{jk}$, with $i,j,k$ all different, couple to $p_iX^lw$. The latter singlets and the flippers of $(P_l)_{i4}$ then form doublets of $\SU(2)_w$, and the same holds for the conjugate operators. Observe that for $n$ odd the exchange $l\leftrightarrow n-2-l$ has no fixed point, and in this way we account for all the couplings of $P_l$ and $\tilde P_l$.

The remaining flips preserve $\SU(2)_w$ as well. Indeed, the only components of the flipped mesons whose images involve $w$ and $\tilde w$ are $(M_j)_{44}$, that are mapped to $wX^j\tilde w$ by \eqref{eq:mapQ}. These are singlets of $\SU(2)_w$ because the contraction of the symplectic gauge indices is antisymmetric. Finally, the flip of $B_{n-1}$ does not involve $w$ or $\tilde w$. We conclude that for $n$ odd the enhancement of the global symmetry is
\begin{equation}
\label{eq:enhSO10}
\SU(4)_Q\times\SU(2)^2\times\U(1)^4\ \longrightarrow\ \mathrm{SO}(10)\times\SU(2)_w\times\U(1)^3\,.
\end{equation}

The choices in \eqref{eq:enhSO12} and \eqref{eq:enhSO10} are not the only possibilities. For instance, if we choose the flippers in \eqref{eq:Esinglets}, up to complete multiplets, the enhancement is the one that is manifest in the dual quiver for each $n$,
\begin{equation}
\label{eq:enhE}
\SU(3)_Q\times\SU(3)_T\times\U(1)^5\ \longrightarrow\ \SU(6)\times\SU(2)_e\times\SU(2)_w\times\U(1)^2\,.
\end{equation}
In this case the $\mathbf{12}$ in the first representation of Table \ref{tab:enheven} is broken to $\mathbf6\oplus\overline{\mathbf6}$.

From this analysis it follows also that the group $W(D_6)$ and the self-duality (v) are not realized at the same fixed point. The corresponding choices of the flippers are different relevant deformations of the theory with $W=0$, and they trigger RG flows to two different fixed points. Indeed, the self-duality (v) requires that the weights of the $(\mathbf{12},\mathbf2,\mathbf1)$ that are present form doublets of $\SU(2)_e$, and this choice is not invariant under $\mathrm{SO}(12)$.

The enhancement is visible also in the superconformal index \cite{Romelsberger:2005eg,Kinney:2005ej}.
Each step of the derivations of section \ref{sec:duals} corresponds to a known identity between elliptic hypergeometric integrals \cite{Rains:2005lkc,Dolan:2008qi,Rains:2014kernel,Spiridonov:2009za}, and the indices of the dual theories are then equal for each $n$. In order to compute the index we associate a fugacity $u_\Phi$ to each field $\Phi$. These fugacities include the contribution of the $R$-charges, and the cancellation of the gauge anomalies gives the balancing condition
\begin{equation}
\label{eq:balancing}
(u_A u_{\At})^{N-2}\prod_{i=1}^4u_{Q_i}u_{\Qt_i}=(pq)^2\,.
\end{equation}

As an example we consider $\SU(4)$ with the flippers of \eqref{eq:enhSO12}, that in this case are the ones of $B_2$, $\tilde B_2$, $M_0$, $B_1$ and $P_0$. We denote by $b$, $x$ and $z$ the fugacities of $\U(1)_b$, $\U(1)_x$ and $\U(1)_z$, and we have
\begin{equation}
\label{eq:fugSU4}
\begin{aligned}
u_A&=(pq)^{\frac16}\,b^2x^{-2}z^2\,,&\qquad u_{Q_i}&=(pq)^{\frac16}\,b\,x\,z^{-1}\,s_i\,,\\
u_{\At}&=(pq)^{\frac16}\,b^{-2}x^{-2}z^{-2}\,,&\qquad u_{\Qt_i}&=(pq)^{\frac16}\,b^{-1}x\,z\,\tilde s_i\,,
\end{aligned}
\end{equation}
with $\prod_is_i=\prod_i\tilde s_i=1$. The fugacities of $\U(1)_{a_i}$ and $\U(1)_{\tilde a_i}$ are $s_1s_{i+1}$ and $\tilde s_1\tilde s_{i+1}$, and the doublets of $\SU(2)_e$ and $\SU(2)_w$ have fugacities $b^{\pm4}$ and $z^{\pm4}$. This parameterization corresponds to a trial $R$-charge $\frac13$ for each field. The exact $R$-charges are obtained by $a$-maximization \cite{Intriligator:2003jj}, which corresponds to a shift of the abelian fugacities and does not change the structure of the result. We account for the accidental symmetries associated with free fields following \cite{Kutasov:2003iy}. For $p=q$ we find
\begin{equation}
\label{eq:indSO12}
\begin{aligned}
I={}&1+x^{-4}p^{\frac23}+\chi_{\mathbf{12}}\,(b^{-4}+z^4)\,p+\big(x^{-8}+x^{-2}\chi_{\mathbf{32}}+x^4(b^4+b^{-4})(z^4+z^{-4})\big)\,p^{\frac43}\\
&+x^{-4}\big(2+\chi_{\mathbf{12}}\,(b^{-4}+z^4)\big)\,p^{\frac53}+\Big(x^{-12}+x^{-6}\chi_{\mathbf{32}}+\mathrm{Sym}^2\big[\chi_{\mathbf{12}}\,(b^{-4}+z^4)\big]\\
&+2\chi_{\mathbf{12}}\,(b^{-4}+z^4)-\chi_{\mathbf{66}}-3-b^{\pm8}-z^{\pm8}\Big)\,p^2+\dots\,,
\end{aligned}
\end{equation}
where $\chi_{\mathbf r}$ are the characters of $\mathrm{SO}(12)$, that depend on $s_i$ and $\tilde s_i$, while $b^{\pm8}=b^8+b^{-8}$ and similarly for $z$. We see that all the coefficients are organized in representations of $\mathrm{SO}(12)$. The conserved currents can be read at order $pq$. At this order the index receives contributions from the currents and from the marginal operators, that are neutral under the symmetries that mix with the $R$-symmetry \cite{Beem:2012yn}, and from \eqref{eq:indSO12} the part that is neutral under the three abelian symmetries is
\begin{equation}
\label{eq:currev}
-\chi_{\mathbf{66}}-3\,.
\end{equation}
The negative sign is the one of the conserved currents, and we recognize the adjoint of $\mathrm{SO}(12)\times\U(1)^3$. For $\SU(4)$ we still have to remove $\Tr\,A\At$, that is a free field and that contributes to \eqref{eq:indSO12} with $x^{-4}p^{\frac23}$. Its product with the term $x^4p^{\frac43}$ does not depend on $x$, and when we divide by the contribution of the free field the coefficient of $p^2$ is modified by $-(b^4+b^{-4})(z^4+z^{-4})$. Our choice of flippers preserves the symmetry exchanging $A$ and $\At$, and their $R$-charges are therefore equal. Only the symmetries associated with $x$ and $b/z$ can mix with the $R$-symmetry, while $bz$ is unaffected. The neutral part is then
\begin{equation}
\label{eq:currSU4}
-\chi_{\mathbf{66}}-3-b^4z^4-\frac1{b^4z^4}=-\chi_{\mathbf{66}}-\chi_{\mathbf3}^{\SU(2)}-2\,,
\end{equation}
where $\SU(2)$ is the group that rotates $A$ and $\At$, in agreement with \eqref{eq:enhSU4}.

Let us now consider $\SU(6)$, that is the first example of the enhancement in \eqref{eq:enhSO10}. In this case we flip $B_3$, $\tilde B_3$, $B_2$, $M_0$, $P_0$, $\tilde P_0$ and the eight components of $M_1$ containing $\Qt_3$ and $\Qt_4$. We use the same notation as for $\SU(4)$, and we choose a trial $R$-charge $\frac14$ for the quarks and the antisymmetrics. The fugacities are then
\begin{equation}
\label{eq:fugSU6}
\begin{aligned}
u_A&=(pq)^{\frac18}b^2x^{-2}z^2\,,&\qquad u_{Q_i}&=(pq)^{\frac18}bx^2z^{-2}s_i\,,\\
u_{\At}&=(pq)^{\frac18}b^{-2}x^{-2}z^{-2}\,,&\qquad u_{\Qt_i}&=(pq)^{\frac18}b^{-1}x^2z^2\tilde s_i\,,
\end{aligned}
\end{equation}
with $\prod_i s_i=\prod_i\tilde s_i=1$. As discussed above the choice of the flippers breaks $\SU(4)_T$ to $\SU(2)^2\times\U(1)_{\tilde a_1}$, where the two $\SU(2)$ groups rotate respectively $\Qt_{1,2}$ and $\Qt_{3,4}$. The fugacity of $\U(1)_{\tilde a_1}$ is $\tilde s_1\tilde s_2$, while the ones of the doublet of $\SU(2)_w$ are $z^{\pm6}$.

$a$-maximization shows that only $\U(1)_b$, $\U(1)_x$ and $\U(1)_{\tilde a_1}$ mix with the $R$-symmetry and that $\Tr(A\At)$ and $\Tr(A\At)^2$ violate the unitarity bound. After dividing the index by the contributions of these two free fields, the part of the coefficient of order $pq$ that is neutral under the three abelian symmetries is
\begin{equation}
\label{eq:indSU6}
\begin{aligned}
&-\chi_{(\mathbf{15},\mathbf1,\mathbf1)}
-\chi_{(\mathbf1,\mathbf3,\mathbf1)}
-\chi_{(\mathbf1,\mathbf1,\mathbf3)}
-\chi_{(\mathbf6,\mathbf2,\mathbf2)}
-z^{12}-z^{-12}-4\\
&\qquad =-\chi_{\mathbf{45}}^{\mathrm{SO}(10)}
-\chi_{\mathbf3}^{\SU(2)_w}-3\,,
\end{aligned}
\end{equation}
where the characters in the first line refer to $\SU(4)_Q\times\SU(2)^2$. The 24 additional currents in the $(\mathbf6,\mathbf2,\mathbf2)$ complete the adjoint of $\mathrm{SO}(10)$, while the terms $z^{12}$ and $z^{-12}$ correspond to the two additional currents of $\SU(2)_w$, in agreement with \eqref{eq:enhSO10}.

Finally, let us consider $\SU(8)$, where the two antisymmetrics are in complex conjugate representations and the further enhancement discussed for $\SU(4)$ is absent. In this case we flip $B_4$, $\tilde B_4$, $B_3$, $M_0$, $M_1$, $P_0$, $\tilde P_0$ and $P_1$. We choose a trial $R$-charge $\frac15$ for the quarks and the antisymmetrics. By $a$-maximization we find that the three traces $\Tr(A\At)^k$, with $k=1,2,3$, violate the unitarity bound. After dividing the index by the contributions of these three free fields, the coefficient of order $pq$ neutral under the three abelian symmetries is
\begin{equation*}
-\chi_{\mathbf{66}}^{\mathrm{SO}(12)}-3\,,
\end{equation*}
in agreement with \eqref{eq:enhSO12}. We have also verified that the full expansion of the index up to order $pq$ is invariant under the reflection \eqref{eq:reflection}.

Some of the operators can violate the unitarity bound and decouple as free fields. For $\SU(4)$, by $a$-maximization, this happens only for $\Tr\,A\At$, as discussed above. For larger $n$ it happens also for higher powers of $A\At$. In general the $R$-symmetry commutes with the enhanced symmetry, so that the operators that violate the bound are always in complete representations, and the enhancement is not modified when they decouple.

\section{$\SU(2n+1)$}
\label{sec:odd}
We now repeat the analysis for $\SU(2n+1)$. We use the same approach and the dual theory is simpler, because it has a single gauge group and all the eight fundamentals $p$ are equivalent.  We derive a second self-duality for arbitrary $n$ and find an enhancement of the global symmetry that does not depend on the parity of $n$.

\subsection{A second self-duality}
\label{sec:odd-self}

The mechanism can be understood from the case $n=1$, where it is quite evident. The dual of $\SU(3)$ with five flavors is $\SU(2)$ with ten doublets. Since the quarks and the antiquarks of $\SU(2)$ are equivalent, each way of dividing the ten doublets into two groups of five gives a dual theory with gauge group $\SU(3)$ and five flavors. The resulting self-dualities of $\SU(3)$ were proposed in \cite{Spiridonov:2009za}, starting from the integral identities proven in \cite{Rains:2005lkc}, and the corresponding enhancement of the global symmetry to $\SU(10)$ was noted in \cite{Razamat:2018gbu}. Here we show that the same mechanism holds for any $n$, where the role of $\SU(2)$ is played by the symplectic theory of section \ref{sec:odd-duality}.

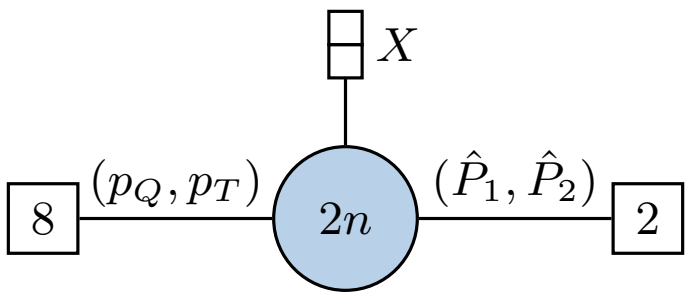
\begin{figure}[tb]
\centering
\begingroup
\begin{paperdiagram}
\begin{tikzpicture}
\node[usp] (u) at (0,0) {$2n$};\asy{u}{90}{$X$}{ln}{right}
\node[fl] (p) at (-2,0) {8};\draw[ln] (p)--node[lb,above]{$(p_Q,p_T)$}(u);
\node[fl] (h) at (2,0) {2};\draw[ln] (h)--node[lb,above]{$(\Ph_1,\Ph_2)$}(u);
\end{tikzpicture}
\end{paperdiagram}%
\endgroup
\caption{The dual theory of $\SU(2n+1)$, when $M_j$, $B_n$ and $\tilde B_n$ are flipped. The superpotential is $W=\Ph_1X\Ph_2$. The boxes are the factors of the manifest symmetry $\SU(8)\times\SU(2)$.}
\label{fig:T}
\end{figure}

We consider $\SU(2n+1)$ where the operators $M_j$, $B_n$ and $\tilde B_n$ are flipped. The dual theory is in Figure \ref{fig:T}, and it is mapped to itself by the permutations of the eight fields $(p_Q,p_T)$ and by the exchange $\Ph_1\leftrightarrow\Ph_2$. On the electric side only the permutations of the four $Q$ and of the four $\Qt$ are manifest. By following the steps of Figure \ref{fig:scheme}, the other ones give self-dualities of the theory with $W=0$. It is enough to discuss two of them, that together with the permutations of the flavors generate all the others.

The first one is the exchange $\Ph_1\leftrightarrow\Ph_2$, that reverses the charge under $\U(1)_b$ and leaves the other charges invariant. The operators $B_n$ and $\tilde B_n$ are exchanged with the flippers of $B_{n-1}$ and $\tilde B_{n-1}$. By moving the flippers to one side we find $16$ singlets, and the superpotential of the dual $\SU(2n+1)$ theory is
\begin{equation}
\label{eq:Wodd1}
W=B_n\,A'^{\,n-1}Q'^{\,3}+B_{n-1}\,A'^{\,n}Q'+\tilde B_n\,\At'^{\,n-1}\Qt'^{\,3}+\tilde B_{n-1}\,\At'^{\,n}\Qt'\,.
\end{equation}
This is the self-duality derived in \cite{Amariti:2025zgj}, that is the analog of the self-duality (v) of $\SU(2n)$.

The second self-duality is obtained by exchanging one of the fields $p_Q$ with one of the fields $p_T$. We choose $p_{Q,4}$ and $p_{T,4}$, and we consider the abelian symmetry under which $A$, $Q_{1,2,3}$ and $Q_4$ have charges $1$, $-n$ and $n+1$, while the conjugate fields have opposite charges. In the symplectic theory only $p_{Q,4}$ and $p_{T,4}$ are charged under this symmetry, and their charges are opposite. The exchange then reverses this charge, and it leaves the other ones invariant. The effect of the exchange on the operators can be read from the duality map. In the symplectic theory the mesons $M_j$ correspond to the flippers of $p_QX^{n-1-j}p_T$, while the operators $P_j$ and $\tilde P_j$ correspond to $p_QX^jp_Q$ and $p_TX^jp_T$. When one of the $p_Q$ becomes a $p_T$ these operators are mixed. The singlets of the dual $\SU(2n+1)$ theory are then the components of $M_j$ that contain only one of the fields $Q_4$ and $\Qt_4$, the baryons $(B_n)_4=A^nQ_4$ and $(\tilde B_n)_4=\At^n\Qt_4$, and the components of $P_j$, $\tilde P_j$, $B_{n-1}$ and $\tilde B_{n-1}$ that do not contain the fourth flavor. These are the operators that are charged under the abelian symmetry defined above. There are $12n+4$ of them, and the superpotential is
\begin{equation}
\label{eq:Wodd2}
\begin{aligned}
W={}&\sum_{j=0}^{n-1}\Big[(M_j)_{i4}\,A'(\At'A')^{n-1-j}\Qt'\Qt'+(M_j)_{4i}\,\At'(A'\At')^{n-1-j}Q'Q'\\
&\qquad\ +P_j\,\Qt'_4(\At'A')^{n-1-j}Q'+\tilde P_j\,\Qt'(\At'A')^{n-1-j}Q'_4\Big]\\
&+(B_n)_4\,\At'^{\,n-1}\Qt'^{\,3}+(\tilde B_n)_4\,A'^{\,n-1}Q'^{\,3}+B_{n-1}\,\At'^{\,n}\Qt'_4+\tilde B_{n-1}\,A'^{\,n}Q'_4\,,
\end{aligned}
\end{equation}
where $i=1,2,3$ and $Q'$, $\Qt'$ without an index are the three flavors different from $Q'_4$, $\Qt'_4$. There is an important difference with respect to the self-dualities of $\SU(2n)$ associated to $W(D_6)$. There the mesons couple to mesons, while here they are exchanged with the operators $P_j$ and $\tilde P_j$. This is possible because also the antisymmetrics are charged under the symmetry that is reversed, and their charges are then modified.

The other self-dualities are obtained by composing the ones that we have just discussed with the permutations of the flavors. We now count the dual theories that are obtained in this way. We identify two theories if they differ by a permutation of the flavors or by charge conjugation, that is the simultaneous exchange $\Ph_1\leftrightarrow\Ph_2$ and $p_Q\leftrightarrow p_T$. The permutations of the fields in Figure \ref{fig:T} are $2\cdot8!$, and they give then
\begin{equation}
\label{eq:70}
\frac{2\cdot8!}{2\cdot4!\cdot4!}=70
\end{equation}
theories with gauge group $\SU(2n+1)$, including the original one.

This result explains also why these self-dualities cannot be found in analogy with the ones of $\SU(2n)$. In the symplectic theory $\U(1)_b$ acts only on $\Ph_1$ and $\Ph_2$, while $\U(1)_z$ acts only on $p_Q$ and $p_T$, in both cases with opposite charges. Since $A$ and $\At$ are charged under both the symmetries, up to charge conjugation their charges are invariant only under the permutations of the flavors. In all the other dual theories the charges of the antisymmetrics are then different from the original ones. In particular there is no analog of the self-duality (i) of $\SU(2n)$, in agreement with the fact that it is excluded by the anomalies \cite{Csaki:1997cu}.

\subsection{Global symmetry enhancement}
\label{sec:odd-enh}

For $\SU(2n)$ we had to look for the flippers that are compatible with the self-dualities. Here this step is not necessary, because the theory where $M_j$, $B_n$ and $\tilde B_n$ are flipped is mapped to itself by all of them. The full symmetry is manifest in the dual theory of Figure \ref{fig:T}, and for each $n$ we have
\begin{equation}
\label{eq:enhodd}
\SU(4)_Q\times\SU(4)_T\times\U(1)^3\ \longrightarrow\ \SU(8)\times\SU(2)\times\U(1)\,.
\end{equation}
The symmetry $\U(1)_b$ is the Cartan subgroup of $\SU(2)$, while $\U(1)_z$ combines with the two $\SU(4)$ groups into $\SU(8)$. We observe that this gauge theory has already been studied in the literature. Indeed $\USp(2n)$ with an antisymmetric and ten fundamentals, but with $16n$ singlets and a different superpotential, was obtained in \cite{Hwang:2021xyw} from the compactification of the rank $n$ E-string theory on a sphere with flux, and also in that case $\SU(8)\times\SU(2)$ is manifest. Moreover, an enhancement of $\SU(4)\times\SU(4)\times\U(1)$ to $\SU(8)$ was proposed in \cite{Zafrir:2018hkr} for a quiver where $\SU(2n+1)$, with the matter content of our model, is coupled to $\USp(2n)\times\USp(2n)$.

The operators are organized in representations of the enhanced symmetry as in Table \ref{tab:enhodd}. The table makes clear why this case is simpler than $\SU(2n)$. The operators $P_j$ and $\tilde P_j$ are in the same representation as the flippers of the mesons, and the baryons $B_{n-1}$ and $\tilde B_{n-1}$ are in the same representation as the flippers of $B_n$ and $\tilde B_n$. When $M_j$, $B_n$ and $\tilde B_n$ are flipped all the representations are then complete, and the set of the flippers is invariant under the full Weyl group of $\SU(8)\times\SU(2)$. In particular the self-duality of \cite{Amariti:2025zgj} and the new one map the same theory to itself, and they are both symmetries of its fixed point. The situation is different for $\SU(2n)$, where the first representation of Table \ref{tab:enheven} contains $B_{n-1}$ together with $\mathrm{Flip}[B_{n-1}]$. In that case the self-duality (v) and the self-dualities that generate the Weyl group of $\mathrm{SO}(12)$ require different choices of the flippers, and they are realized at different fixed points.

\begin{table}[tb]
\centering\small\renewcommand{\arraystretch}{1.35}
\begin{tabular}{@{}l|l|cc@{}}
operators and flippers & dual theory & $\SU(8)$ & $\SU(2)$\\\hline
$\Tr(A\At)^l$ & $\Tr\,X^l$ & $1$ & $1$\\\hline
$P_j$,\ $\tilde P_j$,\ $\mathrm{Flip}[M_{n-1-j}]$ & $p\,X^jp$ & $\mathbf{28}$ & $1$\\\hline
$B_{n-1}$,\ $\mathrm{Flip}[\tilde B_n]$ & $\Ph_1\,p$ & $\mathbf8$ & $\mathbf2$\\[-3pt]
$\tilde B_{n-1}$,\ $\mathrm{Flip}[B_n]$ & $\Ph_2\,p$ & &
\end{tabular}
\caption{Operators and flippers of $\SU(2n+1)$ in representations of the enhanced symmetry, with $p=(p_Q,p_T)$, $1\le l\le n$ and $0\le j\le n-1$.}
\label{tab:enhodd}
\end{table}

Also in this case the enhancement can be seen in the superconformal index of the unitary theory. We use the notation of section \ref{sec:even-enh}, and as an example we consider $\SU(5)$, where the flipped operators are $M_0$, $M_1$, $B_2$ and $\tilde B_2$. The fugacities of the electric theory are
\begin{equation}
\label{eq:fugSU5}
\begin{aligned}
u_A&=(pq)^{\frac15}\,b^2x^{-4}z^4\,,&\qquad u_{Q_i}&=(pq)^{\frac1{10}}\,b\,x^3z^{-3}\,s_i\,,\\
u_{\At}&=(pq)^{\frac15}\,b^{-2}x^{-4}z^{-4}\,,&\qquad u_{\Qt_i}&=(pq)^{\frac1{10}}\,b^{-1}x^3z^3\,\tilde s_i\,,
\end{aligned}
\end{equation}
with $\prod_is_i=\prod_i\tilde s_i=1$, and they satisfy the balancing condition \eqref{eq:balancing}. This corresponds to the trial $R$-charges $\frac25$ for the antisymmetrics and $\frac15$ for the quarks. By following the derivation of section \ref{sec:odd-duality} we find the fugacities of the dual fields, that are
\begin{equation}
\label{eq:mapodd}
u_{p_a}=(pq)^{\frac15}\,x\,y_a\,,\qquad u_{\Ph_{1,2}}=(pq)^{\frac3{10}}\,x^4b^{\pm5}\,,\qquad u_X=(pq)^{\frac25}\,x^{-8}\,,
\end{equation}
where $p_a$ are the components of $(p_Q,p_T)$ and $y_a=(z^{-5}s_i^{-1},z^5\tilde s_i^{-1})$, with $a=1,\dots,8$ and $\prod_ay_a=1$, are the fugacities of $\SU(8)$, and $b^{\pm5}$ are the ones of the doublet of $\SU(2)$. For $p=q$ we find
\begin{equation}
\label{eq:indSU8}
\begin{aligned}
I={}&1+\big(x^{-8}+x^2\chi_{(\mathbf{28},\mathbf1)}\big)\,p^{\frac45}+x^5\chi_{(\mathbf8,\mathbf2)}\,p+\big(2x^{-16}+2x^{-6}\chi_{(\mathbf{28},\mathbf1)}+x^4\,\mathrm{Sym}^2\big[\chi_{(\mathbf{28},\mathbf1)}\big]\big)\,p^{\frac85}\\
&+\big(2x^{-8}+2x^2\chi_{(\mathbf{28},\mathbf1)}+x^{-3}\chi_{(\mathbf8,\mathbf2)}+x^7\chi_{(\mathbf{28},\mathbf1)}\chi_{(\mathbf8,\mathbf2)}\big)\,p^{\frac95}\\
&+\big(x^{10}\chi_{(\mathbf{36},\mathbf3)}+2x^5\chi_{(\mathbf8,\mathbf2)}-\chi_{(\mathbf{63},\mathbf1)}-\chi_{(\mathbf1,\mathbf3)}-1\big)\,p^2+\dots\,,
\end{aligned}
\end{equation}
where $\chi_{(\mathbf r,\mathbf s)}$ are the characters of $\SU(8)\times\SU(2)$, that depend on $y_a$ and on $b^5$. The exact $R$-charge is obtained by a shift of $x$, and the conserved currents are then in the part of the contribution of order $pq$ that does not depend on $x$. This is
\begin{equation}
\label{eq:currodd}
-\chi_{(\mathbf{63},\mathbf1)}-\chi_{(\mathbf1,\mathbf3)}-1\,,
\end{equation}
and we recognize the currents of $\SU(8)\times\SU(2)\times\U(1)$.

Also in this case some of the operators can violate the unitarity bound. The first one is $\Tr\,A\At$, and for larger $n$ there are also higher powers of $A\At$ and the operators $P_0$ and $\tilde P_0$, together with the flippers of $M_{n-1}$. 
Since these fields decouple in complete representations, the enhanced symmetry is preserved.

\section{Reduction to 3d}
\label{sec:3d}
In this section we reduce the dualities to three dimensions, and we study the fate of the enhanced symmetries. We first explain how the Weyl group is broken by the real mass flows and how these flows can generate new dualities. We then discuss the first real mass flow for both $\SU(2n)$ and $\SU(2n+1)$, and finally we construct the network of dualities, in analogy with the one discussed in \cite{Amariti:2018wht,Benvenuti:2018tale} for the $E_7$ enhancement. We denote the Chern--Simons levels by subscripts on the gauge groups.

\subsection{Real masses and parabolic subgroups}
\label{sec:3d-parabolic}

The reduction of a 4d duality consists of two steps \cite{Aharony:2013dha}. One first compactifies the dual theories on a circle, and one then turns on real masses for some of the matter fields. For $\USp(2n)$ with an antisymmetric and eight fundamentals this program was carried out in \cite{Amariti:2018wht,Benvenuti:2018tale} starting from the Weyl group of $E_7$, following the classification of the hyperbolic integrals in \cite{vandeBult:thesis}. Here we apply the same strategy to $W(D_6)$ and $W(A_7\times A_1)$.

Let us start from the first step. On $\mathbb R^3\times S^1$ the effective theory has the same field content as in 4d, but the KK monopole generates a superpotential $W_{\rm KK}$, that breaks the symmetries that are anomalous in 4d \cite{Aharony:2013dha}. For $\SU(N)$ the cancellation of the mixed gauge anomalies imposes
\begin{equation}
\label{eq:KKcharges}
\begin{aligned}
&(N-2)(R[A]+R[\At])+\sum_{i=1}^4(R[Q_i]+R[\Qt_i])=4\,,\\
&(N-2)(F[A]+F[\At])+\sum_{i=1}^4(F[Q_i]+F[\Qt_i])=0\,,
\end{aligned}
\end{equation}
where $F$ denotes any non-anomalous abelian flavor symmetry of the 4d theory. These conditions are invariant under the self-dualities. The Weyl groups of the previous sections are therefore preserved on the circle. For $\SU(2n)$, for instance, the masses are acted on by $W(D_6)$ as in section \ref{sec:even-D6}, and there are $23040/(4!)^2=40$ dual frames.

\begin{figure}[tb]
\centering
\begingroup
\begin{paperdiagram}
\begin{tikzpicture}[every node/.style={font=\footnotesize,inner sep=1pt},nd/.style={circle,draw,fill=white,line width=.6pt,minimum size=2.6mm,inner sep=0pt},ln/.style={line width=.6pt}]
\newcommand{\cx}[1]{\draw[red!75!black,line width=.9pt] ($(#1)+(-.17,-.17)$)--($(#1)+(.17,.17)$) ($(#1)+(-.17,.17)$)--($(#1)+(.17,-.17)$);}
\foreach \i in {1,...,4} \node[nd] (a\i) at (.8*\i,0) {};
\node[nd] (a5) at (3.95,.5) {};\node[nd] (a6) at (3.95,-.5) {};
\draw[ln] (a1)--(a2)--(a3)--(a4)--(a5) (a4)--(a6);\cx{a6}
\node at (2.3,-1.15) {(a)\ \ $W(D_6)\to W(A_5)$};
\begin{scope}[shift={(5.6,0)}]
\foreach \i in {1,...,7} \node[nd] (b\i) at (.8*\i,0) {};\node[nd] (c) at (6.7,0) {};
\draw[ln] (b1)--(b2)--(b3)--(b4)--(b5)--(b6)--(b7);\cx{b1}\cx{b7}
\node at (3.75,-1.15) {(b)\ \ $W(A_7\times A_1)\to W(A_5\times A_1)$};
\end{scope}
\end{tikzpicture}
\end{paperdiagram}%
\endgroup
\caption{Dynkin diagrams for the first flows. The nodes with a cross are the simple roots that are not orthogonal to $\vec\beta$, and the other ones generate the parabolic subgroup.}
\label{fig:dynkin}
\end{figure}
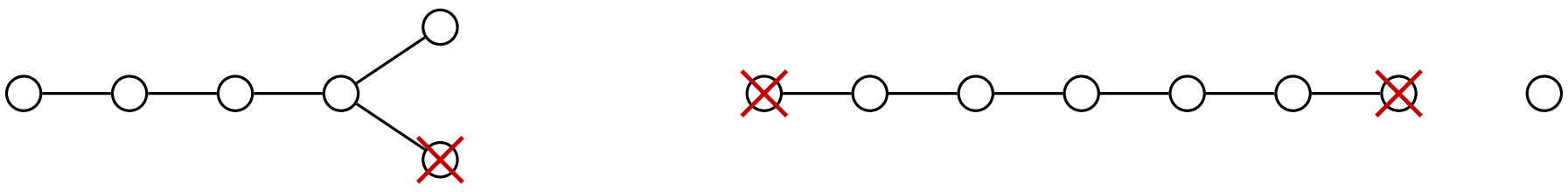

In the second step the symmetry is broken. We shift the masses by $M\vec\beta$, where $\vec\beta$ is a direction in the Cartan subalgebra of the global symmetry, and we take $M\to\infty$. A self-duality survives as a self-duality of the 3d theory if it leaves $\vec\beta$ invariant, and the elements with this property form a parabolic subgroup $W_P$ of the Weyl group. There is a simple way to identify it. If $\vec\beta$ is in the fundamental chamber, $W_P$ is generated by the simple roots that are orthogonal to $\vec\beta$, and its Dynkin diagram is obtained from the original one by removing the other nodes. The two cases that we need are in Figure \ref{fig:dynkin}.

The remaining elements of the Weyl group map $\vec\beta$ to different directions. The masses are then different and the vacuum can be at a different point of the Coulomb branch. If two images of $\vec\beta$ are not related by a permutation of the flavors we can then arrive at two different 3d theories, that are dual to each other. In each of these theories $W_P$ acts by self-dualities, and the number of dual frames is the ratio between the order of $W_P$ and the order of the group that permutes the light flavors. In the first real mass flow we distinguish the frames that descend from different four-dimensional theories, even when they become related by charge conjugation in three dimensions. This is the same counting that was done in \cite{Dimofte:2012pd} for $\SU(2)$ with eight doublets, where the dual frames are the elements of the coset between the two Weyl groups. The procedure can be iterated. A further real mass is treated in the same way starting from $W_P$, and we obtain a sequence of parabolic subgroups, with the corresponding dualities. For the hyperbolic integrals associated to $E_7$ this construction was worked out in detail in \cite{vandeBult:thesis}.

\subsection{$\SU(2n)$}
\label{sec:3d-even}

We apply this strategy to $\SU(2n)$, and we consider the direction
\begin{equation}
\label{eq:betaA5}
\vec\beta=(0,0,0,-1\,|\,0,0,0,1)\,,\qquad(a_i\,|\,\tilde a_i)=\tfrac12(1,1,-1\,|\,{-1},-1,1)\,,
\end{equation}
where in the first expression we give the shifts of the real masses of $(Q_i|\Qt_i)$ and in the second one the components of $\vec\beta$ along the six abelian symmetries in \eqref{eq:abcoord}. In the second form we recognize a weight of the spinorial representation of $\mathrm{SO}(12)$ of opposite chirality with respect to the one of the mesons in Table \ref{tab:enheven}. There is also a component of $\vec\beta$ along $\U(1)_b-\U(1)_z$, on which $W(D_6)$ acts trivially. We then have $W_P=W(A_5)$, as in Figure \ref{fig:dynkin}(a). Another possibility is to choose for $\vec\beta$ a root of $D_6$, where $W_P=W(D_4\times A_1)$. This is the case of $\SU(2n)_0$ with four fundamentals and two antifundamentals, where a self-duality was discussed in \cite{Nii:2018self}, but we do not consider it here.

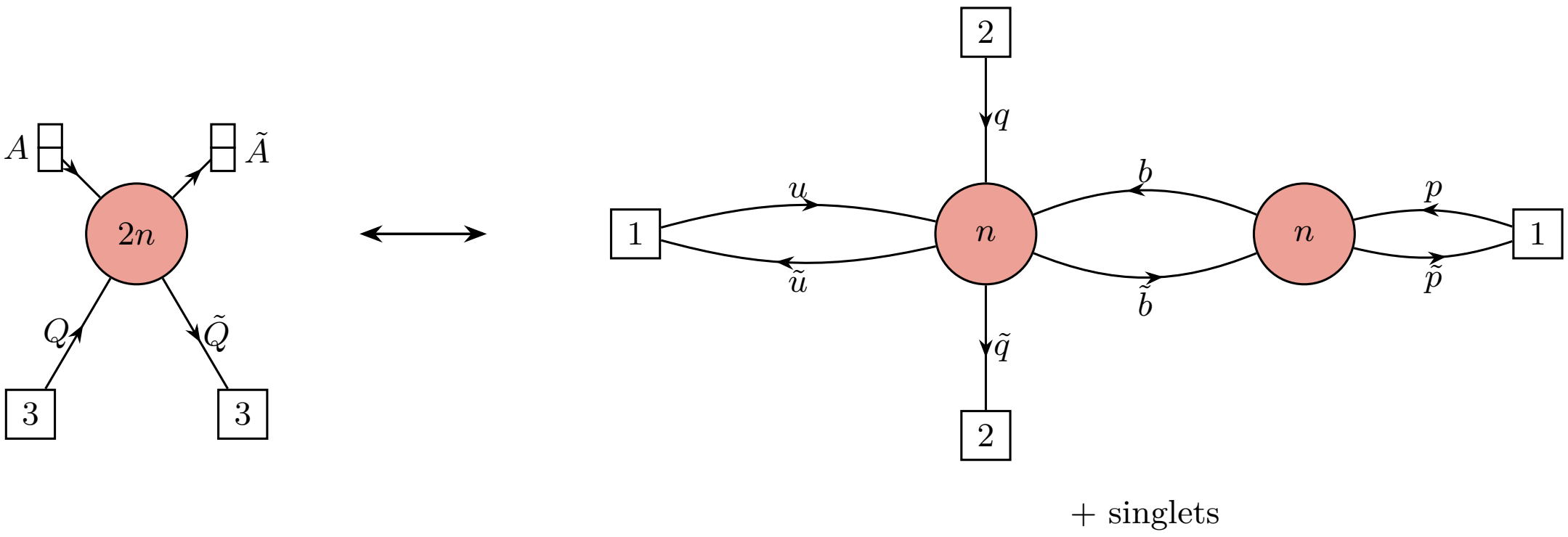
\begin{figure}[tb]
\centering
\begingroup
\begin{paperdiagram}[\textwidth]
\begin{tikzpicture}
\begin{scope}
\node[su] (g) at (0,0) {$2n$};\asy{g}{135}{$A$}{bw}{left}\asy{g}{45}{$\At$}{fw}{right}
\node[fl] (q) at (-1,-1.7) {3};\node[fl] (t) at (1,-1.7) {3};\draw[fw] (q)--node[lb,left]{$Q$}(g);\draw[bw] (t)--node[lb,right]{$\Qt$}(g);
\W{0,-3.15}{4cm}{a}{$W=0$}
\end{scope}
\draw[<->,>=Stealth,line width=.7pt] (2.1,0)--(3.3,0);
\begin{scope}[shift={(8,0)}]
\node[su] (l) at (0,0) {$n$};\node[su] (r) at (3,0) {$n$};
\draw[bw] (l) to[bend left=22] node[lb,above]{$b$}(r);\draw[fw] (l) to[bend right=22] node[lb,below]{$\tilde b$}(r);
\node[fl] (q) at (0,1.9) {2};\node[fl] (t) at (0,-1.9) {2};\node[fl] (u) at (-3.3,0) {1};\node[fl] (p) at (5.2,0) {1};
\draw[fw] (q)--node[lb,right]{$q$}(l);\draw[bw] (t)--node[lb,right]{$\tilde q$}(l);
\draw[fw] (u) to[bend left=14] node[lb,above]{$u$}(l);\draw[bw] (u) to[bend right=14] node[lb,below]{$\tilde u$}(l);
\draw[fw] (p) to[bend right=16] node[lb,above]{$p$}(r);\draw[bw] (p) to[bend left=16] node[lb,below]{$\tilde p$}(r);
\node[font=\footnotesize] at (1.5,-2.65) {+ singlets};
\W{1.5,-3.15}{8cm}{b}{$W=T_++T_-+\dots$}
\end{scope}
\end{tikzpicture}
\end{paperdiagram}%
\endgroup
\caption{The first pair of dual theories in 3d. All the Chern--Simons levels vanish, and the gauge group of (b) is $\mathrm S(\U(n)\times\U(n))$. The flavor groups of $Q$ and $\Qt$ are broken to $\SU(2)$ by the choice of the flavor at the second node. The $6n$ singlets in (b) are $(M_j)_{1a}$, $(M_j)_{a1}$, $(P_l)_{23}$, $(\tilde P_l)_{23}$, $(B_{n-1})_{23}$ and $(\tilde B_{n-1})_{23}$, with $a=2,3$, $j=0,\ldots,n-1$ and $l=0,\ldots,n-2$. The full superpotential is in \eqref{eq:W3d}.}
\label{fig:flow3d}
\end{figure}

In order to find the dual theories we look at the other images of $\vec\beta$. There are $32$ of them, that split into $16+16$. In the first set there is a massive flavor, as in \eqref{eq:betaA5}, and the vacuum is at the origin. A representative of the second set is
\begin{equation}
\label{eq:betadual}
\vec\beta'=\tfrac12(1,-1,-1,-1\,|\,{-1},1,1,1)\,.
\end{equation}
In this case, before the flow, the dual theory is one of the self-dual frames of the previous sections, and its gauge group is still $\SU(2n)$. The masses in \eqref{eq:betadual} are such that three of the quarks $Q$ and three of the $\Qt$ are massless at $\sigma=\frac M2$, while the remaining $Q$ and $\Qt$ are massless at $\sigma=-\frac M2$. The vacuum is at $\sigma=\frac M2(1^n,(-1)^n)$, and the gauge group is broken as
\begin{equation}
\label{eq:higgs3d}
\SU(2n)\ \longrightarrow\ \mathrm S(\U(n)\times\U(n))\,.
\end{equation}
At low energy there are then three light flavors $(u,q_a)$ and $(\tilde u,\tilde q_a)$ charged under the first $\U(n)$, and one light flavor $(p,\tilde p)$ charged under the second one. Each antisymmetric of $\SU(2n)$ decomposes into the antisymmetrics of the two $\U(n)$ factors, that are massive, and into a bifundamental, that is massless. In this way $A$ and $\At$ give the pair of bifundamentals $b$ and $\tilde b$. We obtain the duality in Figure \ref{fig:flow3d}. The electric theory is $\SU(2n)_0$ with $A$, $\At$, three flavors and $W=0$, while the superpotential of the dual theory is
\begin{equation}
\label{eq:W3d}
\begin{aligned}
W={}&T_++T_-+\sum_{j=0}^{n-1}\Big[(M_j)_{a1}\,\tilde q\,(\tilde bb)^{n-1-j}u+(M_j)_{1a}\,\tilde u\,(\tilde bb)^{n-1-j}q\Big]\\
&+\sum_{l=0}^{n-2}\Big[(P_l)_{23}\,\tilde u\,b\,(\tilde bb)^{n-2-l}\tilde p+(\tilde P_l)_{23}\,u\,\tilde b\,(b\tilde b)^{n-2-l}p\Big]\\
&+(B_{n-1})_{23}\,\tilde u\,\tilde b^{\,n-1}\tilde p+(\tilde B_{n-1})_{23}\,u\,b^{\,n-1}p\,,
\end{aligned}
\end{equation}
with $a=2,3$. The $6n$ singlets are the ones of \eqref{eq:WD6}, up to a permutation of the flavors, that do not contain heavy quarks. The gauge group $\mathrm S(\U(n)\times\U(n))$ has a single abelian factor, and there is then a single topological symmetry. We denote by $T_\pm$ the monopole operators with charge $\pm1$ under it, that have magnetic flux $\pm(1,0,\dots,0\,|\,0,\dots,0,-1)$ under the Cartan subgroup of the two $\U(n)$ factors. The origin of the two linear terms is discussed below. With respect to 4d the electric theory has one more abelian symmetry, that is the symmetry that is anomalous in 4d. It is restored because the KK monopole superpotential is not generated, as we explain below.

This duality generalizes some known results. For $n=1$ it is the duality between $\SU(2)$ with six doublets and $\U(1)$ with four flavors of \cite{Dimofte:2012pd}, and a vev for $\At$ gives the duality of \cite{Amariti:2018wht,Benvenuti:2018tale} between $\USp(2n)$ with six fundamentals and $\U(n)$ with an adjoint and four flavors. The corresponding identity between the partition functions, with the masses of the dual fields, is in appendix \ref{app:identities}.

We now explain the origin of the terms $T_\pm$. Similar superpotentials are known for the unitary theories that are obtained from the flow $\USp(2n)\to\U(n)$ \cite{Benini:2017dud,Amariti:2017monopole,Amariti:2018wht,Benvenuti:2018tale}. In that case the two linear terms are generated by the BPS monopole associated to the long simple root of $\USp(2n)$ and by the KK monopole, that is associated to the affine root. They have opposite charge under the topological symmetry of $\U(n)$. Here the gauge group is $\SU(2n)$, and the breaking \eqref{eq:higgs3d} leaves two unitary factors instead of one, but the mechanism is the same. Let us order the eigenvalues as $\sigma_1\ge\dots\ge\sigma_{2n}$, where the first $n$ are close to $\frac M2$ and the other ones to $-\frac M2$. The simple roots of $\SU(2n)$ are the ones of the two $\SU(n)$ factors and $\alpha_n$, that corresponds to the pair $(\sigma_n,\sigma_{n+1})$. The BPS monopole associated to $\alpha_n$ and the KK monopole, that corresponds to the pair $(\sigma_{2n},\sigma_1)$, are the only fundamental monopoles that are charged under the topological symmetry of $\mathrm S(\U(n)\times\U(n))$, with opposite charges. They give the terms $T_-$ and $T_+$. The two monopoles are on the same footing in the double scaling limit \cite{Amariti:2015mirrors,Amariti:2024scaling}, where the vev of $\sigma$ and the real masses are proportional to the inverse radius.

A monopole contributes to the superpotential if its only fermionic zero modes are the two gaugino zero modes \cite{Affleck:1982as}.
The zero modes of the matter fields are counted by the Callias index theorem and by its generalization on $\mathbb R^3\times S^1$ \cite{Callias:1978ye,Weinberg:2006rq,Nye:2000index,Aharony:1997bx,deBoer:1997dynamics,Poppitz:2008index,Csaki:2014cwa,Amariti:2018wht}. A fundamental or an antifundamental that is massless at $\sigma=\sigma_*$ has one zero mode in the BPS monopole associated to $\alpha_n$ if $\sigma_n>\sigma_*>\sigma_{n+1}$, and one zero mode in the KK monopole if $\sigma_*>\sigma_1$ or $\sigma_*<\sigma_{2n}$ \cite{Csaki:2017kk}. For the masses in \eqref{eq:betadual} all the quarks are massless at $\sigma=\pm\frac M2$. They are light fields of one of the two $\U(n)$ factors, and there are no zero modes from heavy fundamentals.

In the case of the antisymmetrics the number of zero modes depends on the region of the Coulomb branch \cite{Csaki:2014cwa}. For $n\geq2$ we consider the region
\begin{equation}
\label{eq:region}
\sigma=(s_1,\dots,s_n,-s_n,\dots,-s_1)\,,\qquad s_1>\dots>s_n>0\,,\qquad s_n<\frac M2<s_1\,,
\end{equation}
that is the one where the bifundamentals $b$ and $\tilde b$ have massless components. Under the $\SU(2)$ associated to $\alpha_n$ an antisymmetric decomposes into $2n-2$ doublets and singlets. The components of the doublets have masses $(s_n\pm s_i,-s_n\pm s_i)$ with $i<n$, and there is a zero mode only if the two masses have opposite sign. This never happens, because $s_i>s_n$. With the same counting we find that the BPS monopoles associated to the simple roots of the two $\SU(n)$ factors have $2n-2$ zero modes in total. This is already the number of zero modes of the 4d instanton, and also the KK monopole has then no zero modes from the antisymmetrics. We conclude that the two linear terms are generated for $n\geq2$. For $n=1$ we recover the monopole superpotential of \cite{Dimofte:2012pd}. The charges of the monopoles are consistent with this result. The contributions of the heavy fields cancel. From the eight light quarks, the bifundamentals and the gauginos we then obtain
\begin{equation}
\label{eq:chargeT}
\begin{aligned}
R[T_\pm]&=4-\frac12\sum_\Phi R[\Phi]-(n-1)(R[b]+R[\tilde b])=2\,,\\
F[T_\pm]&=-\frac12\sum_\Phi F[\Phi]-(n-1)(F[b]+F[\tilde b])=0\,,
\end{aligned}
\end{equation}
where the sums run over the eight light quarks and $F$ denotes any non-anomalous abelian flavor symmetry of the 4d theory. The last equalities follow from the cancellation of the mixed gauge anomalies in 4d.

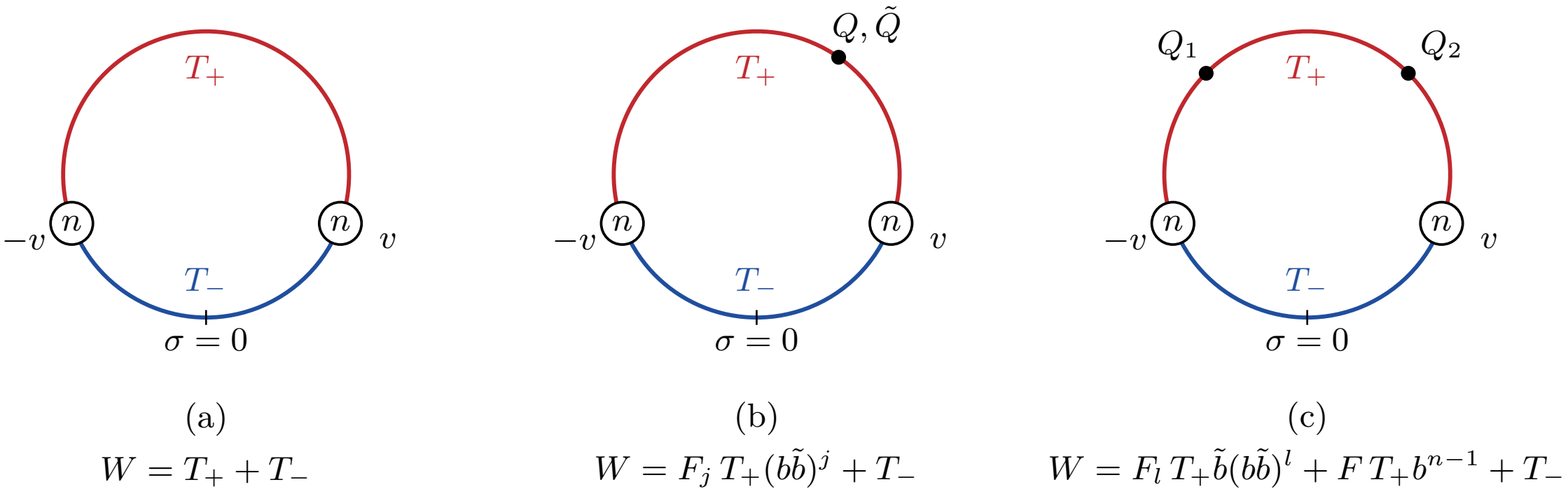
\begin{figure}[tb]
\centering
\begingroup
\definecolor{bps}{RGB}{31,78,158}\definecolor{kk}{RGB}{192,40,45}
\newcommand{\bt}{\tilde b}
\newcommand{\cerchio}{\draw[bps,line width=1.1pt] (0,0)+(200:1.35) arc (200:340:1.35);\draw[kk,line width=1.1pt] (0,0)+(-20:1.35) arc (-20:200:1.35);
 \foreach \a/\s in {200/-v,340/v} {\fill[white,draw=black,line width=.7pt] (\a:1.35) circle (.2);\node at (\a:1.35) {$n$};\node at (\a:1.83) {$\s$};}
 \draw[line width=.5pt] (0,-1.42)--(0,-1.28);\node[below] at (0,-1.42) {$\sigma=0$};
 \node[bps] at (0,-1.02) {$T_-$};\node[kk] at (0,.98) {$T_+$};}
\newcommand{\zero}[2]{\fill (#1:1.35) circle (.07);\node at (#1:1.72) {#2};}
\begin{paperdiagram}
\begin{tikzpicture}[every node/.style={font=\footnotesize,inner sep=1pt}]
\cerchio
\node[align=center] at (0,-2.55) {(a)\\[2pt]$W=T_++T_-$};
\begin{scope}[shift={(5.2,0)}]\cerchio\zero{55}{\ $Q,\Qt$}
\node[align=center] at (0,-2.55) {(b)\\[2pt]$W=F_j\,T_+(b\bt)^j+T_-$};\end{scope}
\begin{scope}[shift={(10.4,0)}]\cerchio\zero{45}{\ $Q_2$}\zero{135}{$Q_1$\ }
\node[align=center] at (0,-2.55) {(c)\\[2pt]$W=F_l\,T_+\bt(b\bt)^l+F\,T_+b^{n-1}+T_-$};\end{scope}
\end{tikzpicture}
\end{paperdiagram}%
\endgroup
\caption{The two monopoles in the vacuum with gauge group $\mathrm S(\U(n)\times\U(n))$, with $v=\frac M2$. The circle is the compact Coulomb branch, and the white dots are the two sets of $n$ eigenvalues. The BPS monopole corresponds to the values of $\sigma$ in blue and the KK monopole to the ones in red. The black dots are the points where the heavy quarks are massless, and $F$ are the flippers of the operators made of the heavy quarks.}
\label{fig:arcs}
\end{figure}

In the next flows, and also in the electric theory, there are heavy fundamentals that have zero modes in one of the two monopoles. Let us consider a heavy flavor $Q$ and $\Qt$, where both the fields are massless at the same value of $\sigma$. It gives two additional zero modes, and the corresponding linear term is not generated. In this case the monopole $T_\pm(b\tilde b)^j$ has the same charges as the meson $M_j$ of the heavy flavor. If this meson is flipped in 4d, its flipper is light and it couples to the dressed monopole. There is a similar effect when there are two heavy fundamentals that are massless at opposite values of $\sigma$, because their zero modes are in the same monopole. In this case the dressed monopoles have the same charges as the operators $P_l$ and $B_{n-1}$ made of the two heavy fields, and they couple to the corresponding flippers. The various cases are shown in Figure \ref{fig:arcs}.

In the electric theory the vacuum is at the origin and the gauge group is not broken. The heavy flavor has two zero modes in the KK monopole, and the superpotential $W_{\rm KK}$ is not generated. The mesons of the heavy flavor are replaced by the dressed monopoles $Y(A\At)^j$, where $Y$ is the Coulomb branch coordinate of $\SU(2n)$ \cite{Aharony:1997bx,Csaki:2014cwa}. In the dual theory they are mapped to $\tilde u\,(\tilde bb)^ju$.

We can now ask if the self-dualities in $W(A_5)$ give an enhancement of the global symmetry, as in 4d. The global symmetry of the electric theory is $\SU(3)_Q\times\SU(3)_T\times\U(1)^4\times\U(1)_R$, and $W(A_5)$ is the Weyl group of an $\SU(6)$ that contains $\SU(3)_Q\times\SU(3)_T$ and the symmetry that is anomalous in 4d. It gives $720/(3!)^2=20$ frames for each of the two theories. For $\SU(4)_0$ with three flavors one of these self-dualities appears in \cite{Nii:2018self}, where the monopoles are two of the singlets. The operators and their flippers are organized in representations of this group as in Table \ref{tab:enh3d}. The monopoles $Y(A\At)^j$ are necessary, because the nine mesons $M_j$ alone do not fill half of a representation, while together with $Y(A\At)^j$ they are half of the $\mathbf{20}$.

\begin{table}[tb]
\centering\small\renewcommand{\arraystretch}{1.35}
\begin{tabular}{@{}l|c|c@{}}
operators and flippers & $\SU(6)$ & range\\\hline
$B_{n-1}$,\ $\mathrm{Flip}[\tilde B_{n-1}]$ & $\mathbf6$ & \\\hline
$P_l$,\ $\mathrm{Flip}[\tilde P_{n-2-l}]$ & $\mathbf6$ & $0\le l\le n-2$\\\hline
$M_j$,\ $Y(A\At)^j$,\ $\mathrm{Flip}[M_{n-1-j}]$,\ $\mathrm{Flip}[Y(A\At)^{n-1-j}]$ & $\mathbf{20}$ & $0\le j\le n-1$
\end{tabular}
\caption{Operators and flippers of $\SU(2n)_0$ with three flavors in representations of $\SU(6)$. The conjugate representations are obtained by exchanging $B_{n-1}$ with $\tilde B_{n-1}$ and $P_l$ with $\tilde P_l$, while $B_n$, $\tilde B_n$ and $\Tr(A\At)^k$ are singlets.}
\label{tab:enh3d}
\end{table}

As in 4d the self-dualities hold for each $n$, but they become symmetries only if the flippers can be chosen in a way that is invariant under $W(A_5)$. This is possible for $n$ even, while for $n$ odd the operators with $j=\frac{n-1}2$ are an obstruction and only a subgroup is realized. Let us see how this works in the two cases.

For $n$ even we choose the same flippers as in \eqref{eq:enhSO12}. In the reduction the flippers of the mesons of the heavy flavor couple to the monopoles, and the operators $Y(A\At)^j$ with $2j<n-1$ are therefore flipped as well. In this way all the representations are complete and the partition function is invariant under $W(A_5)$. This suggests the enhancement
\begin{equation}
\label{eq:enhSU6}
\SU(3)_Q\times\SU(3)_T\times\U(1)^4\ \longrightarrow\ \SU(6)\times\U(1)^3\,.
\end{equation}
For $n$ odd the operators with $j=\frac{n-1}2$ are in the same representation as their own flippers, and together they are half of the pseudoreal representation $\mathbf{20}$. The situation is the same as for the $\mathbf{32}$ of $\mathrm{SO}(12)$ in 4d, and we can proceed as in \eqref{eq:enhSO10}. If we flip $Y(A\At)^{\frac{n-1}2}$ and the mesons $M_{(n-1)/2}$ with $\Qt_3$, the operators that are left and the flippers form the $\mathbf{10}$ of $\SU(5)$. This is the largest subgroup that is compatible with a choice of the flippers, and we expect
\begin{equation}
\label{eq:enhSU5}
\SU(3)_Q\times\SU(2)\times\U(1)^5\ \longrightarrow\ \SU(5)\times\U(1)^4\,.
\end{equation}
The two patterns \eqref{eq:enhSU6} and \eqref{eq:enhSU5} are the reductions of \eqref{eq:enhSO12} and \eqref{eq:enhSO10}.

\subsection{$\SU(2n+1)$}
\label{sec:3d-odd}

We now turn to $\SU(2n+1)$. In this case the whole Weyl group is manifest in the symplectic theory, and it is then convenient to start from there. The cancellation of the mixed gauge anomalies and the superpotential $W=\Ph_1X\Ph_2$ give
\begin{equation}
\label{eq:KKoddcharges}
\begin{aligned}
(2n-3)R[X]+\sum_{r=1}^8R[p_r]&=4\,,\\
(2n-3)F[X]+\sum_{r=1}^8F[p_r]&=0\,,
\end{aligned}
\end{equation}
in agreement with \eqref{eq:KKcharges} in the unitary theory. The group $W(A_7\times A_1)$ acts simply by permuting the eight fundamentals $p$ and by exchanging $\Ph_1$ and $\Ph_2$, and on the unitary side it gives the $70$ theories with gauge group $\SU(2n+1)$ of \eqref{eq:70}. We consider the direction
\begin{equation}
\label{eq:betaodd}
\vec\beta=(1,0,0,0,0,0,0,-1\,;\,0)\,,
\end{equation}
where the first eight entries refer to the real mass shifts of $p_r$ and the last one to the opposite real mass shifts of $\Ph_1$ and $\Ph_2$. This is a root of $\SU(8)$, and we have $W_P=W(A_5\times A_1)$ as in Figure \ref{fig:dynkin}(b). There are also other choices of $\vec\beta$, that preserve $W(A_7)$ and $W(A_3\times A_3)$, and we comment on them in section \ref{sec:3d-next}.

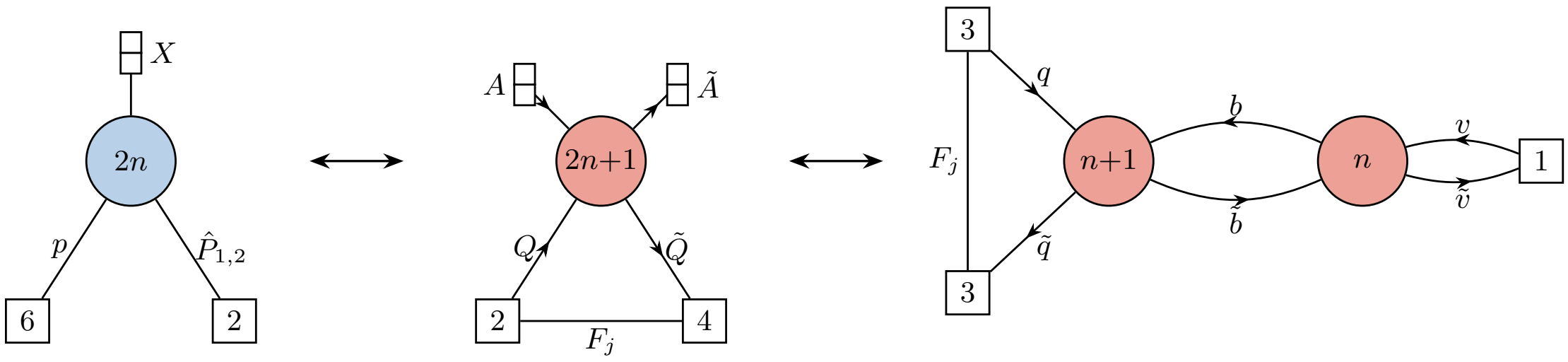
\begin{figure}[tb]
\centering
\begingroup
\begin{paperdiagram}[\textwidth]
\begin{tikzpicture}
\begin{scope}
\node[usp] (u) at (0,0) {$2n$};\asy{u}{90}{$X$}{ln}{right}
\node[fl] (p) at (-1.1,-1.7) {6};\node[fl] (h) at (1.1,-1.7) {2};\draw[ln] (p)--node[lb,left]{$p$}(u);\draw[ln] (h)--node[lb,right]{$\Ph_{1,2}$}(u);
\W{0,-2.5}{3.6cm}{a}{$W=\Ph_1X\Ph_2$}
\end{scope}
\draw[<->,>=Stealth,line width=.7pt] (1.9,0)--(2.9,0);
\begin{scope}[shift={(5,0)}]
\node[su] (g) at (0,0) {$2n{+}1$};\asy{g}{135}{$A$}{bw}{left}\asy{g}{45}{$\At$}{fw}{right}
\node[fl] (q) at (-1.1,-1.7) {2};\node[fl] (t) at (1.1,-1.7) {4};\draw[fw] (q)--node[lb,left]{$Q$}(g);\draw[bw] (t)--node[lb,right]{$\Qt$}(g);\draw[ln] (q)--node[lb,below]{$F_j$}(t);
\W{0,-2.5}{4.4cm}{b}{$W=F_j\,M_j+\dots$}
\end{scope}
\draw[<->,>=Stealth,line width=.7pt] (7,0)--(8,0);
\begin{scope}[shift={(10.4,0)}]
\node[su] (l) at (0,0) {$n{+}1$};\node[su] (r) at (2.7,0) {$n$};
\draw[bw] (l) to[bend left=24] node[lb,above]{$b$}(r);\draw[fw] (l) to[bend right=24] node[lb,below]{$\tilde b$}(r);
\node[fl] (q) at (-1.5,1.4) {3};\node[fl] (t) at (-1.5,-1.4) {3};\node[fl] (v) at (4.6,0) {1};
\draw[fw] (q)--node[lb,above right=-1pt]{$q$}(l);\draw[bw] (t)--node[lb,below right=-1pt]{$\tilde q$}(l);\draw[ln] (q)--node[lb,left]{$F_j$}(t);
\draw[fw] (v) to[bend right=18] node[lb,above]{$v$}(r);\draw[bw] (v) to[bend left=18] node[lb,below]{$\tilde v$}(r);
\W{1.4,-2.5}{6cm}{c}{$W=T_++T_-+F_j\,\tilde q\,(\tilde bb)^jq+\dots$}
\end{scope}
\end{tikzpicture}
\end{paperdiagram}%
\endgroup
\caption{The first set of dual theories in 3d for $\SU(2n+1)$. All the Chern--Simons levels vanish, and the gauge group of (c) is $\mathrm S(\U(n+1)\times\U(n))$. The lines between two flavor groups are the flippers $F_j$ of the mesons, and the dots are the terms with the other flippers.}
\label{fig:flow3dodd}
\end{figure}

In the symplectic theory we integrate out two fundamentals with opposite masses, and the vacuum is at the origin. What happens in the unitary theory depends on which fields these two fundamentals correspond to. If they are both in $p_Q$, or both in $p_T$, two fundamentals or two antifundamentals of $\SU(2n+1)$ are heavy, and the vacuum is at the origin. If instead one of them is in $p_Q$ and the other one in $p_T$ all the quarks are light, and the vacuum is at $\sigma=\frac M2(1^n,(-1)^{n+1})$, up to a shift that is fixed by the condition on the trace. We obtain then three dual theories, that are shown in Figure \ref{fig:flow3dodd}:
\begin{itemize}
\item[(a)] $\USp(2n)_0$ with $X$, six fundamentals $p$, $\Ph_{1,2}$ and $W=\Ph_1X\Ph_2$;
\item[(b)] $\SU(2n+1)_0$ with $A$, $\At$, two fundamentals $Q$ and four antifundamentals $\Qt$, where the operators $M_j$, $B_n$ and $\tilde B_n$ are flipped;
\item[(c)] $\mathrm S(\U(n+1)_0\times\U(n)_0)$ with bifundamentals $b$, $\tilde b$, three flavors $q$, $\tilde q$ at the first node and one flavor $v$, $\tilde v$ at the second node. The superpotential contains the linear terms $T_++T_-$, and the operators $\tilde q\,(\tilde bb)^jq$, $\tilde v\,(b\tilde b)^jv$, $b^nq$ and $\tilde b^{\,n}\tilde q$ are flipped.
\end{itemize}
In all the cases $0\le j\le n-1$. For $n\geq2$ the two linear terms in (c) are generated as for $\SU(2n)$, in the analogous region of the Coulomb branch with two blocks of $n+1$ and $n$ eigenvalues. For $n=1$ we count the zero modes of the BPS and KK monopoles on opposite sides of the locus where $v$ and $\tilde v$ become massless. The integral identities, with the map between the masses, are in appendix \ref{app:identities}. For $n=1$ the three theories are $\SU(2)$ with eight doublets, $\SU(3)_0$ with three fundamentals and five antifundamentals and $\mathrm S(\U(2)\times\U(1))$. The duality between the first two theories follows from the chiral duality of \cite{Nii:2018chiral} by considering five fundamentals and three antifundamentals of $\SU(2)$. The singlet $X$ flips the meson $\Ph_1\Ph_2$, where the two doublets belong to different sets of quarks. In the dual theory $X$ and the corresponding meson become massive, leaving the 14 singlets of \eqref{eq:idb}.

The map between the operators follows from the one in 4d. The flippers of the mesons of (b), and the ones of the mesons $\tilde q\,(\tilde bb)^jq$ of (c), are mapped to $p\,X^{n-1-j}p$, while the flippers of the baryons are mapped to $\Ph_{1,2}\,p$. There are also operators that in 4d contain the heavy fields, and that are replaced by monopoles. The flippers of $\tilde v\,(b\tilde b)^jv$ correspond to the monopoles $Y_{\USp}X^{n-1-j}$ of $\USp(2n)$, and in (b) the operators that contain the two heavy quarks are replaced by $Y\At(A\At)^l$ and $YA^{n-1}Q$, as in section \ref{sec:3d-even}.

As in 4d, the enhanced symmetry can be read directly from the symplectic theory. The group $\SU(6)\times\SU(2)\times\U(1)^2$ is manifest in (a), and it is an enhanced symmetry of the other two theories. If we denote by $\SU(3)_x\times\SU(3)_y$ the symmetry that rotates $q$ and $\tilde q$ in (c), without $\U(1)_R$ we have
\begin{equation}
\label{eq:enh3dodd}
\begin{array}{ll}
\text{(b)}\quad&\SU(2)_Q\times\SU(4)_T\times\U(1)^4\\[2pt]
\text{(c)}\quad&\SU(3)_x\times\SU(3)_y\times\U(1)^4
\end{array}
\ \longrightarrow\ \SU(6)\times\SU(2)\times\U(1)^2\,.
\end{equation}
The order of $W(A_5\times A_1)$ is $1440$. Of the $70$ frames of \eqref{eq:70}, $1440/(2!\,4!)=30$ flow to (b) and $1440/(3!)^2=40$ to (c), while there is a single frame for (a), where the whole group is manifest. Observe that in (c) the exchange of the two sets of three light fundamentals, together with the exchange of $\Ph_1$ and $\Ph_2$, amounts to charge conjugation, as can be seen from \eqref{eq:massc}. In four dimensions charge conjugation exchanges also the two massive fundamentals. If we identify the theories related by charge conjugation in three dimensions we are then left with $20$ frames for (c).

Unlike in the case of $\SU(2n)$, there is no obstruction, and the enhancement holds for each $n$. The reason is the same as in 4d. The operators $p\,X^jp$ and $\Ph_{1,2}\,p$ are in complete representations of $\SU(6)\times\SU(2)$, and the set of the flippers is invariant under $W(A_5\times A_1)$.

\subsection{The next levels}
\label{sec:3d-next}
The theories that we have found still have real masses that can be turned on, and in this way we obtain other dualities, associated to smaller parabolic subgroups. We organize them in levels, as in \cite{Amariti:2018wht,Benvenuti:2018tale}. The theory on the circle is at level 1, the first flow is at level 2, and starting from there each real mass reduces by one the rank of the global symmetry. In this analysis we consider only real masses that leave the antisymmetrics massless. The list of the flows that we give is not meant to be complete. Starting from level 3 we count the dual frames by considering the distinct maps of the masses of the light fields. Indeed, different dual frames of the previous level can give rise to the same map. For instance, each of the 20 frames of the unitary quiver in box 2 of Figure \ref{fig:netodddual} is obtained from one frame of (b) and two frames of (c) of section \ref{sec:3d-odd}.

Let us start from $\SU(2n)$. The flows that start from section \ref{sec:3d-even} are in Figure \ref{fig:neteven}, where each box is a set of dual theories. In each set there are quivers with gauge group $\mathrm S(\U(n)\times\U(n))$, and at each level there is also at least one set with $\SU(2n)_k$. We denote by $(f,\tilde f)$ the numbers of fundamentals and antifundamentals of $\SU(2n)$, and by $(f,\tilde f|f',\tilde f')$ the ones at the two nodes of the quivers. Let us describe the two flows that start from box 1. In the first one we integrate out an antifundamental of the electric theory. The images of this real mass under the Weyl group lead to two different models in the dual theory, and we have
\begin{equation}
\label{eq:box3}
\SU(2n)_{\frac12}\ (3,2)\ \leftrightarrow\ \mathrm S(\U(n)_{\frac12}\times\U(n)_{-\frac12})\ (3,2|1,0)\ \leftrightarrow\ \mathrm S(\U(n)_0\times\U(n)_0)\ (2,2|1,1)\,,
\end{equation}
that is box 3 of the figure. In the second one we give opposite real masses to $p$ and $\tilde p$. In this case the two models of box 1 flow to the same one, and what is left of the duality is the self-duality of box 2 under $W(A_5)$, with $20$ frames. The other flows are similar.

The monopole superpotentials of the unitary quivers are obtained by counting the zero modes of the heavy quarks in the two monopoles, as in section \ref{sec:3d-even}. The terms $T_+$ and $T_-$ are both linear only at level 2, because at the next levels some of the light quarks become heavy, and they have zero modes in at least one of the two monopoles. Starting from level 3 there is at most one linear term, while the other monopole, dressed by the bifundamentals, couples to the light flippers of the operators made of the heavy quarks. If there are no such flippers this coupling is absent.

The groups in the figure are the ones that leave the partition functions invariant. In order to have an enhancement of the global symmetry one has then to choose the flippers, and for each model the parity of $n$ has to be taken into account as in section \ref{sec:3d-even}.

\begin{figure}[p]
\centering
\begingroup
\definecolor{suc}{RGB}{232,240,250}\definecolor{fl}{RGB}{192,40,45}
\begin{paperdiagram}[\textwidth]
\begin{tikzpicture}[x=1cm,y=1cm,every node/.style={inner sep=0pt,font=\scriptsize},ln/.style={line width=.5pt},fl/.style={draw=fl,line width=.6pt,-{Stealth[length=1.7mm]}}]
\fill[black!15] (0,.1) rectangle (0.90,-21.980);
\draw[ln] (7.800,0) rectangle (11.600,-1.05);\draw[ln] (8.160,0)--++(0,-1.05);\node at (7.980,-.525){40};\node[align=center] at (9.880,-.525){$\mathrm{SU}(2n)$ on $\mathbb R^3\times S^1$\\[2pt]$(4,4)$,\ \ $W_{\rm KK}$};\node at (0.450,-.525){$D_6$};
\node[align=center] at (0.450,-3.020){level\\[1pt]2};
\node[align=center] at (0.450,-6.340){level\\[1pt]3};
\node[align=center] at (0.450,-10.420){level\\[1pt]4};
\node[align=center] at (0.450,-15.260){level\\[1pt]5};
\node[align=center] at (0.450,-20.100){level\\[1pt]6};
\draw[fl] (9.700,-1.05)--(9.700,-2.050);
\draw[fl] (9.233,-3.990)--(7.600,-4.990);
\draw[fl] (10.167,-3.990)--(11.800,-4.990);
\draw[fl] (7.600,-6.170)--(5.033,-8.690);
\draw[fl] (12.500,-7.690)--(13.900,-8.690);
\draw[fl] (11.100,-7.690)--(5.967,-8.690);
\draw[fl] (11.800,-7.690)--(9.700,-8.690);
\draw[fl] (13.900,-12.150)--(16.467,-13.150);
\draw[fl] (5.500,-10.630)--(2.933,-13.150);
\draw[fl] (10.540,-12.150)--(15.533,-13.150);
\draw[fl] (8.860,-12.150)--(3.867,-13.150);
\draw[fl] (9.980,-12.150)--(11.800,-13.150);
\draw[fl] (9.420,-12.150)--(7.600,-13.150);
\draw[fl] (16.000,-17.370)--(14.517,-18.370);
\draw[fl] (16.700,-17.370)--(16.950,-18.370);
\draw[fl] (15.300,-17.370)--(11.617,-18.370);
\draw[fl] (3.867,-15.090)--(4.883,-18.370);
\draw[fl] (2.933,-15.090)--(1.983,-18.370);
\draw[fl] (12.267,-15.850)--(13.583,-18.370);
\draw[fl] (11.333,-15.850)--(5.817,-18.370);
\draw[fl] (7.600,-15.850)--(8.250,-18.370);
\draw[fl] (8.300,-15.850)--(10.683,-18.370);
\draw[fl] (6.900,-15.850)--(2.917,-18.370);
\fill[black!15] (8.300,-2.050) rectangle ++(2.800,-0.420);\node[anchor=west,font=\scriptsize\bfseries] at (8.400,-2.260){1};\node at (9.700,-2.260){$A_{5}$};
\fill[suc] (8.660,-2.470) rectangle ++(2.440,-0.760);
\draw[ln] (8.300,-2.470)--++(2.800,0);\node at (8.480,-2.850){20};\node at (9.880,-2.680){$\mathrm{SU}(2n)_{0}$};\node at (9.880,-3.000){$(3,3)$};
\draw[ln] (8.300,-3.230)--++(2.800,0);\node at (8.480,-3.610){20};\node at (9.880,-3.440){$\mathrm{U}(n)_{\!0}{\times}\mathrm{U}(n)_{\!0}$};\node at (9.880,-3.760){$(3,3|1,1)$};
\draw[ln] (8.300,-2.050) rectangle ++(2.800,-1.940);\draw[ln] (8.660,-2.470)--++(0,-1.520);
\fill[black!15] (6.200,-4.990) rectangle ++(2.800,-0.420);\node[anchor=west,font=\scriptsize\bfseries] at (6.300,-5.200){2};\node at (7.600,-5.200){$A_{5}$};
\draw[ln] (6.200,-5.410)--++(2.800,0);\node at (6.380,-5.790){20};\node at (7.780,-5.620){$\mathrm{U}(n)_{\!0}{\times}\mathrm{U}(n)_{\!0}$};\node at (7.780,-5.940){$(3,3|0,0)$};
\draw[ln] (6.200,-4.990) rectangle ++(2.800,-1.180);\draw[ln] (6.560,-5.410)--++(0,-0.760);
\fill[black!15] (10.400,-4.990) rectangle ++(2.800,-0.420);\node[anchor=west,font=\scriptsize\bfseries] at (10.500,-5.200){3};\node at (11.800,-5.200){$A_{3}\times A_{1}$};
\fill[suc] (10.760,-5.410) rectangle ++(2.440,-0.760);
\draw[ln] (10.400,-5.410)--++(2.800,0);\node at (10.580,-5.790){4};\node at (11.980,-5.620){$\mathrm{SU}(2n)_{1/2}$};\node at (11.980,-5.940){$(3,2)$};
\draw[ln] (10.400,-6.170)--++(2.800,0);\node at (10.580,-6.550){4};\node at (11.980,-6.380){$\mathrm{U}(n)_{\!1/2}{\times}\mathrm{U}(n)_{\!-1/2}$};\node at (11.980,-6.700){$(3,2|1,0)$};
\draw[ln] (10.400,-6.930)--++(2.800,0);\node at (10.580,-7.310){12};\node at (11.980,-7.140){$\mathrm{U}(n)_{\!0}{\times}\mathrm{U}(n)_{\!0}$};\node at (11.980,-7.460){$(2,2|1,1)$};
\draw[ln] (10.400,-4.990) rectangle ++(2.800,-2.700);\draw[ln] (10.760,-5.410)--++(0,-2.280);
\fill[black!15] (12.500,-8.690) rectangle ++(2.800,-0.420);\node[anchor=west,font=\scriptsize\bfseries] at (12.600,-8.900){4};\node at (13.900,-8.900){$A_{1}^{3}$};
\fill[suc] (12.860,-9.110) rectangle ++(2.440,-0.760);
\draw[ln] (12.500,-9.110)--++(2.800,0);\node at (12.680,-9.490){2};\node at (14.080,-9.320){$\mathrm{SU}(2n)_{1}$};\node at (14.080,-9.640){$(2,2)$};
\draw[ln] (12.500,-9.870)--++(2.800,0);\node at (12.680,-10.250){2};\node at (14.080,-10.080){$\mathrm{U}(n)_{\!1}{\times}\mathrm{U}(n)_{\!-1}$};\node at (14.080,-10.400){$(2,2|0,0)$};
\draw[ln] (12.500,-10.630)--++(2.800,0);\node at (12.680,-11.010){2};\node at (14.080,-10.840){$\mathrm{U}(n)_{\!0}{\times}\mathrm{U}(n)_{\!1/2}$};\node at (14.080,-11.160){$(2,2|1,0)$};
\draw[ln] (12.500,-11.390)--++(2.800,0);\node at (12.680,-11.770){8};\node at (14.080,-11.600){$\mathrm{U}(n)_{\!0}{\times}\mathrm{U}(n)_{\!0}$};\node at (14.080,-11.920){$(1,1|1,1)$};
\draw[ln] (12.500,-8.690) rectangle ++(2.800,-3.460);\draw[ln] (12.860,-9.110)--++(0,-3.040);
\fill[black!15] (4.100,-8.690) rectangle ++(2.800,-0.420);\node[anchor=west,font=\scriptsize\bfseries] at (4.200,-8.900){5};\node at (5.500,-8.900){$A_{3}\times A_{1}$};
\draw[ln] (4.100,-9.110)--++(2.800,0);\node at (4.280,-9.490){4};\node at (5.680,-9.320){$\mathrm{U}(n)_{\!1/2}{\times}\mathrm{U}(n)_{\!0}$};\node at (5.680,-9.640){$(3,2|0,0)$};
\draw[ln] (4.100,-9.870)--++(2.800,0);\node at (4.280,-10.250){12};\node at (5.680,-10.080){$\mathrm{U}(n)_{\!0}{\times}\mathrm{U}(n)_{\!0}$};\node at (5.680,-10.400){$(2,2|0,0)$};
\draw[ln] (4.100,-8.690) rectangle ++(2.800,-1.940);\draw[ln] (4.460,-9.110)--++(0,-1.520);
\fill[black!15] (8.300,-8.690) rectangle ++(2.800,-0.420);\node[anchor=west,font=\scriptsize\bfseries] at (8.400,-8.900){6};\node at (9.700,-8.900){$A_{2}$};
\fill[suc] (8.660,-9.110) rectangle ++(2.440,-0.760);
\draw[ln] (8.300,-9.110)--++(2.800,0);\node at (8.480,-9.490){1};\node at (9.880,-9.320){$\mathrm{SU}(2n)_{1}$};\node at (9.880,-9.640){$(3,1)$};
\draw[ln] (8.300,-9.870)--++(2.800,0);\node at (8.480,-10.250){1};\node at (9.880,-10.080){$\mathrm{U}(n)_{\!1}{\times}\mathrm{U}(n)_{\!-1/2}$};\node at (9.880,-10.400){$(3,1|1,0)$};
\draw[ln] (8.300,-10.630)--++(2.800,0);\node at (8.480,-11.010){3};\node at (9.880,-10.840){$\mathrm{U}(n)_{\!1/2}{\times}\mathrm{U}(n)_{\!-1/2}$};\node at (9.880,-11.160){$(2,1|1,0)$};
\draw[ln] (8.300,-11.390)--++(2.800,0);\node at (8.480,-11.770){3};\node at (9.880,-11.600){$\mathrm{U}(n)_{\!1/2}{\times}\mathrm{U}(n)_{\!0}$};\node at (9.880,-11.920){$(2,1|1,1)$};
\draw[ln] (8.300,-8.690) rectangle ++(2.800,-3.460);\draw[ln] (8.660,-9.110)--++(0,-3.040);
\fill[black!15] (14.600,-13.150) rectangle ++(2.800,-0.420);\node[anchor=west,font=\scriptsize\bfseries] at (14.700,-13.360){7};\node at (16.000,-13.360){$A_{1}$};
\fill[suc] (14.960,-13.570) rectangle ++(2.440,-0.760);
\draw[ln] (14.600,-13.570)--++(2.800,0);\node at (14.780,-13.950){1};\node at (16.180,-13.780){$\mathrm{SU}(2n)_{3/2}$};\node at (16.180,-14.100){$(2,1)$};
\draw[ln] (14.600,-14.330)--++(2.800,0);\node at (14.780,-14.710){1};\node at (16.180,-14.540){$\mathrm{U}(n)_{\!3/2}{\times}\mathrm{U}(n)_{\!-1}$};\node at (16.180,-14.860){$(2,1|0,0)$};
\draw[ln] (14.600,-15.090)--++(2.800,0);\node at (14.780,-15.470){1};\node at (16.180,-15.300){$\mathrm{U}(n)_{\!1/2}{\times}\mathrm{U}(n)_{\!-1}$};\node at (16.180,-15.620){$(2,1|0,0)$};
\draw[ln] (14.600,-15.850)--++(2.800,0);\node at (14.780,-16.230){1};\node at (16.180,-16.060){$\mathrm{U}(n)_{\!1/2}{\times}\mathrm{U}(n)_{\!1/2}$};\node at (16.180,-16.380){$(2,1|0,1)$};
\draw[ln] (14.600,-16.610)--++(2.800,0);\node at (14.780,-16.990){2};\node at (16.180,-16.820){$\mathrm{U}(n)_{\!0}{\times}\mathrm{U}(n)_{\!1/2}$};\node at (16.180,-17.140){$(1,1|1,0)$};
\draw[ln] (14.600,-13.150) rectangle ++(2.800,-4.220);\draw[ln] (14.960,-13.570)--++(0,-3.800);
\fill[black!15] (2.000,-13.150) rectangle ++(2.800,-0.420);\node[anchor=west,font=\scriptsize\bfseries] at (2.100,-13.360){8};\node at (3.400,-13.360){$A_{2}$};
\draw[ln] (2.000,-13.570)--++(2.800,0);\node at (2.180,-13.950){1};\node at (3.580,-13.780){$\mathrm{U}(n)_{\!1}{\times}\mathrm{U}(n)_{\!0}$};\node at (3.580,-14.100){$(3,1|0,0)$};
\draw[ln] (2.000,-14.330)--++(2.800,0);\node at (2.180,-14.710){3};\node at (3.580,-14.540){$\mathrm{U}(n)_{\!1/2}{\times}\mathrm{U}(n)_{\!0}$};\node at (3.580,-14.860){$(2,1|0,0)$};
\draw[ln] (2.000,-13.150) rectangle ++(2.800,-1.940);\draw[ln] (2.360,-13.570)--++(0,-1.520);
\fill[black!15] (10.400,-13.150) rectangle ++(2.800,-0.420);\node[anchor=west,font=\scriptsize\bfseries] at (10.500,-13.360){9};\node at (11.800,-13.360){$A_{2}$};
\fill[suc] (10.760,-13.570) rectangle ++(2.440,-0.760);
\draw[ln] (10.400,-13.570)--++(2.800,0);\node at (10.580,-13.950){1};\node at (11.980,-13.780){$\mathrm{SU}(2n)_{3/2}$};\node at (11.980,-14.100){$(3,0)$};
\draw[ln] (10.400,-14.330)--++(2.800,0);\node at (10.580,-14.710){1};\node at (11.980,-14.540){$\mathrm{U}(n)_{\!3/2}{\times}\mathrm{U}(n)_{\!-1/2}$};\node at (11.980,-14.860){$(3,0|1,0)$};
\draw[ln] (10.400,-15.090)--++(2.800,0);\node at (10.580,-15.470){3};\node at (11.980,-15.300){$\mathrm{U}(n)_{\!0}{\times}\mathrm{U}(n)_{\!1/2}$};\node at (11.980,-15.620){$(2,0|1,0)$};
\draw[ln] (10.400,-13.150) rectangle ++(2.800,-2.700);\draw[ln] (10.760,-13.570)--++(0,-2.280);
\fill[black!15] (6.200,-13.150) rectangle ++(2.800,-0.420);\node[anchor=west,font=\scriptsize\bfseries] at (6.300,-13.360){10};\node at (7.600,-13.360){$A_{1}$};
\draw[ln] (6.200,-13.570)--++(2.800,0);\node at (6.380,-13.950){1};\node at (7.780,-13.780){$\mathrm{U}(n)_{\!1}{\times}\mathrm{U}(n)_{\!-1/2}$};\node at (7.780,-14.100){$(2,0|1,0)$};
\draw[ln] (6.200,-14.330)--++(2.800,0);\node at (6.380,-14.710){1};\node at (7.780,-14.540){$\mathrm{U}(n)_{\!1}{\times}\mathrm{U}(n)_{\!0}$};\node at (7.780,-14.860){$(2,0|1,1)$};
\draw[ln] (6.200,-15.090)--++(2.800,0);\node at (6.380,-15.470){2};\node at (7.780,-15.300){$\mathrm{U}(n)_{\!1}{\times}\mathrm{U}(n)_{\!-1/2}$};\node at (7.780,-15.620){$(1,1|1,0)$};
\draw[ln] (6.200,-13.150) rectangle ++(2.800,-2.700);\draw[ln] (6.560,-13.570)--++(0,-2.280);
\fill[black!15] (12.650,-18.370) rectangle ++(2.800,-0.420);\node[anchor=west,font=\scriptsize\bfseries] at (12.750,-18.580){11};\node at (14.050,-18.580){$A_{1}$};
\fill[suc] (13.010,-18.790) rectangle ++(2.440,-0.760);
\draw[ln] (12.650,-18.790)--++(2.800,0);\node at (12.830,-19.170){1};\node at (14.230,-19.000){$\mathrm{SU}(2n)_{2}$};\node at (14.230,-19.320){$(2,0)$};
\draw[ln] (12.650,-19.550)--++(2.800,0);\node at (12.830,-19.930){1};\node at (14.230,-19.760){$\mathrm{U}(n)_{\!2}{\times}\mathrm{U}(n)_{\!-1}$};\node at (14.230,-20.080){$(2,0|0,0)$};
\draw[ln] (12.650,-20.310)--++(2.800,0);\node at (12.830,-20.690){1};\node at (14.230,-20.520){$\mathrm{U}(n)_{\!0}{\times}\mathrm{U}(n)_{\!1}$};\node at (14.230,-20.840){$(2,0|0,0)$};
\draw[ln] (12.650,-21.070)--++(2.800,0);\node at (12.830,-21.450){2};\node at (14.230,-21.280){$\mathrm{U}(n)_{\!1/2}{\times}\mathrm{U}(n)_{\!1/2}$};\node at (14.230,-21.600){$(1,0|1,0)$};
\draw[ln] (12.650,-18.370) rectangle ++(2.800,-3.460);\draw[ln] (13.010,-18.790)--++(0,-3.040);
\fill[black!15] (3.950,-18.370) rectangle ++(2.800,-0.420);\node[anchor=west,font=\scriptsize\bfseries] at (4.050,-18.580){12};\node at (5.350,-18.580){$A_{2}$};
\draw[ln] (3.950,-18.790)--++(2.800,0);\node at (4.130,-19.170){1};\node at (5.530,-19.000){$\mathrm{U}(n)_{\!3/2}{\times}\mathrm{U}(n)_{\!0}$};\node at (5.530,-19.320){$(3,0|0,0)$};
\draw[ln] (3.950,-19.550)--++(2.800,0);\node at (4.130,-19.930){3};\node at (5.530,-19.760){$\mathrm{U}(n)_{\!0}{\times}\mathrm{U}(n)_{\!0}$};\node at (5.530,-20.080){$(2,0|0,0)$};
\draw[ln] (3.950,-18.370) rectangle ++(2.800,-1.940);\draw[ln] (4.310,-18.790)--++(0,-1.520);
\fill[black!15] (6.850,-18.370) rectangle ++(2.800,-0.420);\node[anchor=west,font=\scriptsize\bfseries] at (6.950,-18.580){13};\node at (8.250,-18.580){$\varnothing$};
\draw[ln] (6.850,-18.790)--++(2.800,0);\node at (7.030,-19.170){1};\node at (8.430,-19.000){$\mathrm{U}(n)_{\!3/2}{\times}\mathrm{U}(n)_{\!-1/2}$};\node at (8.430,-19.320){$(1,0|1,0)$};
\draw[ln] (6.850,-19.550)--++(2.800,0);\node at (7.030,-19.930){1};\node at (8.430,-19.760){$\mathrm{U}(n)_{\!3/2}{\times}\mathrm{U}(n)_{\!-1/2}$};\node at (8.430,-20.080){$(1,0|0,1)$};
\draw[ln] (6.850,-18.370) rectangle ++(2.800,-1.940);\draw[ln] (7.210,-18.790)--++(0,-1.520);
\fill[black!15] (15.550,-18.370) rectangle ++(2.800,-0.420);\node[anchor=west,font=\scriptsize\bfseries] at (15.650,-18.580){14};\node at (16.950,-18.580){$\varnothing$};
\fill[suc] (15.910,-18.790) rectangle ++(2.440,-0.760);
\draw[ln] (15.550,-18.790)--++(2.800,0);\node at (15.730,-19.170){1};\node at (17.130,-19.000){$\mathrm{SU}(2n)_{2}$};\node at (17.130,-19.320){$(1,1)$};
\draw[ln] (15.550,-19.550)--++(2.800,0);\node at (15.730,-19.930){1};\node at (17.130,-19.760){$\mathrm{U}(n)_{\!2}{\times}\mathrm{U}(n)_{\!-1}$};\node at (17.130,-20.080){$(1,1|0,0)$};
\draw[ln] (15.550,-20.310)--++(2.800,0);\node at (15.730,-20.690){1};\node at (17.130,-20.520){$\mathrm{U}(n)_{\!0}{\times}\mathrm{U}(n)_{\!1}$};\node at (17.130,-20.840){$(1,1|0,0)$};
\draw[ln] (15.550,-21.070)--++(2.800,0);\node at (15.730,-21.450){1};\node at (17.130,-21.280){$\mathrm{U}(n)_{\!1/2}{\times}\mathrm{U}(n)_{\!1/2}$};\node at (17.130,-21.600){$(1,0|0,1)$};
\draw[ln] (15.550,-18.370) rectangle ++(2.800,-3.460);\draw[ln] (15.910,-18.790)--++(0,-3.040);
\fill[black!15] (9.750,-18.370) rectangle ++(2.800,-0.420);\node[anchor=west,font=\scriptsize\bfseries] at (9.850,-18.580){15};\node at (11.150,-18.580){$A_{1}$};
\draw[ln] (9.750,-18.790)--++(2.800,0);\node at (9.930,-19.170){1};\node at (11.330,-19.000){$\mathrm{U}(n)_{\!1}{\times}\mathrm{U}(n)_{\!-1}$};\node at (11.330,-19.320){$(2,0|0,0)$};
\draw[ln] (9.750,-19.550)--++(2.800,0);\node at (9.930,-19.930){1};\node at (11.330,-19.760){$\mathrm{U}(n)_{\!1}{\times}\mathrm{U}(n)_{\!1/2}$};\node at (11.330,-20.080){$(2,0|0,1)$};
\draw[ln] (9.750,-20.310)--++(2.800,0);\node at (9.930,-20.690){2};\node at (11.330,-20.520){$\mathrm{U}(n)_{\!1/2}{\times}\mathrm{U}(n)_{\!-1/2}$};\node at (11.330,-20.840){$(1,0|0,1)$};
\draw[ln] (9.750,-18.370) rectangle ++(2.800,-2.700);\draw[ln] (10.110,-18.790)--++(0,-2.280);
\fill[black!15] (1.050,-18.370) rectangle ++(2.800,-0.420);\node[anchor=west,font=\scriptsize\bfseries] at (1.150,-18.580){16};\node at (2.450,-18.580){$A_{1}$};
\draw[ln] (1.050,-18.790)--++(2.800,0);\node at (1.230,-19.170){1};\node at (2.630,-19.000){$\mathrm{U}(n)_{\!1}{\times}\mathrm{U}(n)_{\!0}$};\node at (2.630,-19.320){$(2,0|0,0)$};
\draw[ln] (1.050,-19.550)--++(2.800,0);\node at (1.230,-19.930){2};\node at (2.630,-19.760){$\mathrm{U}(n)_{\!1}{\times}\mathrm{U}(n)_{\!0}$};\node at (2.630,-20.080){$(1,1|0,0)$};
\draw[ln] (1.050,-18.370) rectangle ++(2.800,-1.940);\draw[ln] (1.410,-18.790)--++(0,-1.520);
\end{tikzpicture}
\end{paperdiagram}%
\endgroup
\caption{The real mass flows of $\SU(2n)$ from $W(A_5)$, adopting the same pictorial representation of \cite{Amariti:2018wht}. Each box contains dual models, and the Weyl group is in the first row. The number on the left of each model is the number of dual frames. We denote by $\U(n)_k\times\U(n)_{k'}$ the group $\mathrm S(\U(n)_k\times\U(n)_{k'})$ with the bifundamentals $b$ and $\tilde b$, where $(f,\tilde f|f',\tilde f')$ are the numbers of fundamentals and antifundamentals at the two nodes. In the shaded rows the group is $\SU(2n)_k$ with $A$, $\At$ and $(f,\tilde f)$ quarks. The models are given up to parity and charge conjugation.}
\label{fig:neteven}
\end{figure}
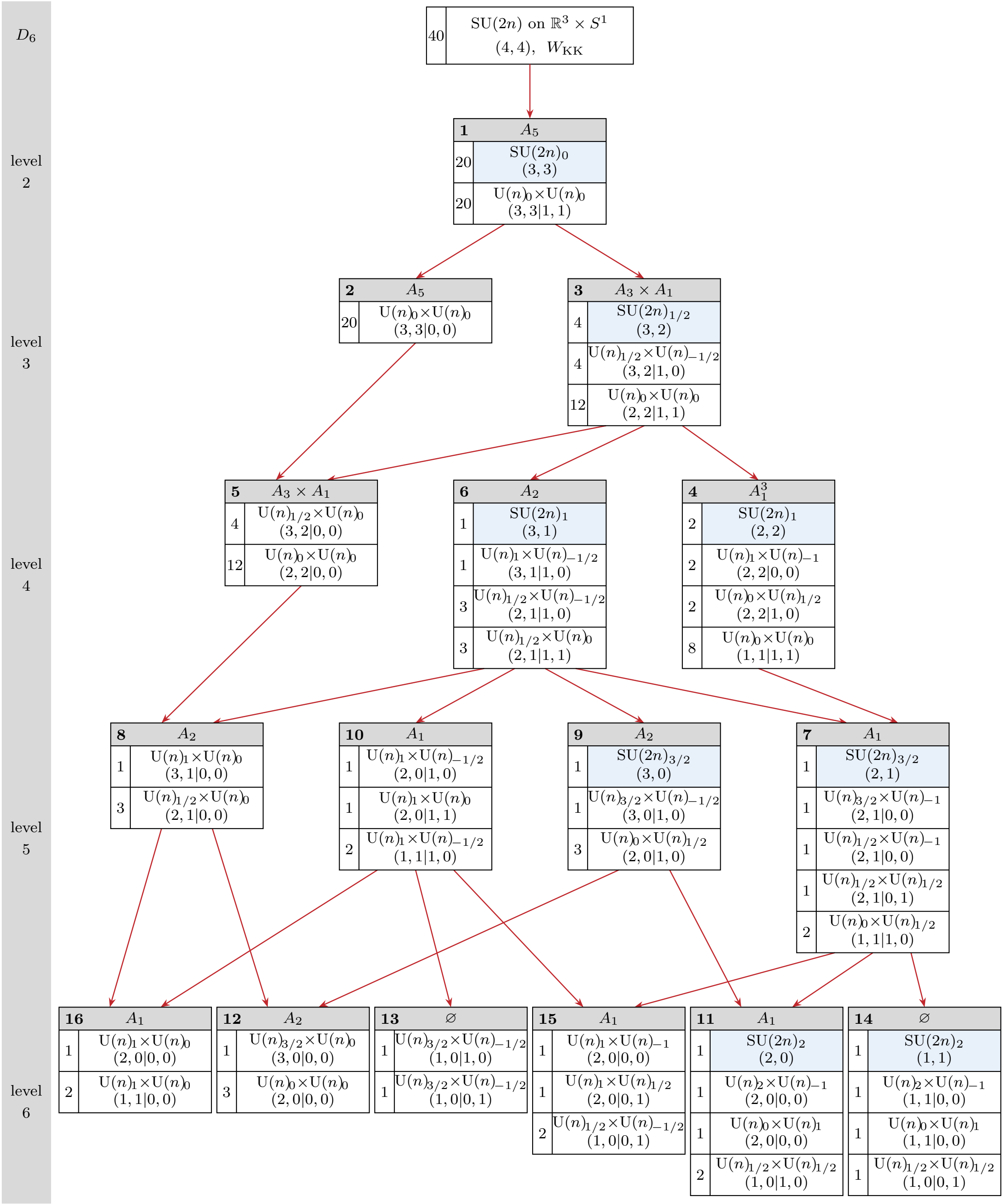

\begin{figure}[p]
\centering
\begingroup
\definecolor{suc}{RGB}{232,240,250}\definecolor{spc}{RGB}{250,240,224}\definecolor{fl}{RGB}{192,40,45}
\begin{paperdiagram}[.91\textwidth]
\begin{tikzpicture}[x=1cm,y=1cm,every node/.style={inner sep=0pt,font=\scriptsize},ln/.style={line width=.5pt},ed/.style={line width=.35pt,draw=black!65},fl/.style={draw=fl,line width=.6pt,-{Stealth[length=1.7mm]}}]

\fill[black!15] (0,.1) rectangle (.9,-12.250);\node[align=center] at (.45,-.525){$A_7$\\[1pt]$\times A_1$};
\node[align=center] at (.45,-2.640){level\\[1pt]2};
\node[align=center] at (.45,-4.870){level\\[1pt]3};
\node[align=center] at (.45,-7.100){level\\[1pt]4};
\node[align=center] at (.45,-9.330){level\\[1pt]5};
\node[align=center] at (.45,-11.560){level\\[1pt]6};
\draw[ln,fill=spc] (7.450,0) rectangle (10.850,-1.05);\node[align=center] at (9.150,-.525){$\mathrm{USp}(2n)$ on $\mathbb R^3\times S^1$\\[2pt]$(8;2)$};
\draw[fl] (8.300,-1.05)--(5.550,-2.050);
\draw[fl] (9.150,-1.05)--(9.150,-2.050);
\draw[fl] (10.000,-1.05)--(12.750,-2.050);
\draw[fl] (5.000,-3.230)--(3.750,-4.280);
\draw[fl] (5.550,-3.230)--(6.983,-4.280);
\draw[fl] (6.100,-3.230)--(10.583,-4.280);
\draw[fl] (3.200,-5.460)--(2.442,-6.510);
\draw[fl] (3.750,-5.460)--(4.758,-6.510);
\draw[fl] (4.300,-5.460)--(7.442,-6.510);
\draw[fl] (6.983,-5.460)--(5.492,-6.510);
\draw[fl] (7.717,-5.460)--(9.942,-6.510);
\draw[fl] (10.290,-5.460)--(8.175,-6.510);
\draw[fl] (11.610,-5.460)--(15.858,-6.510);
\draw[fl] (10.730,-5.460)--(10.492,-6.510);
\draw[fl] (11.170,-5.460)--(12.808,-6.510);
\draw[fl] (1.892,-7.690)--(2.442,-8.740);
\draw[fl] (2.442,-7.690)--(4.758,-8.740);
\draw[fl] (2.992,-7.690)--(7.442,-8.740);
\draw[fl] (4.758,-7.690)--(5.492,-8.740);
\draw[fl] (5.492,-7.690)--(9.832,-8.740);
\draw[fl] (7.258,-7.690)--(8.175,-8.740);
\draw[fl] (8.358,-7.690)--(15.492,-8.740);
\draw[fl] (7.808,-7.690)--(10.272,-8.740);
\draw[fl] (16.225,-7.690)--(16.225,-8.740);
\draw[fl] (15.492,-7.690)--(13.725,-8.740);
\draw[fl] (10.125,-7.690)--(10.712,-8.740);
\draw[fl] (10.858,-7.690)--(12.625,-8.740);
\draw[fl] (12.808,-7.690)--(11.152,-8.740);
\draw[fl] (13.542,-7.690)--(13.175,-8.740);
\draw[fl] (2.075,-9.920)--(1.883,-10.970);
\draw[fl] (2.808,-9.920)--(4.183,-10.970);
\draw[fl] (4.758,-9.920)--(2.617,-10.970);
\draw[fl] (5.492,-9.920)--(6.300,-10.970);
\draw[fl] (7.808,-9.920)--(6.850,-10.970);
\draw[fl] (7.258,-9.920)--(4.917,-10.970);
\draw[fl] (8.358,-9.920)--(8.783,-10.970);
\draw[fl] (15.638,-9.920)--(12.000,-10.970);
\draw[fl] (15.198,-9.920)--(9.517,-10.970);
\draw[fl] (16.518,-9.920)--(16.050,-10.970);
\draw[fl] (16.078,-9.920)--(13.750,-10.970);
\draw[fl] (10.125,-9.920)--(7.400,-10.970);
\draw[fl] (10.858,-9.920)--(10.900,-10.970);
\draw[fl] (13.175,-9.920)--(11.450,-10.970);
\draw[fl] (8.783,-3.230)--(7.717,-4.280);
\draw[fl] (9.517,-3.230)--(14.183,-4.280);
\draw[fl] (12.383,-3.230)--(11.317,-4.280);
\draw[fl] (13.117,-3.230)--(14.917,-4.280);
\draw[fl] (14.183,-5.460)--(11.042,-6.510);
\draw[fl] (14.917,-5.460)--(13.542,-6.510);
\fill[black!15] (4.450,-2.050) rectangle ++(2.200,-0.420);\fill[spc] (4.450,-2.470) rectangle ++(2.200,-0.760);\node[anchor=west,font=\scriptsize\bfseries] at (4.530,-2.260){1};\node at (5.650,-2.260){$A_{5}\times A_{1}$};\node at (5.550,-2.690){$\mathrm{USp}(2n)_{0}$};\node at (5.550,-3.010){$(6;2)$};\draw[ln] (4.450,-2.050) rectangle ++(2.200,-1.180);\draw[ln] (4.450,-2.470)--++(2.200,0);
\fill[black!15] (8.050,-2.050) rectangle ++(2.200,-0.420);\fill[spc] (8.050,-2.470) rectangle ++(2.200,-0.760);\node[anchor=west,font=\scriptsize\bfseries] at (8.130,-2.260){a};\node at (9.250,-2.260){$A_{7}$};\node at (9.150,-2.690){$\mathrm{USp}(2n)_{0}$};\node at (9.150,-3.010){$(8;0)$};\draw[ln,densely dashed] (8.050,-2.050) rectangle ++(2.200,-1.180);\draw[ln] (8.050,-2.470)--++(2.200,0);
\fill[black!15] (11.650,-2.050) rectangle ++(2.200,-0.420);\fill[spc] (11.650,-2.470) rectangle ++(2.200,-0.760);\node[anchor=west,font=\scriptsize\bfseries] at (11.730,-2.260){b};\node at (12.850,-2.260){$A_{3}^2$};\node at (12.750,-2.690){$\mathrm{U}(n)_{0}$};\node at (12.750,-3.010){$(4,4;1,1)$};\draw[ln,densely dashed] (11.650,-2.050) rectangle ++(2.200,-1.180);\draw[ln] (11.650,-2.470)--++(2.200,0);
\fill[black!15] (2.650,-4.280) rectangle ++(2.200,-0.420);\fill[spc] (2.650,-4.700) rectangle ++(2.200,-0.760);\node[anchor=west,font=\scriptsize\bfseries] at (2.730,-4.490){2};\node at (3.850,-4.490){$A_{4}\times A_{1}$};\node at (3.750,-4.920){$\mathrm{USp}(2n)_{1/2}$};\node at (3.750,-5.240){$(5;2)$};\draw[ln] (2.650,-4.280) rectangle ++(2.200,-1.180);\draw[ln] (2.650,-4.700)--++(2.200,0);
\fill[black!15] (6.250,-4.280) rectangle ++(2.200,-0.420);\fill[spc] (6.250,-4.700) rectangle ++(2.200,-0.760);\node[anchor=west,font=\scriptsize\bfseries] at (6.330,-4.490){3};\node at (7.450,-4.490){$A_{5}$};\node at (7.350,-4.920){$\mathrm{USp}(2n)_{0}$};\node at (7.350,-5.240){$(6;0)$};\draw[ln] (6.250,-4.280) rectangle ++(2.200,-1.180);\draw[ln] (6.250,-4.700)--++(2.200,0);
\fill[black!15] (9.850,-4.280) rectangle ++(2.200,-0.420);\fill[spc] (9.850,-4.700) rectangle ++(2.200,-0.760);\node[anchor=west,font=\scriptsize\bfseries] at (9.930,-4.490){4};\node at (11.050,-4.490){$A_{2}^2$};\node at (10.950,-4.920){$\mathrm{U}(n)_{0}$};\node at (10.950,-5.240){$(3,3;1,1)$};\draw[ln] (9.850,-4.280) rectangle ++(2.200,-1.180);\draw[ln] (9.850,-4.700)--++(2.200,0);
\fill[black!15] (13.450,-4.280) rectangle ++(2.200,-0.420);\fill[spc] (13.450,-4.700) rectangle ++(2.200,-0.760);\node[anchor=west,font=\scriptsize\bfseries] at (13.530,-4.490){c};\node at (14.650,-4.490){$A_{3}^2$};\node at (14.550,-4.920){$\mathrm{U}(n)_{0}$};\node at (14.550,-5.240){$(4,4;0,0)$};\draw[ln,densely dashed] (13.450,-4.280) rectangle ++(2.200,-1.180);\draw[ln] (13.450,-4.700)--++(2.200,0);
\fill[black!15] (1.342,-6.510) rectangle ++(2.200,-0.420);\fill[spc] (1.342,-6.930) rectangle ++(2.200,-0.760);\node[anchor=west,font=\scriptsize\bfseries] at (1.422,-6.720){5};\node at (2.542,-6.720){$A_{3}\times A_{1}$};\node at (2.442,-7.150){$\mathrm{USp}(2n)_{1}$};\node at (2.442,-7.470){$(4;2)$};\draw[ln] (1.342,-6.510) rectangle ++(2.200,-1.180);\draw[ln] (1.342,-6.930)--++(2.200,0);
\fill[black!15] (4.025,-6.510) rectangle ++(2.200,-0.420);\fill[spc] (4.025,-6.930) rectangle ++(2.200,-0.760);\node[anchor=west,font=\scriptsize\bfseries] at (4.105,-6.720){6};\node at (5.225,-6.720){$A_{4}$};\node at (5.125,-7.150){$\mathrm{USp}(2n)_{1/2}$};\node at (5.125,-7.470){$(5;0)$};\draw[ln] (4.025,-6.510) rectangle ++(2.200,-1.180);\draw[ln] (4.025,-6.930)--++(2.200,0);
\fill[black!15] (6.708,-6.510) rectangle ++(2.200,-0.420);\fill[spc] (6.708,-6.930) rectangle ++(2.200,-0.760);\node[anchor=west,font=\scriptsize\bfseries] at (6.788,-6.720){7};\node at (7.908,-6.720){$A_{2}\times A_{1}$};\node at (7.808,-7.150){$\mathrm{U}(n)_{1/2}$};\node at (7.808,-7.470){$(3,2;1,1)$};\draw[ln] (6.708,-6.510) rectangle ++(2.200,-1.180);\draw[ln] (6.708,-6.930)--++(2.200,0);
\fill[black!15] (9.392,-6.510) rectangle ++(2.200,-0.420);\fill[spc] (9.392,-6.930) rectangle ++(2.200,-0.760);\node[anchor=west,font=\scriptsize\bfseries] at (9.472,-6.720){9};\node at (10.592,-6.720){$A_{2}^2$};\node at (10.492,-7.150){$\mathrm{U}(n)_{0}$};\node at (10.492,-7.470){$(3,3;0,0)$};\draw[ln] (9.392,-6.510) rectangle ++(2.200,-1.180);\draw[ln] (9.392,-6.930)--++(2.200,0);
\fill[black!15] (12.075,-6.510) rectangle ++(2.200,-0.420);\fill[spc] (12.075,-6.930) rectangle ++(2.200,-0.760);\node[anchor=west,font=\scriptsize\bfseries] at (12.155,-6.720){10};\node at (13.275,-6.720){$A_{2}^2$};\node at (13.175,-7.150){$\mathrm{U}(n)_{0}$};\node at (13.175,-7.470){$(3,3;0,0)$};\draw[ln] (12.075,-6.510) rectangle ++(2.200,-1.180);\draw[ln] (12.075,-6.930)--++(2.200,0);
\fill[black!15] (14.758,-6.510) rectangle ++(2.200,-0.420);\fill[spc] (14.758,-6.930) rectangle ++(2.200,-0.760);\node[anchor=west,font=\scriptsize\bfseries] at (14.838,-6.720){8};\node at (15.958,-6.720){$A_{1}^2$};\node at (15.858,-7.150){$\mathrm{U}(n)_{0}$};\node at (15.858,-7.470){$(2,2;1,1)$};\draw[ln] (14.758,-6.510) rectangle ++(2.200,-1.180);\draw[ln] (14.758,-6.930)--++(2.200,0);
\fill[black!15] (1.342,-8.740) rectangle ++(2.200,-0.420);\fill[spc] (1.342,-9.160) rectangle ++(2.200,-0.760);\node[anchor=west,font=\scriptsize\bfseries] at (1.422,-8.950){11};\node at (2.542,-8.950){$A_{2}\times A_{1}$};\node at (2.442,-9.380){$\mathrm{USp}(2n)_{3/2}$};\node at (2.442,-9.700){$(3;2)$};\draw[ln] (1.342,-8.740) rectangle ++(2.200,-1.180);\draw[ln] (1.342,-9.160)--++(2.200,0);
\fill[black!15] (4.025,-8.740) rectangle ++(2.200,-0.420);\fill[spc] (4.025,-9.160) rectangle ++(2.200,-0.760);\node[anchor=west,font=\scriptsize\bfseries] at (4.105,-8.950){12};\node at (5.225,-8.950){$A_{3}$};\node at (5.125,-9.380){$\mathrm{USp}(2n)_{1}$};\node at (5.125,-9.700){$(4;0)$};\draw[ln] (4.025,-8.740) rectangle ++(2.200,-1.180);\draw[ln] (4.025,-9.160)--++(2.200,0);
\fill[black!15] (6.708,-8.740) rectangle ++(2.200,-0.420);\fill[spc] (6.708,-9.160) rectangle ++(2.200,-0.760);\node[anchor=west,font=\scriptsize\bfseries] at (6.788,-8.950){13};\node at (7.908,-8.950){$A_{2}$};\node at (7.808,-9.380){$\mathrm{U}(n)_{1}$};\node at (7.808,-9.700){$(3,1;1,1)$};\draw[ln] (6.708,-8.740) rectangle ++(2.200,-1.180);\draw[ln] (6.708,-9.160)--++(2.200,0);
\fill[black!15] (9.392,-8.740) rectangle ++(2.200,-0.420);\fill[spc] (9.392,-9.160) rectangle ++(2.200,-0.760);\node[anchor=west,font=\scriptsize\bfseries] at (9.472,-8.950){15};\node at (10.592,-8.950){$A_{2}\times A_{1}$};\node at (10.492,-9.380){$\mathrm{U}(n)_{1/2}$};\node at (10.492,-9.700){$(3,2;0,0)$};\draw[ln] (9.392,-8.740) rectangle ++(2.200,-1.180);\draw[ln] (9.392,-9.160)--++(2.200,0);
\fill[black!15] (12.075,-8.740) rectangle ++(2.200,-0.420);\fill[spc] (12.075,-9.160) rectangle ++(2.200,-0.760);\node[anchor=west,font=\scriptsize\bfseries] at (12.155,-8.950){16};\node at (13.275,-8.950){$A_{1}^2$};\node at (13.175,-9.380){$\mathrm{U}(n)_{0}$};\node at (13.175,-9.700){$(2,2;0,0)$};\draw[ln] (12.075,-8.740) rectangle ++(2.200,-1.180);\draw[ln] (12.075,-9.160)--++(2.200,0);
\fill[black!15] (14.758,-8.740) rectangle ++(2.200,-0.420);\fill[spc] (14.758,-9.160) rectangle ++(2.200,-0.760);\node[anchor=west,font=\scriptsize\bfseries] at (14.838,-8.950){14};\node at (15.958,-8.950){$A_{1}$};\node at (15.858,-9.380){$\mathrm{U}(n)_{1/2}$};\node at (15.858,-9.700){$(2,1;1,1)$};\draw[ln] (14.758,-8.740) rectangle ++(2.200,-1.180);\draw[ln] (14.758,-9.160)--++(2.200,0);
\fill[black!15] (1.150,-10.970) rectangle ++(2.200,-0.420);\fill[spc] (1.150,-11.390) rectangle ++(2.200,-0.760);\node[anchor=west,font=\scriptsize\bfseries] at (1.230,-11.180){17};\node at (2.350,-11.180){$A_{2}$};\node at (2.250,-11.610){$\mathrm{USp}(2n)_{3/2}$};\node at (2.250,-11.930){$(3;0)$};\draw[ln] (1.150,-10.970) rectangle ++(2.200,-1.180);\draw[ln] (1.150,-11.390)--++(2.200,0);
\fill[black!15] (3.450,-10.970) rectangle ++(2.200,-0.420);\fill[spc] (3.450,-11.390) rectangle ++(2.200,-0.760);\node[anchor=west,font=\scriptsize\bfseries] at (3.530,-11.180){20};\node at (4.650,-11.180){$A_{2}$};\node at (4.550,-11.610){$\mathrm{U}(n)_{3/2}$};\node at (4.550,-11.930){$(3,0;1,1)$};\draw[ln] (3.450,-10.970) rectangle ++(2.200,-1.180);\draw[ln] (3.450,-11.390)--++(2.200,0);
\fill[black!15] (5.750,-10.970) rectangle ++(2.200,-0.420);\fill[spc] (5.750,-11.390) rectangle ++(2.200,-0.760);\node[anchor=west,font=\scriptsize\bfseries] at (5.830,-11.180){18};\node at (6.950,-11.180){$A_{2}$};\node at (6.850,-11.610){$\mathrm{U}(n)_{1}$};\node at (6.850,-11.930){$(3,1;0,0)$};\draw[ln] (5.750,-10.970) rectangle ++(2.200,-1.180);\draw[ln] (5.750,-11.390)--++(2.200,0);
\fill[black!15] (8.050,-10.970) rectangle ++(2.200,-0.420);\fill[spc] (8.050,-11.390) rectangle ++(2.200,-0.760);\node[anchor=west,font=\scriptsize\bfseries] at (8.130,-11.180){21};\node at (9.250,-11.180){$A_{1}$};\node at (9.150,-11.610){$\mathrm{U}(n)_{1}$};\node at (9.150,-11.930){$(2,0;1,1)$};\draw[ln] (8.050,-10.970) rectangle ++(2.200,-1.180);\draw[ln] (8.050,-11.390)--++(2.200,0);
\fill[black!15] (10.350,-10.970) rectangle ++(2.200,-0.420);\fill[spc] (10.350,-11.390) rectangle ++(2.200,-0.760);\node[anchor=west,font=\scriptsize\bfseries] at (10.430,-11.180){19};\node at (11.550,-11.180){$A_{1}$};\node at (11.450,-11.610){$\mathrm{U}(n)_{1/2}$};\node at (11.450,-11.930){$(2,1;0,0)$};\draw[ln] (10.350,-10.970) rectangle ++(2.200,-1.180);\draw[ln] (10.350,-11.390)--++(2.200,0);
\fill[black!15] (12.650,-10.970) rectangle ++(2.200,-0.420);\fill[spc] (12.650,-11.390) rectangle ++(2.200,-0.760);\node[anchor=west,font=\scriptsize\bfseries] at (12.730,-11.180){23};\node at (13.850,-11.180){$A_{1}$};\node at (13.750,-11.610){$\mathrm{U}(n)_{0}$};\node at (13.750,-11.930){$(2,0;1,1)$};\draw[ln] (12.650,-10.970) rectangle ++(2.200,-1.180);\draw[ln] (12.650,-11.390)--++(2.200,0);
\fill[black!15] (14.950,-10.970) rectangle ++(2.200,-0.420);\fill[spc] (14.950,-11.390) rectangle ++(2.200,-0.760);\node[anchor=west,font=\scriptsize\bfseries] at (15.030,-11.180){22};\node at (16.150,-11.180){$\varnothing$};\node at (16.050,-11.610){$\mathrm{U}(n)_{1}$};\node at (16.050,-11.930){$(1,1;1,1)$};\draw[ln] (14.950,-10.970) rectangle ++(2.200,-1.180);\draw[ln] (14.950,-11.390)--++(2.200,0);
\end{tikzpicture}
\end{paperdiagram}%
\endgroup
\caption{The real mass flows of the symplectic dual of $\SU(2n+1)$. The Weyl group is in the first row of each box. The groups $\USp(2n)_k$ have an antisymmetric $X$, and $(f;\hat f)$ are the numbers of fundamentals $p$ and $\Ph$. The groups $\U(n)_k$ have an adjoint $X$, and $(f,\tilde f;\hat f,\hat{\tilde f})$ are the numbers of fundamentals and antifundamentals of the two types. The dashed boxes, that are denoted by letters, are not reached from the first flow.}
\label{fig:netodd}

\bigskip\bigskip
\begingroup
\definecolor{suc}{RGB}{232,240,250}\definecolor{spc}{RGB}{250,240,224}\definecolor{fl}{RGB}{192,40,45}
\begin{paperdiagram}[.91\textwidth]
\begin{tikzpicture}[x=1cm,y=1cm,every node/.style={inner sep=0pt,font=\scriptsize},ln/.style={line width=.5pt},ed/.style={line width=.35pt,draw=black!65},fl/.style={draw=fl,line width=.6pt,-{Stealth[length=1.7mm]}}]

\fill[black!15] (0,.1) rectangle (.9,-8.620);
\draw[ln] (6.700,0) rectangle (11.700,-1.05);\draw[ln] (7.120,0)--++(0,-1.05);\node at (6.910,-.525){70};\node[align=center] at (9.410,-.525){$\mathrm{SU}(2n{+}1)$ or $\mathrm{USp}(2n)$ on $\mathbb R^3\times S^1$\\[2pt]$(4,4)$\quad or\quad$(8;2)$};\node[align=center] at (.45,-.525){$A_7$\\[1pt]$\times A_1$};
\node[align=center] at (.45,-2.855){level\\[1pt]2};
\node[align=center] at (.45,-6.590){level\\[1pt]3};
\draw[fl] (9.200,-1.05)--(9.200,-2.000);
\draw[fl] (7.950,-3.710)--(3.750,-4.660);
\draw[fl] (9.200,-3.710)--(8.750,-4.660);
\draw[fl] (10.450,-3.710)--(14.350,-4.660);
\fill[black!15] (6.700,-2.000) rectangle ++(5.000,-0.420);\node[anchor=west,font=\scriptsize\bfseries] at (6.800,-2.210){1};\node at (9.200,-2.210){$A_{5}\times A_{1}$};
\fill[spc] (7.120,-2.420) rectangle ++(4.580,-0.430);
\draw[ln] (6.700,-2.420)--++(5.000,0);\node at (6.910,-2.635){1};
\node[anchor=west] at (7.200,-2.635){$\mathrm{USp}(2n)_{0}$};\node[anchor=east] at (11.620,-2.635){$(6;2)$};
\fill[suc] (7.120,-2.850) rectangle ++(4.580,-0.430);
\draw[ln] (6.700,-2.850)--++(5.000,0);\node at (6.910,-3.065){30};
\node[anchor=west] at (7.200,-3.065){$\mathrm{SU}(2n{+}1)_{0}$};\node[anchor=east] at (11.620,-3.065){$(2,4)$};
\draw[ln] (6.700,-3.280)--++(5.000,0);\node at (6.910,-3.495){40};
\node[anchor=west] at (7.200,-3.495){$\mathrm S(\mathrm{U}(n{+}1)_{\!0}{\times}\mathrm{U}(n)_{\!0})$};\node[anchor=east] at (11.620,-3.495){$(3,3|1,1)$};
\draw[ln] (6.700,-2.000) rectangle ++(5.000,-1.710);\draw[ln] (7.120,-2.420)--++(0,-1.290);
\fill[black!15] (1.150,-4.660) rectangle ++(5.200,-0.420);\node[anchor=west,font=\scriptsize\bfseries] at (1.250,-4.870){2};\node at (3.750,-4.870){$A_{4}\times A_{1}$};
\fill[spc] (1.570,-5.080) rectangle ++(4.780,-0.430);
\draw[ln] (1.150,-5.080)--++(5.200,0);\node at (1.360,-5.295){1};
\node[anchor=west] at (1.650,-5.295){$\mathrm{USp}(2n)_{1/2}$};\node[anchor=east] at (6.270,-5.295){$(5;2)$};
\fill[suc] (1.570,-5.510) rectangle ++(4.780,-0.430);
\draw[ln] (1.150,-5.510)--++(5.200,0);\node at (1.360,-5.725){10};
\node[anchor=west] at (1.650,-5.725){$\mathrm{SU}(2n{+}1)_{1/2}$};\node[anchor=east] at (6.270,-5.725){$(1,4)$};
\draw[ln] (1.150,-5.940)--++(5.200,0);\node at (1.360,-6.155){20};
\node[anchor=west] at (1.650,-6.155){$\mathrm S(\mathrm{U}(n{+}1)_{\!1/2}{\times}\mathrm{U}(n)_{\!-1/2})$};\node[anchor=east] at (6.270,-6.155){$(3,2|1,0)$};
\draw[ln] (1.150,-4.660) rectangle ++(5.200,-1.710);\draw[ln] (1.570,-5.080)--++(0,-1.290);
\fill[black!15] (6.650,-4.660) rectangle ++(4.200,-0.420);\node[anchor=west,font=\scriptsize\bfseries] at (6.750,-4.870){3};\node at (8.750,-4.870){$A_{5}$};
\fill[spc] (7.070,-5.080) rectangle ++(3.780,-0.430);
\draw[ln] (6.650,-5.080)--++(4.200,0);\node at (6.860,-5.295){1};
\node[anchor=west] at (7.150,-5.295){$\mathrm{USp}(2n)_{0}$};\node[anchor=east] at (10.770,-5.295){$(6;0)$};
\draw[ln] (6.650,-5.510)--++(4.200,0);\node at (6.860,-5.725){20};
\node[anchor=west] at (7.150,-5.725){$\mathrm{U}(n)_{\!0}{\times}\mathrm{U}(n)_{\!0}$};\node[anchor=east] at (10.770,-5.725){$(3,3|1,1)$};
\draw[ln] (6.650,-4.660) rectangle ++(4.200,-1.280);\draw[ln] (7.070,-5.080)--++(0,-0.860);
\fill[black!15] (11.150,-4.660) rectangle ++(6.400,-0.420);\node[anchor=west,font=\scriptsize\bfseries] at (11.250,-4.870){4};\node at (14.350,-4.870){$A_{2}^2$};
\fill[spc] (11.570,-5.080) rectangle ++(5.980,-0.430);
\draw[ln] (11.150,-5.080)--++(6.400,0);\node at (11.360,-5.295){1};
\node[anchor=west] at (11.650,-5.295){$\mathrm{U}(n)_{0}$};\node[anchor=east] at (17.470,-5.295){$(3,3;1,1)$};
\fill[suc] (11.570,-5.510) rectangle ++(5.980,-0.430);
\draw[ln] (11.150,-5.510)--++(6.400,0);\node at (11.360,-5.725){3};
\node[anchor=west] at (11.650,-5.725){$\mathrm{SU}(2n{+}1)_{1/2}$};\node[anchor=east] at (17.470,-5.725){$(2,3)$};
\draw[ln] (11.150,-5.940)--++(6.400,0);\node at (11.360,-6.155){3};
\node[anchor=west] at (11.650,-6.155){$\mathrm S(\mathrm{U}(2n)_{\!1/2}{\times}\mathrm{U}(1)_{\!-1/2})$};\node[anchor=east] at (17.470,-6.155){$(3,2|1,0)$};
\draw[ln] (11.150,-6.370)--++(6.400,0);\node at (11.360,-6.585){1};
\node[anchor=west] at (11.650,-6.585){$\mathrm S(\mathrm{U}(n{+}1)_{\!0}{\times}\mathrm{U}(n)_{\!0})$};\node[anchor=east] at (17.470,-6.585){$(3,3|0,0)$};
\draw[ln] (11.150,-6.800)--++(6.400,0);\node at (11.360,-7.015){9};
\node[anchor=west] at (11.650,-7.015){$\mathrm S(\mathrm{U}(n{+}1)_{\!0}{\times}\mathrm{U}(n)_{\!0})$};\node[anchor=east] at (17.470,-7.015){$(2,2|1,1)$};
\draw[ln] (11.150,-7.230)--++(6.400,0);\node at (11.360,-7.445){9};
\node[anchor=west] at (11.650,-7.445){$\mathrm S(\mathrm{U}(n{+}1)_{\!1/2}{\times}\mathrm{U}(n)_{\!-1/2})$};\node[anchor=east] at (17.470,-7.445){$(2,1|2,1)$};
\draw[ln] (11.150,-7.660)--++(6.400,0);\node at (11.360,-7.875){1};
\node[anchor=west] at (11.650,-7.875){$\mathrm S(\mathrm{U}(n{+}1)_{\!0}{\times}\mathrm{U}(1)_{\!0}{\times}\mathrm{U}(n{-}1)_{\!0})$};\node[anchor=east] at (17.470,-7.875){$(3,3|1,1|0,0)$};
\draw[ln] (11.150,-8.090)--++(6.400,0);\node at (11.360,-8.305){9};
\node[anchor=west] at (11.650,-8.305){$\mathrm S(\mathrm{U}(n)_{\!0}{\times}\mathrm{U}(n)_{\!0}{\times}\mathrm{U}(1)_{\!0})$};\node[anchor=east] at (17.470,-8.305){$(2,2|1,1|1,1)$};
\draw[ln] (11.150,-4.660) rectangle ++(6.400,-3.860);\draw[ln] (11.570,-5.080)--++(0,-3.440);
\end{tikzpicture}
\end{paperdiagram}%
\endgroup
\caption{The dual theories of $\SU(2n+1)$ up to level 3, with the conventions of Figure \ref{fig:neteven}. In the first row of each box there is the model of Figure \ref{fig:netodd}. The group $\SU(2n+1)$ and the node $\U(2n)$ have $A$ and $\At$. The symbol $\mathrm S$ is absent when an eigenvalue decouples from the light matter.}
\label{fig:netodddual}
\end{figure}

We now turn to $\SU(2n+1)$. In this case it is enough to follow the symplectic theory. At each level there is a model with gauge group $\USp(2n)$ and an antisymmetric, or $\U(n)$ and an adjoint, where the whole parabolic subgroup is a manifest symmetry. The flows of this model are in Figure \ref{fig:netodd}. The figure contains also the models that are obtained from the other two choices of $\vec\beta$ of section \ref{sec:3d-odd}, that are the dashed boxes. By a further real mass they flow to the models that we have already found.

The other theories of each set have gauge groups $\SU(2n+1)_k$ or products of two or three unitary groups, and their symmetries are enhanced as in \eqref{eq:enh3dodd}. We show them in Figure \ref{fig:netodddual} up to level 3. Two features are new with respect to $\SU(2n)$. First, there are quivers with three nodes, where one of the groups is $\U(1)$. It corresponds to an isolated eigenvalue, and it is not connected to the other nodes by bifundamentals. Second, for some of the $70$ theories with gauge group $\SU(2n+1)$ the vacuum is on the Higgs branch, where a vev for $A$ or $\At$ breaks the gauge group to $\USp(2n)$ or $\U(n)$. In these cases we do not find new theories but the models of \cite{Amariti:2018wht,Benvenuti:2018tale}, that are not shown in the figure.

The superpotentials of the symplectic models are in Table \ref{tab:Wsymp} up to level 4. They follow from the same counting of the zero modes, but the fields $\Ph_{1,2}$ give a further possibility. If they are heavy, and they are the only heavy fields with zero modes in one of the monopoles, the two additional zero modes are absorbed by the coupling $\Ph_1X\Ph_2$. This monopole, dressed by $X$, is then neutral and has $R=2$, and it appears linearly in the superpotential. This explains the difference between the boxes 9 and 10, that have the same matter content. In box 9 the fields $\Ph_{1,2}$ and the heavy fundamentals $p$ have zero modes in the same monopole, and the other one gives $W=T_-$. In box 10 they have zero modes in different monopoles, and we have $W=T_-X$.

Starting from level 5 we group in the same box theories with the same gauge group, matter content and Chern--Simons levels, even when their superpotentials are different. For instance, by integrating out an antifundamental with positive real mass in the theories of boxes 9 and 10 we obtain in both cases the theory of box 15, with $W=T_-$ and $W=T_-X$, respectively. The two superpotentials impose different mixings of the topological symmetry with the other abelian symmetries, including the $R$-symmetry.

\begin{table}[tb]
\centering\footnotesize\renewcommand{\arraystretch}{1.35}\setlength{\tabcolsep}{4.5pt}
\begin{tabular}{@{}c|l|l@{\quad\ }c|l|l@{}}
 box & model & $W$ & box & model & $W$\\\hline
1 & $\USp(2n)_0\ (6;2)$ & $\Ph_1X\Ph_2$ & 7 & $\U(n)_{\frac12}\ (3,2;1,1)$ & $\Ph_1X\Ph_2+T_-$\\
2 & $\USp(2n)_{\frac12}\ (5;2)$ & $\Ph_1X\Ph_2$ & 8 & $\U(n)_0\ (2,2;1,1)$ & $\Ph_1X\Ph_2$\\
3 & $\USp(2n)_0\ (6;0)$ & $0$ & 9 & $\U(n)_0\ (3,3;0,0)$ & $T_-$\\
4 & $\U(n)_0\ (3,3;1,1)$ & $\Ph_1X\Ph_2+T_-$ & 10 & $\U(n)_0\ (3,3;0,0)$ & $T_-X$\\\cline{4-6}
5 & $\USp(2n)_1\ (4;2)$ & $\Ph_1X\Ph_2$ & a & $\USp(2n)_0\ (8;0)$ & $Y_{\USp}X$\\
6 & $\USp(2n)_{\frac12}\ (5;0)$ & $0$ & b & $\U(n)_0\ (4,4;1,1)$ & $\Ph_1X\Ph_2+T_++T_-$\\
 & & & c & $\U(n)_0\ (4,4;0,0)$ & $T_+X+T_-$
\end{tabular}
\caption{Superpotentials of the models in Figure \ref{fig:netodd} up to level 4. In the first column of each half we give the box of the figure, where a, b and c are the dashed ones. The term $TX$ denotes a monopole dressed by one power of $X$.}
\label{tab:Wsymp}
\end{table}

The identities between the partition functions of the models in the figures can be obtained by the same argument of appendix \ref{app:identities}. For each flow one has to identify the vacua of the dual theories, and to check that the divergent phases cancel. When the Chern--Simons levels are large the integrals do not converge absolutely on the real axis, and as usual the contour has to be tilted in the direction where the gaussian factor decays \cite{Willett:2011gp,vandeBult:thesis}.

We conclude with two comments on the flows that are not in the figures. We have included the models with an isolated vacuum when the trial $R$-charge of the light quarks is $\frac12$. There are also models where it has to be smaller, and that we do not discuss here. The simplest one is $\SU(2n)_0$ with two flavors, that confines \cite{Csaki:2014cwa,Nii:2016jzi,Nii:2019ebv}. Moreover, the flows can be continued beyond level 6, up to theories without quarks, as in \cite{Amariti:2018wht,Benvenuti:2018tale}.

\section{Conclusions}

\label{sec:conclusions}

In this paper we have studied the enhancement of the global symmetry in $\SU(N)$ gauge theories with an antisymmetric flavor and four fundamental flavors. We have derived the self-dualities of these models by finding dual descriptions with symplectic gauge groups, both for $N=2n$ and for $N=2n+1$. For $\SU(2n)$ we have obtained in this way the self-dualities associated to the Weyl group of $D_6$, while for $\SU(2n+1)$ we have found a second self-duality, that leads to the enhancement to $\SU(8)\times\SU(2)\times\U(1)$.
The role of the flippers is different in the two cases. 
For $\SU(2n)$ the flippers can be chosen in agreement with all the self-dualities in $W(D_6)$ only for $n$ even. For $n$ odd there are mesons that are in the same representation of $\mathrm{SO}(12)$ as their flippers, and with our choice of the flippers the enhanced symmetry is smaller.
For $\SU(2n+1)$ there is instead a choice of the flippers compatible with both self-dualities for any $n$. The same distinction is visible also in 3d, where the self-dualities surviving the real mass flows generate parabolic subgroups of the 4d Weyl groups. For $\SU(2n)$ with three flavors the enhancement of the global symmetry is only suggested by the invariance of the partition function, and it would be interesting to compute the 3d superconformal index \cite{Bhattacharya:2008zy,Kim:2009wb,Imamura:2011su}, with the flippers discussed in section \ref{sec:3d}, and to verify the presence of the additional conserved currents.

One can also ask if the dual descriptions found here can be generalized to theories with more than four fundamental flavors. By adding flavors one can still deconfine the antisymmetrics, but we expect that the dual theories are quivers with more gauge nodes, as for $\USp(2n)$ with an antisymmetric and more than eight fundamentals \cite{Benvenuti:2020gvy,Bajeot:2022lah}, and that the structure of the self-dualities is lost. A dual description of this type was suggested in \cite{Pouliot:1995me} for $\SU(2n+1)$. The first case to study is the one with five flavors. Indeed, for $\SU(N)$ with a single antisymmetric, five fundamentals and $N+1$ antifundamentals, the deconfinement gives a simple dual theory with gauge group $\SU(2)\times\SU(2)$ \cite{Pouliot:1995me,Terning:1997jj}, and if the superpotential contains a baryonic operator there is also a dual description in terms of symplectic SQCD \cite{Amariti:2025jhn}. One can ask if similar simplifications are possible in the presence of an antisymmetric flavor.
Theories with more flavors appear also in connection with supersymmetry enhancement, that could be studied from the dual descriptions. In \cite{Zafrir:2019hps} it was proposed that $\SU(2n+2)$ with an antisymmetric flavor, $2n+3$ fundamental flavors and a superpotential of the form $W=\Qt\At AQ$ flows to the $\mathcal N=2$ SCFTs of the family $R_{(2,2n+1)}$, together with free fields. For $n=1$ this is $\SU(4)$ with five flavors, and the interacting theory is the rank one SCFT with $E_6$ global symmetry.
Another possibility in 3d is to turn on real masses for the antisymmetrics. In this case we expect other dualities, that involve $\SU(N)$ SQCD with Chern--Simons terms. Moreover, one could derive the 3d dualities directly, without starting from the 4d dualities, by deconfining the antisymmetrics in 3d as it was done for the confining theories with gauge group $\SU(N)$ and rank-two tensors \cite{Amariti:2024symmetric,Amariti:2025ranktwo}. This would be an independent check of the monopole superpotentials.
The self-dualities discussed here can also be studied in 2d by reducing the 4d theories on $S^2$ with a topological twist, as done in \cite{Amariti:2025zoo} for theories with antisymmetric matter. It would be interesting to understand whether the global symmetry enhancements have a counterpart in 2d $\mathcal N=(0,2)$ theories.

\section*{Acknowledgments}

This work has been supported in part by the Italian Ministero dell'Istruzione, Universit\`a e Ricerca (MIUR), in part by Istituto Nazionale di Fisica Nucleare (INFN) through the ``Gauge Theories, Strings, Supergravity'' (GSS) research project.
\\

ChatGPT and Claude were used in the preparation of this work and in double-checking the calculations, and the author takes full responsibility for its content. The author is grateful to Anthropic for providing access to Claude through its Team plan for scientists.
\appendix

\section{Derivation of the duality in Figure \ref{fig:aux}}
\label{app:quiver}

The derivation of the duality in Figure \ref{fig:aux} consists of two steps. We first establish, by induction on $m$, an auxiliary duality that relates a symplectic theory with an antisymmetric to a quiver with a symplectic node of lower rank. We then use this duality to prove the equivalence in Figure \ref{fig:aux}, again by induction on $m$. The strategy is analogous to the one used in \cite{Benvenuti:2024kfz} for the star-triangle duality, but here we work directly with the quiver, whose matter fields are ordinary fundamentals and bifundamentals. Besides IP duality we use Seiberg duality for $\SU(2)$ with eight doublets and the confinement of $\SU(2)$ with four doublets and with six doublets.

\subsection{The auxiliary duality}
\label{app:auxdual}

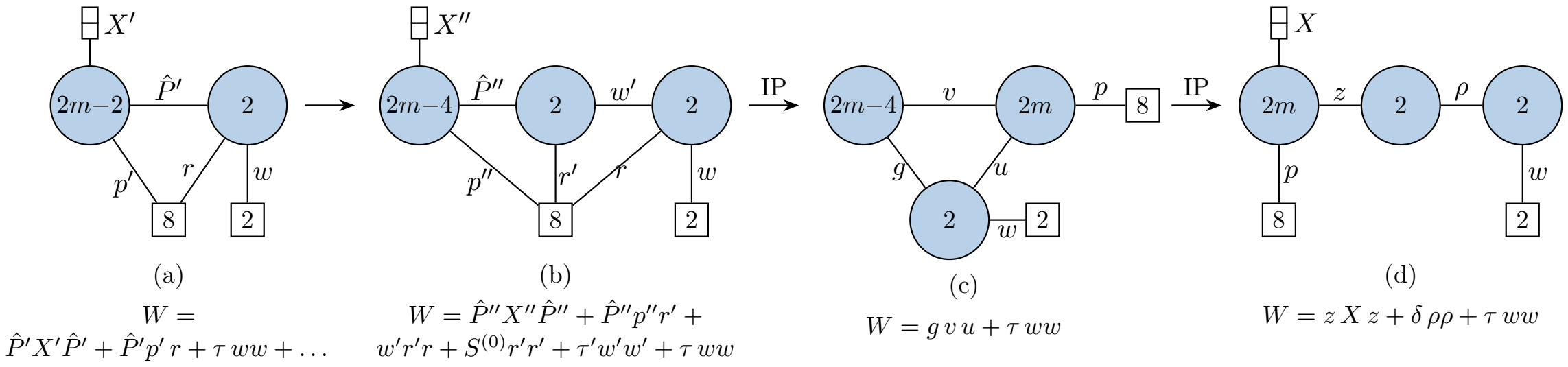
\begin{figure}[tb]
\centering
\begingroup
\tikzset{lb/.append style={font=\normalsize},usp/.append style={font=\small,minimum size=11mm},fl/.append style={font=\small}}
\renewcommand{\W}[4]{\node[anchor=north,text width=#2,align=flush center,font=\small,inner sep=0pt] at (#1) {(#3)\\[3pt]#4};}
\begin{paperdiagram}[\textwidth]
\begin{tikzpicture}
\begin{scope}
\node[usp] (c) at (0,0) {$2m{-}2$};\node[usp] (a) at (2.2,0) {2};\asy{c}{90}{$X'$}{ln}{right}
\node[fl] (f) at (1.1,-1.6) {8};\node[fl] (w) at (2.2,-1.6) {2};
\draw[ln] (c)--node[lb,above]{$\Ph'$}(a);\draw[ln] (f)--node[lb,below left=-2pt]{$p'$}(c);\draw[ln] (f)--node[lb,left=1pt]{$r$}(a);\draw[ln] (w)--node[lb,right]{$w$}(a);
\W{1.1,-2.2}{4.6cm}{a}{$W=\Ph'X'\Ph'+\Ph'p'\,r+\tau\,ww+\dots$}
\end{scope}
\draw[mv] (3,0)--(3.7,0);
\begin{scope}[shift={(4.6,0)}]
\node[usp] (c) at (0,0) {$2m{-}4$};\node[usp] (b) at (1.9,0) {2};\node[usp] (a) at (3.8,0) {2};\asy{c}{90}{$X''$}{ln}{right}
\node[fl] (f) at (1.9,-1.6) {8};\node[fl] (w) at (3.8,-1.6) {2};
\draw[ln] (c)--node[lb,above]{$\Ph''$}(b);\draw[ln] (b)--node[lb,above]{$w'$}(a);\draw[ln] (f)--node[lb,below left=-2pt]{$p''$}(c);\draw[ln] (f)--node[lb,right=-1pt]{$r'$}(b);\draw[ln] (f)--node[lb,below right=-3pt]{$r$}(a);\draw[ln] (w)--node[lb,right]{$w$}(a);
\W{1.9,-2.2}{5cm}{b}{$W=\Ph''X''\Ph''+\Ph''p''r'+w'r'r+S^{(0)}r'r'+\tau'w'w'+\tau\,ww$}
\end{scope}
\draw[mv] (9.2,0)--node[above,font=\small]{IP}(9.9,0);
\begin{scope}[shift={(10.8,0)}]
\node[usp] (c) at (0,0) {$2m{-}4$};\node[usp] (g) at (2.4,0) {$2m$};\node[usp] (a) at (1.2,-1.6) {2};
\node[fl] (p) at (3.9,0) {8};\node[fl] (w) at (2.5,-1.6) {2};
\draw[ln] (c)--node[lb,above]{$v$}(g);\draw[ln] (c)--node[lb,below left=-2pt]{$g$}(a);\draw[ln] (g)--node[lb,below right=-2pt]{$u$}(a);\draw[ln] (g)--node[lb,above]{$p$}(p);\draw[ln] (a)--node[lb,below]{$w$}(w);
\W{1.4,-2.35}{4cm}{c}{$W=g\,v\,u+\tau\,ww$}
\end{scope}
\draw[mv] (15.1,0)--node[above,font=\small]{IP}(15.8,0);
\begin{scope}[shift={(16.6,0)}]
\node[usp] (g) at (0,0) {$2m$};\node[usp] (d) at (1.7,0) {2};\node[usp] (a) at (3.4,0) {2};\asy{g}{90}{$X$}{ln}{right}
\node[fl] (p) at (0,-1.6) {8};\node[fl] (w) at (3.4,-1.6) {2};
\draw[ln] (g)--node[lb,above]{$z$}(d);\draw[ln] (d)--node[lb,above]{$\rho$}(a);\draw[ln] (p)--node[lb,right]{$p$}(g);\draw[ln] (w)--node[lb,right]{$w$}(a);
\W{1.7,-2.2}{4.2cm}{d}{$W=z\,X\,z+\delta\,\rho\rho+\tau\,ww$}
\end{scope}
\end{tikzpicture}
\end{paperdiagram}%
\endgroup
\caption{Derivation of the auxiliary duality. The step from (a) to (b) uses the inductive hypothesis. The dots in (a) are the terms with the singlets in \eqref{eq:Wappaux}. In (d) the last $\SU(2)$ node has four doublets, and it confines with a quantum deformed moduli space. The vev of $\rho\,w$ breaks completely the $\SU(2)$ node in the middle, and only $\USp(2m)$ is left.}
\label{fig:appaux}
\end{figure}

Let us first derive a dual description of $\USp(2m)$ with an antisymmetric $X$ (including its trace), eight fundamentals $p$ and two fundamentals $\Ph$, with $W=\Ph X\Ph$. We will show that this theory is equivalent to the quiver in Figure \ref{fig:appaux}(a), with superpotential

\begin{equation}
\label{eq:Wappaux}
W=\Ph'X'\Ph'+\Ph'p'\,r+\tau\,ww+\sum_{j=0}^{m-2}S^{(j)}\,p'X'^{\,m-2-j}p'\,,
\end{equation}

The map of the mesons is

\begin{equation}
\label{eq:mapappaux}
\Ph\,p\leftrightarrow w\,r\,,\qquad pX^jp\leftrightarrow S^{(j)}\quad(0\le j\le m-2)\,,\qquad pX^{m-1}p\leftrightarrow r\,r\,.
\end{equation}

For $m\geq3$ the last entry requires a quantum correction, that we discuss in section \ref{app:quantummap}. We prove this duality by induction on $m$. For $m=1$ the symplectic node of the quiver is absent and the two theories coincide, with $r=p$, $w=\Ph$ and $\tau=X$. For $m\geq2$ we assume that the duality holds at rank $m-1$ and start from the quiver in (a).

To go from (a) to (b) we use the inductive hypothesis to dualize the $\USp(2m-2)$ node. The $\SU(2)$ symmetry acting on $\Ph'$ is gauged, so $w'$ is a bifundamental of the two $\SU(2)$ gauge groups. By \eqref{eq:mapappaux} the coupling $\Ph'p'r$ becomes $w'r'r$, while the term $S^{(0)}p'X'^{m-2}p'$ becomes $S^{(0)}r'r'$. For $1\leq j\leq m-2$ the mesons $p'X'^{m-2-j}p'$ are mapped to singlets that are massive with $S^{(j)}$. Integrating out these pairs identifies $S^{(j)}$ with $p''X''^{\,j-1}p''$, up to a sign, and we obtain the superpotential in (b).

The middle $\SU(2)$ node in (b) has $2m+6$ doublets. By IP duality we obtain the $\USp(2m)$ node in (c), with dual quarks $(v,p,u)$ of $(\Ph'',r',w')$. The meson $g=\Ph''w'$ remains in the theory, while the other mesons are massive with $X''$, $p''$, $r$, $S^{(0)}$ and $\tau'$. Integrating them out gives the identifications $X''=vv$, $p''=vp$, $r=up$, $S^{(0)}=pp$ and $\tau'=uu$, up to normalization. The superpotential is $W=gvu+\tau\,ww$.

For $m=2$ the $\USp(2m-4)$ node is absent. The $\SU(2)$ node in (c) has six doublets, $u$ and $w$, and it confines. The meson $ww$ is massive with $\tau$, and we obtain the $\USp(4)$ theory with $X=uu$, $\Ph=uw$ and $W=\Ph X\Ph$.

For $m\geq3$ we apply IP duality to the $\USp(2m-4)$ node, that has $2m+2$ fundamentals $(v,g)$. This gives the $\SU(2)$ node in the middle of (d), with dual quarks $(z,\rho)$. The mesons $X=vv$ and $\delta=gg$ are light, while $vg$ is massive with $u$, that is mapped to $z\rho$. At this point the last $\SU(2)$ node has only the four doublets $\rho$ and $w$. Its moduli space is deformed by the quantum corrections \cite{Seiberg:1994bz}, with

\begin{equation}
\label{eq:deformed}
\det\rho\,\det w-\det(\rho\,w)=\Lambda^4\,.
\end{equation}

The singlets $\delta$ and $\tau$ set $\det\rho=\det w=0$, so that $\rho\,w$ has a vev of rank two. This breaks the other $\SU(2)$ gauge group completely and identifies it with the flavor symmetry of $w$. The same mechanism was used in \cite{Amariti:2023wts}, where the confinement of a symplectic node with a quantum deformed moduli space breaks a unitary one. At the level of the superconformal index this Higgsing corresponds to a pinching of the integration contour \cite{Spiridonov:2014chiral,Amariti:2023wts}. The field $z$ becomes the pair of fundamentals $\Ph=z\rho w$, and we are left with $\USp(2m)$ with $X$, $p$, $\Ph$ and $W=\Ph X\Ph$.

We can now read the map \eqref{eq:mapappaux} from these steps. We have $wr=wup=\Ph p$ and $S^{(0)}=pp$. For $1\leq j\leq m-2$ the map is $S^{(j)}=p''X''^{\,j-1}p''=pX^jp$. For $m=2$ the last entry follows from $r=up$ and $X=uu$. For $m\geq3$ instead we have $r=z\rho p$, and classically $rr$ is proportional to $\det\rho$, that vanishes by the equation of motion of $\delta$. We now explain how this relation is modified by the quantum corrections.

\subsection{Quantum correction to the meson map}
\label{app:quantummap}

Consider $\SU(2)$ with $2F$ doublets $V_I$, mesons $\mathcal M_{IJ}=V_IV_J$ and superpotential $W=\frac12m_{IJ}\mathcal M_{IJ}$. For a nonsingular mass matrix the meson vevs are \cite{Intriligator:1995ne}
\[
\mathcal M=\pm(\Lambda^{6-F}\Pf m)^{1/2}m^{-1}\,.
\]
In both vacua they satisfy

\begin{equation}
\label{eq:MM}
\mathcal M_{IJ}\mathcal M_{KL}-\mathcal M_{IK}\mathcal M_{JL}+\mathcal M_{IL}\mathcal M_{JK}=\pm\Lambda^{6-F}\,\Pf\,m_{\overline{IJKL}}\,,
\end{equation}

where $m_{\overline{IJKL}}$ is obtained from $m$ by removing the rows and columns $I,J,K,L$. The sign is fixed by the permutation that brings $I,J,K,L$, in this order, to the first four positions, preserving the order of the remaining indices. For $F=2$ this is the constraint of the quantum deformed moduli space. The left hand side vanishes classically, and its quantum correction is needed to reproduce the chiral ring on the dual side \cite{Seiberg:1994pq,Intriligator:1995ne,Kutasov:1995ss}. See also \cite{Bajeot:2022lah} for the role of such quantum relations in tensor deconfinement.

The relation can be derived directly from the theory with four doublets. Let us consider $(I,J,K,L)=(1,2,3,4)$ and integrate out the other $2F-4$ doublets. The matching of the holomorphic scales gives

\[
\Lambda_{\mathrm{low}}^4=\Lambda^{6-F}\,\Pf\,m_{\overline{1234}}\,.
\]

The induced mass term for the four remaining doublets does not modify the quantum constraint. Since \eqref{eq:MM} is a polynomial relation in the mesons and in the masses, it can be continued holomorphically to singular values of the complementary mass matrix. In the applications below we can first take the other gauge groups to be weakly coupled and treat the masses as background chiral superfields. The same relation can then be used when these fields are dynamical.

For $m\geq3$ we apply \eqref{eq:MM} to the middle $\SU(2)$ node of Figure \ref{fig:appaux}(d). Its $2m+2$ doublets are $z$ and $\rho$, with masses $X$ for $zz$ and $\delta$ for $\rho\rho$. We choose the two doublets $\rho$ and two components $z_M$, $z_N$, where $M,N$ are $\USp(2m)$ indices. Since $\delta$ sets $\det\rho=0$, we find

\begin{equation}
\label{eq:quantum1}
(\rho\,z_M)(\rho\,z_N)=\pm\Lambda^{5-m}\,\Pf X\,(X^{-1})_{MN}\,,
\end{equation}

where the indices of the last $\SU(2)$ node are contracted. Here the powers of $\Lambda$ denote the holomorphic scale factors $\mu^b e^{2\pi i\tau_{\mathrm{hol}}(\mu)}$, with $b$ the one-loop beta function coefficient. For $m=5$ the factor in \eqref{eq:quantum1} is dimensionless. Its value, also for $m>5$, is fixed by the scale matching in the IP duality between (c) and (d).

In powers of $X$ one index of the antisymmetric tensor is raised with the symplectic form. For generic $X$ the resulting matrix has $m$ eigenvalues, each with multiplicity two, and satisfies a polynomial relation of degree $m$, with constant term proportional to $\Pf X$. The relation extends by polynomiality to arbitrary $X$. It follows that $\Pf X\,X^{-1}$, with the appropriate symplectic contractions, is a polynomial of degree $m-1$ in $X$, with coefficient $\pm1$ for $X^{m-1}$ and coefficients given by traces for the lower powers. Equivalently, its entries are, up to signs, the Pfaffians of the corresponding minors of the antisymmetric tensor, and the expression is well defined also for singular $X$.

Contracting \eqref{eq:quantum1} with two fields $p$ gives $rr$ as $pX^{m-1}p$ with a nonzero coefficient, plus mesons of lower degree multiplied by traces of $X$. The map in \eqref{eq:mapappaux} is understood in this basis of mesons, as are the maps in \eqref{eq:WTS} and \eqref{eq:mapQ}. If a meson and all the mesons of lower degree with the same flavor indices are flipped, the additional terms can be absorbed in an invertible redefinition of the flippers. This is the case in the induction in section \ref{app:mainind}. For the flip of $t$ in \eqref{eq:Esinglets}, instead, the mesons $(M_j)_{44}$ with $j<n-1$ are not flipped, and we must use the full combination that follows from the contraction of the two epsilon tensors.

\subsection{Derivation of the duality in Figure \ref{fig:aux}}
\label{app:mainind}

\begin{figure}[tb]
\centering
\begingroup
\tikzset{lb/.append style={font=\normalsize},usp/.append style={font=\small,minimum size=11mm},fl/.append style={font=\small}}
\renewcommand{\W}[4]{\node[anchor=north,text width=#2,align=flush center,font=\small,inner sep=0pt] at (#1) {(#3)\\[3pt]#4};}
\begin{paperdiagram}[\textwidth]
\begin{tikzpicture}
\begin{scope}
\node[usp] (r) at (0,0) {$2m$};\node[usp] (a) at (2.2,0) {2};\asy{r}{90}{$X$}{ln}{right}
\node[fl] (R) at (0,-1.6) {4};\node[fl] (L) at (1.1,-1.6) {4};\node[fl] (k) at (2.2,-1.6) {2};
\draw[ln] (r)--node[lb,above]{$h$}(a);\draw[ln] (L)--node[lb,right=0pt,pos=.62]{$\eta$}(r);\draw[ln] (L)--node[lb,left=0pt,pos=.62]{$\ell$}(a);\draw[ln] (R)--node[lb,left]{$q_R$}(r);\draw[ln] (k)--node[lb,right]{$k$}(a);
\W{1.1,-2.2}{4cm}{a}{$W=h\,X\,h+h\,\eta\,\ell+\dots$}
\end{scope}
\draw[mv] (3,0)--(3.7,0);
\begin{scope}[shift={(4.6,0)}]
\node[usp] (c) at (0,0) {$2m{-}2$};\node[usp] (b) at (1.9,0) {2};\node[usp] (a) at (3.8,0) {2};\asy{c}{115}{$X'$}{ln}{left}
\node[fl] (L) at (1.9,-1.6) {4};\node[fl] (R) at (.95,1.4) {4};\node[fl] (k) at (3.8,-1.6) {2};
\draw[ln] (c)--node[lb,above]{$\Ph'$}(b);\draw[ln] (b)--node[lb,above]{$w$}(a);\draw[ln] (L)--node[lb,below left=-2pt]{$q_L'$}(c);\draw[ln] (L)--node[lb,right=-1pt]{$r_L$}(b);\draw[ln] (L)--node[lb,below right=-3pt]{$\ell$}(a);
\draw[ln] (R)--node[lb,right=0pt,pos=.35]{$\eta_R'$}(c);\draw[ln] (R)--node[lb,above right=-2pt]{$r_R$}(b);\draw[ln] (k)--node[lb,right]{$k$}(a);
\W{1.9,-2.2}{5cm}{b}{$W=\Ph'X'\Ph'+\Ph'q_L'\,r_L+\Ph'\eta_R'\,r_R+w\,r_L\,\ell+\dots$}
\end{scope}
\draw[mv] (9.2,0)--node[above,font=\small]{Seiberg}node[below,font=\small]{and IP}(10.3,0);
\begin{scope}[shift={(11.9,0)}]
\node[usp] (l) at (0,0) {$2m{-}2$};\node[usp] (r) at (2.6,0) {$2m{-}2$};\node[usp] (a) at (1.3,-1.5) {2};
\node[fl] (L) at (-.7,-1.5) {4};\node[fl] (R) at (3.3,-1.5) {4};\node[fl] (k) at (1.3,-2.75) {2};
\draw[ln] (l)--node[lb,above]{$\varphi'$}(r);\draw[ln] (l)--node[lb,right=1pt,pos=.35]{$\chi_L'$}(a);\draw[ln] (r)--node[lb,left=1pt,pos=.35]{$\chi_R'$}(a);
\draw[ln] (L)--node[lb,left]{$q_L'$}(l);\draw[ln] (R)--node[lb,right]{$q_R'$}(r);\draw[ln] (L)--node[lb,below]{$\tilde\ell$}(a);\draw[ln] (R)--node[lb,below]{$N$}(a);\draw[ln] (k)--node[lb,right]{$\tilde k$}(a);
\W{1.3,-3.2}{5.6cm}{c}{$W=\varphi'\chi_L'\chi_R'+\tilde\ell\,q_L'\chi_L'+N\,q_R'\chi_R'+\dots$}
\end{scope}
\draw[mv] (15.9,0)--node[above,font=\small]{induction}(17.3,0);
\begin{scope}[shift={(19.2,0)}]
\node[usp] (u) at (0,0) {$2m{-}2$};\node[usp] (a) at (0,-1.7) {2};\asy{u}{90}{$X'$}{ln}{right}
\node[fl] (L) at (-1.6,-.85) {4};\node[fl] (R) at (1.6,-.85) {4};\node[fl] (k) at (1.3,-1.7) {2};
\draw[ln] (u)--node[lb,right=-1pt]{$\Ph'$}(a);\draw[ln] (L)--node[lb,above]{$p_L'$}(u);\draw[ln] (R)--node[lb,above]{$p_R'$}(u);\draw[ln] (L)--node[lb,below]{$\tilde\ell$}(a);\draw[ln] (R)--node[lb,left=3pt,pos=.45]{$N$}(a);\draw[ln] (k)--node[lb,below]{$\tilde k$}(a);
\W{0,-2.5}{4.6cm}{d}{$W=\Ph'X'\Ph'+\Ph'p_L'\tilde\ell+\Ph'p_R'N+\dots$}
\end{scope}
\end{tikzpicture}
\end{paperdiagram}%
\endgroup
\caption{The inductive step for the duality in Figure \ref{fig:aux}. The theory (a) is obtained from the quiver in Figure \ref{fig:aux} by IP duality on the node $L$. In (c) we find the same quiver with rank $m-1$, where the $\SU(2)$ symmetry is gauged, and (d) is obtained by using the duality of Figure \ref{fig:aux} at this rank.}
\label{fig:appind}
\end{figure}
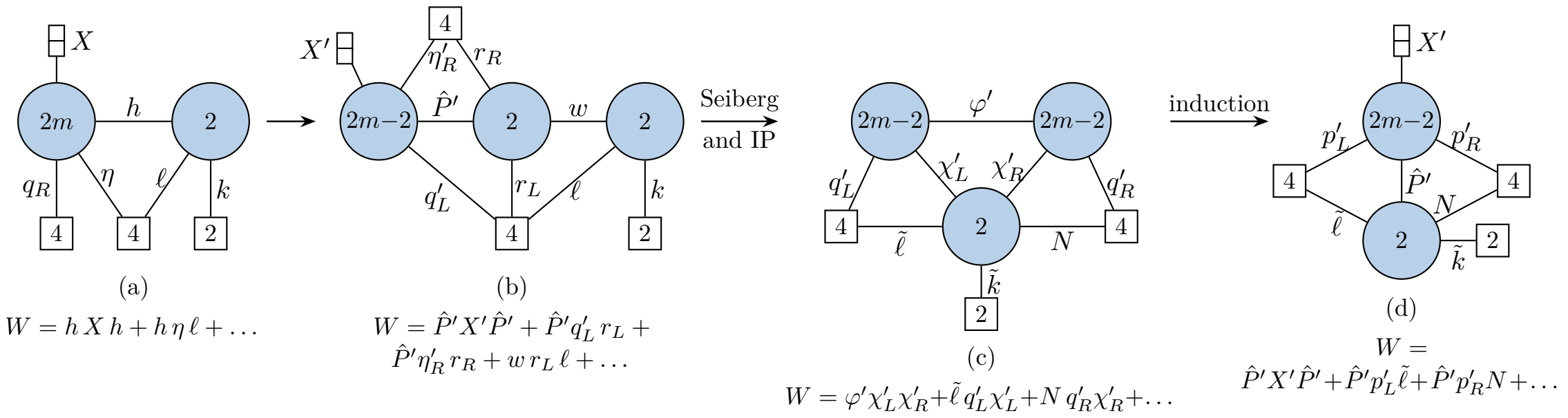

We now use the auxiliary duality to prove the equivalence between the two-node quiver and the symplectic theory of \eqref{eq:WTS}. We start by applying IP duality to node $L$ of the quiver in Figure \ref{fig:aux}. It has $2m+6$ fundamentals and its dual gauge group is $\SU(2)$, as in Figure \ref{fig:appind}(a). The dual quarks of $(\varphi,q_L,\chi_L)$ are $(h,\ell,k)$. The meson $\varphi\chi_L$ is massive with $\chi_R$, and the light mesons are $X=\varphi\varphi$, $\eta=\varphi q_L$ and the singlets $S_L^{(0)}=q_Lq_L$, $y=q_L\chi_L$ and $s=\chi_L\chi_L$. The superpotential is

\begin{equation}
\label{eq:Wind1}
W=h\,X\,h+h\,\eta\,\ell+S_L^{(0)}\,\ell\,\ell+y\,\ell\,k+s\,k\,k\,.
\end{equation}

Node $R$ now has the antisymmetric $X$, eight fundamentals $(\eta,q_R)$ and two fundamentals $h$, so we can apply the auxiliary duality of section \ref{app:auxdual}, with the $\SU(2)$ symmetry of $h$ gauged.

In going from (a) to (b) we apply this duality, denoting by $p'=(q_L',\eta_R')$ and $r=(r_L,r_R)$ the fields that correspond to $p=(\eta,q_R)$. The coupling $h\eta\ell$ becomes $wr_L\ell$, by \eqref{eq:mapappaux}. We denote by $S_{LL}^{(j)}$, $S_{LR}^{(j)}$ and $S_{RR}^{(j)}$ the components of $S^{(j)}$.

To obtain (c) we first apply Seiberg duality to the $\SU(2)$ node on the right, with quarks $(w,k)$ and antiquarks $\ell$. We denote the dual quarks by $\tilde w$, $\tilde k$ and $\tilde\ell$. The mesons are massive with $r_L$ and $y$, and in their couplings we replace $r_L$ by $\tilde w\tilde\ell$. The baryons $ww$, $kk$ and $\ell\ell$ become $\tilde k\tilde k$, $\tilde w\tilde w$ and $\tilde\ell\tilde\ell$, respectively. In particular, $s$ now couples to $\tilde w\tilde w$.

For $m=1$ the auxiliary duality is trivial and the $\USp(2m-2)$ node is absent. After Seiberg duality the $\SU(2)$ node in the middle has six doublets, $r_R$ and $\tilde w$, and it confines. The meson $\tilde w\tilde w$ is massive with $s$, and the mesons $K=r_Rr_R$ and $N=r_R\tilde w$ couple as $KNN$ in the confining superpotential. Together with the terms $S_L^{(0)}\tilde\ell\tilde\ell$ and $\tau\tilde k\tilde k$ this gives \eqref{eq:WTS} at $m=1$, with $p_L=\tilde\ell$, $p_R=N$, $\Ph=\tilde k$ and $X=\tau$. This establishes the starting point of the induction.

For $m\geq2$ the middle $\SU(2)$ node has $2m+4$ doublets $(\Ph',r_R,\tilde w)$, and applying IP duality to it gives $\USp(2m-2)$. The dual quarks are $(\varphi',q_R',\chi_R')$, and the light mesons are $\chi_L'=\Ph'\tilde w$, $N=r_R\tilde w$ and $K=r_Rr_R$. The other mesons are massive with $X'$, $\eta_R'$ and $s$. We thus have $X'=\varphi'\varphi'$ and $\eta_R'=\varphi'q_R'$.

In Figure \ref{fig:appind}(c) we recognize the quiver of Figure \ref{fig:aux} at rank $m-1$, with its $\SU(2)$ flavor symmetry gauged. The superpotential, including the couplings to the extra fields, is

\begin{equation}
\label{eq:Wind2}
\begin{aligned}
W={}&\varphi'\chi_L'\chi_R'+\tilde\ell\,q_L'\chi_L'+N\,q_R'\chi_R'+K\,q_R'q_R'+\tau\,\tilde k\,\tilde k+S_L^{(0)}\,\tilde\ell\,\tilde\ell\\
&+\sum_{j=0}^{m-2}\Big[S_{LL}^{(j)}\,q_L'(\varphi'\varphi')^{m-2-j}q_L'+S_{LR}^{(j)}\,q_L'\varphi'(\varphi'\varphi')^{m-2-j}q_R'+S_{RR}^{(j)}\,q_R'(\varphi'\varphi')^{m-1-j}q_R'\Big]\,.
\end{aligned}
\end{equation}

We use the inductive hypothesis on this quiver and obtain (d). By \eqref{eq:mapQ} the mesons $q_L'(\varphi'\varphi')^jq_L'$ and $q_R'(\varphi'\varphi')^jq_R'$, with $0\leq j\leq m-2$, are elementary singlets in the dual theory. These are all massive: the first set pairs with the $S_{LL}^{(j)}$, and the second one with $K$ and the $S_{RR}^{(j)}$ for $j\geq1$. Only $S_{RR}^{(0)}$ is left. It couples to $q_R'(\varphi'\varphi')^{m-1}q_R'$, that by the characteristic equation is classically a combination of the mesons of lower degree multiplied by traces. Those terms can be absorbed in the massive singlets, as discussed in section \ref{app:quantummap}. A quantum correction gives the coupling $S_{RR}^{(0)}NN$, and the resulting superpotential is

\begin{equation}
\label{eq:Wind3}
\begin{aligned}
W={}&\Ph'X'\Ph'+\Ph'p_L'\,\tilde\ell+\Ph'p_R'\,N+\tau\,\tilde k\,\tilde k+S_L^{(0)}\,\tilde\ell\,\tilde\ell+S_{RR}^{(0)}\,NN\\
&+\sum_{j=0}^{m-2}S_{LR}^{(j)}\,p_L'X'^{\,m-2-j}p_R'\,.
\end{aligned}
\end{equation}

To derive the coupling $S_{RR}^{(0)}NN$, let us go back to the description just before the IP duality on the middle node in step (c). The operator coupled to $S_{RR}^{(0)}$ is $\eta_R'X'^{\,m-2}\eta_R'$. Applying the auxiliary duality at rank $m-1$ to the node on the left maps this operator to $r_R'r_R'$, modulo the mesons of lower degree already discussed. The middle $\SU(2)$ node in this description has the eight doublets $w'$, $\tilde w$ and $r_R$, with

\begin{equation}
W=w'\,r_R'\,r_R+w'\,r_L'\,\tilde w\,\tilde\ell+\tau'\,w'w'+s\,\tilde w\,\tilde w+\dots\,.
\end{equation}

We apply Seiberg duality to this node, with quarks $(w',\tilde w)$ and antiquarks $r_R$, denoting the dual quarks by $\hat w'$, $\hat w$ and $\hat r_R$. The mesons $w'r_R$ are massive with $r_R'$, and we obtain

\begin{equation}
W=N\,\hat w\,\hat r_R+(r_L'\,\tilde\ell)\,\hat w\,\hat w'+\tau'\,\hat w\,\hat w+s\,\hat w'\hat w'+\dots\,,\qquad r_R'=\hat w'\,\hat r_R\,,\qquad N=r_R\,\tilde w\,.
\end{equation}

We now apply \eqref{eq:MM} with $F=4$, choosing the two fields $\hat w'$ and two components of $\hat r_R$ with flavor indices $a,b$. The complementary fields are the two $\hat w$ and the other two components of $\hat r_R$. In their mass matrix the $\hat w\hat w$ term has coefficient $\tau'$, but there is no $\hat r_R\hat r_R$ mass term, so that only products of two components of $N$ contribute to the Pfaffian. Since $s$ sets $\hat w'\hat w'=0$, we find

\begin{equation}
\label{eq:quantum2}
r_{R,a}'\,r_{R,b}'=\pm\tfrac12\Lambda^2\,\epsilon_{abcd}\,N_cN_d\,,
\end{equation}

which gives the required coupling in \eqref{eq:Wind3}.

The last step is to use the auxiliary duality in the opposite direction. The superpotential \eqref{eq:Wind3} is precisely \eqref{eq:Wappaux} with $p'=(p_L',p_R')$, $r=(\tilde\ell,N)$ and $w=\tilde k$, except that the components $S_{LL}^{(j)}$ and $S_{RR}^{(j)}$ are absent. On the other side of the auxiliary duality the corresponding operators $p_LX^jp_L$ and $p_RX^jp_R$, with $0\leq j\leq m-2$, are then flipped by $12(m-1)$ singlets. The remaining couplings $S_L^{(0)}\tilde\ell\tilde\ell$ and $S_{RR}^{(0)}NN$ flip $p_LX^{m-1}p_L$ and $p_RX^{m-1}p_R$, by \eqref{eq:mapappaux}. This gives $\USp(2m)$ with $12m$ singlets and the superpotential \eqref{eq:WTS}.

The meson map \eqref{eq:mapQ} follows from the same identifications. For example, after the first IP duality $q_L(\varphi\varphi)^jq_L$ with $j\geq1$ is $\eta X^{j-1}\eta$, while the mixed meson $q_L\varphi(\varphi\varphi)^jq_R$ is $\eta X^jq_R$. The latter maps to $S_{LR}^{(j)}$ for $j\leq m-2$ and to $r_Lr_R=\tilde\ell N$ for $j=m-1$, and hence to $p_LX^jp_R$. The mesons $q_L\chi_L$ and $q_R\chi_R$ become $\tilde\ell\tilde k$ and $N\tilde k$ before the last step, and then $\Ph p_L$ and $\Ph p_R$.

Let us finally consider the operators $\Tr(\varphi\varphi)^j$ in \eqref{eq:mapQ}. In the two theories of Figure \ref{fig:aux} we can choose a non-anomalous $R$-symmetry under which $\varphi$ and $X$ have vanishing charge, $q_L,q_R,p_L,p_R$ have charge $\frac12$ and all the other fields have charge one. The only gauge invariants with vanishing $R$-charge are then generated by the traces of powers of $\varphi\varphi$ and of $X$, respectively. The abelian charges fix the total degree in $X$ to be $j$. For $1\leq j\leq m$ there is only one independent generator of each degree in the two theories. We can then identify $\Tr(\varphi\varphi)^j$ with $\Tr X^j$, up to a normalization and the addition of products of traces of lower degree.

\section{Integral identities in 3d}
\label{app:identities}

In this appendix we obtain the identities between the partition functions that correspond to the first flows of sections \ref{sec:3d-even} and \ref{sec:3d-odd}, and we explain how they follow from the 4d ones. The partition function on the squashed sphere $S^3_b$ \cite{Kapustin:2009kz,Hama:2011ea} is expressed in terms of the hyperbolic gamma function
\begin{equation}
\label{eq:Gammah}
\Gamma_h(z)=\prod_{j,k=0}^\infty\frac{(j+1)\,\omega_1+(k+1)\,\omega_2-z}{j\,\omega_1+k\,\omega_2+z}\,,\qquad\omega_1=ib\,,\quad\omega_2=\frac ib\,,\quad\omega=\frac{\omega_1+\omega_2}2\,,
\end{equation}
where the infinite product is regularized such that $\Gamma_h(z)\,\Gamma_h(2\omega-z)=1$. We use the shortcuts $\Gamma_h(z_1,z_2)=\Gamma_h(z_1)\Gamma_h(z_2)$ and $\Gamma_h(\pm z)=\Gamma_h(z)\Gamma_h(-z)$. We denote by $\mu_i$, $\nu_i$, $\tau_A$ and $\tau_{\At}$ the mass parameters of $Q_i$, $\Qt_i$, $A$ and $\At$ entering the arguments of the hyperbolic gamma functions. For a field of $R$-charge $r$ the mass parameter is $\omega r$ plus the real mass associated to the other global symmetries.

We begin with $\SU(2n)$, and we consider the two theories in Figure \ref{fig:flow3d}. The partition function of the electric theory is
\begin{equation}
\label{eq:Zel}
\begin{aligned}
Z_{\SU(2n)}(\vec\mu;\vec\nu;\tau_A;\tau_{\At})={}&\frac1{(2n)!}\int\prod_{i=1}^{2n-1}d\sigma_i\,\prod_{i<j}\frac{\Gamma_h(\tau_A+\sigma_i+\sigma_j,\,\tau_{\At}-\sigma_i-\sigma_j)}{\Gamma_h(\pm(\sigma_i-\sigma_j))}\\
&\times\prod_{i=1}^{2n}\prod_{a}\Gamma_h(\mu_a+\sigma_i,\,\nu_a-\sigma_i)\,,
\end{aligned}
\end{equation}
with $\sum_i\sigma_i=0$. For the dual theory we denote by $\sigma_i$ and $\rho_i$ the variables of the two $\U(n)$ factors, by $\vec\mu$ and $\vec\nu$ the masses of the quarks that are charged under the first one and by $\vec\mu'$ and $\vec\nu'$ the masses of the quarks that are charged under the second one. We have
\begin{equation}
\label{eq:Zdual}
\begin{aligned}
Z_{\mathrm S(\U(n)\times\U(n))}&(\vec\mu;\vec\nu;\vec\mu';\vec\nu';\tau_A;\tau_{\At})=\frac1{(n!)^2}\int\prod_{i=1}^nd\sigma_i\prod_{i=1}^{n-1}d\rho_i\,\prod_{i<j}\frac1{\Gamma_h(\pm(\sigma_i-\sigma_j),\pm(\rho_i-\rho_j))}\\
&\times\prod_{i,j=1}^n\Gamma_h(\tau_A+\sigma_i+\rho_j,\,\tau_{\At}-\sigma_i-\rho_j)\\
&\times\prod_{i=1}^n\Big[\prod_a\Gamma_h(\mu_a+\sigma_i,\,\nu_a-\sigma_i)\prod_a\Gamma_h(\mu'_a+\rho_i,\,\nu'_a-\rho_i)\Big]\,,
\end{aligned}
\end{equation}
with $\sum_i(\sigma_i+\rho_i)=0$. The gauge group has a single abelian factor, and in general one can add the contribution $e^{-i\pi\eta\sum_i\sigma_i}$ of the corresponding FI parameter $\eta$. In our case the superpotential \eqref{eq:W3d} contains both $T_+$ and $T_-$, that have opposite charge under the topological symmetry. The two linear terms impose $\eta=0$ and the balancing condition
\begin{equation}
\label{eq:BCeven}
(2n-2)(\tau_A+\tau_{\At})+\sum_{a=1}^3(\mu_a+\nu_a)+\mu'+\nu'=4\omega\,,
\end{equation}
where $\mu'$ and $\nu'$ are the masses of the flavor of the second node. There is no balancing condition for the electric theory. The duality corresponds to the identity
\begin{equation}
\label{eq:id3deven}
\begin{aligned}
Z_{\SU(2n)}&(\mu_{1,2,3};\nu_{1,2,3};\tau_A;\tau_{\At})=\prod_{a=2,3}\prod_{j=0}^{n-1}\Gamma_h(\mu_1+\nu_a+j\tau,\,\mu_a+\nu_1+j\tau)\\
&\times\prod_{l=0}^{n-2}\Gamma_h(\tau_{\At}+\mu_2+\mu_3+l\tau,\,\tau_A+\nu_2+\nu_3+l\tau)\\
&\times\Gamma_h\big((n-1)\tau_A+\mu_2+\mu_3,\,(n-1)\tau_{\At}+\nu_2+\nu_3\big)\\
&\times Z_{\mathrm S(\U(n)\times\U(n))}(\mu_2,\mu_3,\mu_u;\nu_2,\nu_3,\nu_u;\mu_1;\nu_1;\tau_A;\tau_{\At})\,,
\end{aligned}
\end{equation}
where the gamma functions in front of the integral are the singlets of \eqref{eq:W3d}, $\tau=\tau_A+\tau_{\At}$ and the masses of $u$ and $\tilde u$ are
\begin{equation}
\label{eq:massu}
\mu_u=2\omega-(n-1)\tau-\mu_1-\nu_2-\nu_3\,,\qquad\nu_u=2\omega-(n-1)\tau-\nu_1-\mu_2-\mu_3\,.
\end{equation}
These masses satisfy \eqref{eq:BCeven}, and there are $8$ independent parameters, in agreement with the rank of the global symmetry.

We now turn to $\SU(2n+1)$, and we consider the three theories in Figure \ref{fig:flow3dodd}. For the symplectic theory (a) we denote by $m_r$ the masses of the six fields $p$ and by $m_X$ the mass of $X$, while the masses of $\Ph_{1,2}$ are $\omega-\frac12m_X\pm\zeta$, because of the superpotential $W=\Ph_1X\Ph_2$. The partition function is
\begin{equation}
\label{eq:Zusp}
\begin{aligned}
Z_{\USp(2n)}(\vec m;m_X,\zeta)={}&\frac{\Gamma_h(m_X)^n}{2^nn!}\int\prod_{i=1}^nd\sigma_i\,\prod_{i<j}\frac{\Gamma_h(m_X\pm\sigma_i\pm\sigma_j)}{\Gamma_h(\pm\sigma_i\pm\sigma_j)}\\
&\times\prod_{i=1}^n\frac{\Gamma_h(\omega-\frac12m_X\pm\zeta\pm\sigma_i)}{\Gamma_h(\pm2\sigma_i)}\prod_r\Gamma_h(m_r\pm\sigma_i)\,,
\end{aligned}
\end{equation}
and it is manifestly invariant under $W(A_5\times A_1)$. The identity between (a) and (b) is
\begin{equation}
\label{eq:idb}
\begin{aligned}
Z_{\USp(2n)}(\vec m;m_X,\zeta)={}&\prod_{i=1}^2\prod_{k=1}^4\prod_{j=0}^{n-1}\Gamma_h(2\omega-\mu_i-\nu_k-j\,m_X)\prod_{i=1}^2\Gamma_h(2\omega-n\tau_A-\mu_i)\\
&\times\prod_{k=1}^4\Gamma_h(2\omega-n\tau_{\At}-\nu_k)\;Z_{\SU(2n+1)}(\mu_{1,2};\nu_{1,\dots,4};\tau_A;\tau_{\At})\,,
\end{aligned}
\end{equation}
where $Z_{\SU(2n+1)}$ is \eqref{eq:Zel} with $2n$ replaced by $2n+1$ and with two fundamentals and four antifundamentals. The gamma functions in front of the integral are the flippers of $M_j$, $B_n$ and $\tilde B_n$. The map between the masses depends on the assignment of the fields $p$. If $m_{1,2}$ correspond to $p_Q$ and $m_{3,\dots,6}$ to $p_T$, and we define $S_T=\sum_{k=3}^6m_k$, the masses are
\begin{equation}
\label{eq:massb}
\begin{gathered}
\tau_A=\frac{(2n-1)\,m_X+S_T+2\zeta-2\omega}{2n+1}\,,\qquad\tau_{\At}=m_X-\tau_A\,,\\
\mu_i=2\omega-\tfrac12\big[(2n-3)\,m_X+S_T+\tau_{\At}\big]-m_i\,,\qquad\nu_k=\tfrac12\big(S_T-\tau_A\big)-m_{k+2}\,.
\end{gathered}
\end{equation}
In the same way, the identity between (a) and (c) is
\begin{equation}
\label{eq:idc}
\begin{aligned}
Z_{\USp(2n)}(\vec m;m_X,\zeta)={}&\prod_{j=0}^{n-1}\Big[\Gamma_h(2\omega-\mu_v-\nu_v-j\,m_X)\prod_{a,c=1}^3\Gamma_h(2\omega-\mu_a-\nu_c-j\,m_X)\Big]\\
&\times\prod_{a=1}^3\Gamma_h(2\omega-\tfrac n2m_X-\mu_a,\,2\omega-\tfrac n2m_X-\nu_a)\\
&\times Z_{\mathrm S(\U(n+1)\times\U(n))}(\vec\mu;\vec\nu;\mu_v;\nu_v;\tfrac12m_X;\tfrac12m_X)\,,
\end{aligned}
\end{equation}
where the last factor is defined as in \eqref{eq:Zdual}, with $n+1$ variables $\sigma_i$, $n$ variables $\rho_i$ and the factor $1/((n+1)!\,n!)$. Here $\mu_v$ and $\nu_v$ are the masses of the flavor of the second node, and we have used the abelian factor of the gauge group to assign the same mass to the two bifundamentals. The masses are
\begin{equation}
\label{eq:massc}
\begin{gathered}
\mu_a=\omega+\zeta-\tfrac{n-1}2m_X-m_a\,,\qquad\nu_a=\omega-\zeta-\tfrac{n-1}2m_X-m_{a+3}\,,\\
\mu_v=\sum_{a=1}^3m_a-\omega-\zeta+\tfrac{n-2}2m_X\,,\qquad\nu_v=\sum_{a=4}^6m_a-\omega+\zeta+\tfrac{n-2}2m_X\,,
\end{gathered}
\end{equation}
with $a=1,2,3$. Also in this case the superpotential contains $T_++T_-$, and the two linear terms impose $\eta=0$ and the balancing condition
\begin{equation}
\label{eq:BCodd}
(2n-1)\,m_X+\sum_{a=1}^3(\mu_a+\nu_a)+\mu_v+\nu_v=4\omega\,,
\end{equation}
that is satisfied by the masses in \eqref{eq:massc}. There is no balancing condition for the theories (a) and (b), and the independent parameters are $8$ as for $\SU(2n)$. The other frames are obtained by permuting the $m_r$ and by $\zeta\to-\zeta$, that leave the left hand side invariant.

We now obtain these identities from the ones between the 4d indices, by the same steps of \cite{Amariti:2018wht}. We first reduce the 4d dualities on a circle of radius $R$. We parametrize the fugacities as $p=e^{2\pi iR\,\omega_1}$ and $q=e^{2\pi iR\,\omega_2}$, while the gauge and the flavor ones are $e^{2\pi iR\,\sigma_i}$ and $e^{2\pi iR\,\mu_a}$, and similarly for the other fields. In the limit $R\to0$ the elliptic gamma functions reduce to the hyperbolic ones \cite{Rains:2006dfy}, with
\begin{equation}
\label{eq:limell}
\Gamma_e\big(e^{2\pi iR\,x}\big)\;\longrightarrow\;e^{-\frac{i\pi}{6R\,\omega_1\omega_2}(x-\omega)}\,\Gamma_h(x)\,.
\end{equation}
The divergent prefactors cancel between the dual theories, because of the matching of the 4d anomalies. The balancing conditions of the indices become
\begin{equation}
\label{eq:KK}
(N-2)(\tau_A+\tau_{\At})+\sum_{i=1}^4(\mu_i+\nu_i)=4\omega
\end{equation}
for $\SU(N)$ and
\begin{equation}
\label{eq:KKodd}
(2n-3)\,m_X+\sum_{r=1}^8m_r=4\omega
\end{equation}
for the symplectic dual of $\SU(2n+1)$, corresponding to \eqref{eq:KKcharges} and \eqref{eq:KKoddcharges}, respectively. They signal the presence of $W_{\rm KK}$.

The second step is the real mass flow. A field with a large real mass is integrated out by using
\begin{equation}
\label{eq:limhyp}
\Gamma_h(x)\sim e^{\mp\frac{i\pi}2(x-\omega)^2}\,,\qquad x\to\pm\infty\,,
\end{equation}
up to a phase that depends only on $b$ and that cancels in the final identities. The duality is preserved if the divergent phases coincide on the two sides, once the integration variables are shifted according to the vacua discussed in section \ref{sec:3d}.

Let us start from $\SU(2n)$. On the circle the self-duality (iv), where the flavors are divided into the groups $(Q_{1,4},\Qt_{2,3})$ and $(Q_{2,3},\Qt_{1,4})$, corresponds to the identity
\begin{equation}
\label{eq:idKKeven}
\begin{aligned}
Z_{\SU(2n)}&(\vec\mu;\vec\nu;\tau_A;\tau_{\At})=\prod_{a=1,4}\prod_{c=2,3}\prod_{j=0}^{n-1}\Gamma_h(\mu_a+\nu_c+j\tau,\,\mu_c+\nu_a+j\tau)\\
&\times\prod_{(a,c)}\Big[\prod_{l=0}^{n-2}\Gamma_h(\tau_{\At}+\mu_a+\mu_c+l\tau,\,\tau_A+\nu_a+\nu_c+l\tau)\\
&\quad\times\Gamma_h\big((n-1)\tau_A+\mu_a+\mu_c,\,(n-1)\tau_{\At}+\nu_a+\nu_c\big)\Big]\,Z_{\SU(2n)}(\vec{\tilde\mu};\vec{\tilde\nu};\tau_A;\tau_{\At})\,,
\end{aligned}
\end{equation}
where $(a,c)=(1,4),(2,3)$ in the second product, and the masses of the dual quarks are
\begin{equation}
\label{eq:massKKeven}
\begin{gathered}
\tilde\mu_{1,4}=\mu_{1,4}+\xi\,,\qquad\tilde\mu_{2,3}=\mu_{2,3}-\xi\,,\qquad\tilde\nu_{1,4}=\nu_{1,4}-\xi\,,\qquad\tilde\nu_{2,3}=\nu_{2,3}+\xi\,,\\
2\xi=2\omega-(n-1)\tau-\mu_1-\mu_4-\nu_2-\nu_3\,.
\end{gathered}
\end{equation}
We then turn on the real masses in \eqref{eq:betaA5}, by shifting $\mu_4\to\mu_4-M$ and $\nu_4\to\nu_4+M$ with $M\to\infty$. In the electric theory the vacuum is at the origin, and the fourth flavor is integrated out. By using \eqref{eq:limhyp} we find the divergent phase $e^{i\pi\phi_e}$, with
\begin{equation}
\label{eq:phieven}
\phi_e=n\,(2M-\mu_4+\nu_4)(2\omega-\mu_4-\nu_4)\,.
\end{equation}
In the dual theory we have $\xi\to\xi+\frac M2$, and the real mass flow is supplemented by a Higgs flow, that corresponds to the shifts
\begin{equation}
\label{eq:shifteven}
\sigma_i\to\sigma_i+\frac M2\,,\qquad\sigma_{n+i}\to\rho_i-\frac M2\,,\qquad i=1,\dots,n\,.
\end{equation}
The gauge group is broken to $\mathrm S(\U(n)\times\U(n))$, and the number of equivalent choices of the $n$ eigenvalues changes the factor $1/(2n)!$ into $1/(n!)^2$. The light fields are the bifundamentals, three flavors charged under the first $\U(n)$ and one flavor charged under the second one. The heavy components of the antisymmetrics and of the vector multiplet, the heavy quarks and the heavy singlets give a phase $e^{i\pi\phi_m}$, and by using \eqref{eq:KK} we find $\phi_m=\phi_e$. The divergent terms then cancel, and with the finite shifts $\sigma_i\to\sigma_i+\xi$ and $\rho_i\to\rho_i-\xi$ we obtain \eqref{eq:id3deven}, with $\mu_u=\mu_4+2\xi$ and $\nu_u=\nu_4-2\xi$. By using \eqref{eq:KK} these are the masses in \eqref{eq:massu}, and they do not depend on the heavy flavor.

For $\SU(2n+1)$ we start from the identity between the symplectic and the unitary theory on the circle, that is
\begin{equation}
\label{eq:idKKodd}
\begin{aligned}
Z_{\USp(2n)}(\vec m;m_X,\zeta)={}&\prod_{i,k=1}^4\prod_{j=0}^{n-1}\Gamma_h(2\omega-\mu_i-\nu_k-j\,m_X)\\
&\times\prod_{i=1}^4\Gamma_h(2\omega-n\tau_A-\mu_i,\,2\omega-n\tau_{\At}-\nu_i)\;Z_{\SU(2n+1)}(\vec\mu;\vec\nu;\tau_A;\tau_{\At})\,,
\end{aligned}
\end{equation}
where now there are eight masses $m_r$, that satisfy \eqref{eq:KKodd}. If we denote by $S_Q$ and $S_T$ the sums of the masses of the four $p_Q$ and of the four $p_T$, we have
\begin{equation}
\label{eq:massKKodd}
\begin{gathered}
\tau_A=\frac{(2n-1)\,m_X+S_T+2\zeta-2\omega}{2n+1}\,,\qquad\tau_{\At}=m_X-\tau_A\,,\\
\mu_i=\tfrac12\big(S_Q-\tau_{\At}\big)-m_{Q,i}\,,\qquad\nu_k=\tfrac12\big(S_T-\tau_A\big)-m_{T,k}\,.
\end{gathered}
\end{equation}
We consider the flow \eqref{eq:betaodd}, and up to a permutation of the $m_r$ we shift the masses of two fundamentals as $m_7\to m_7+M$ and $m_8\to m_8-M$. In the symplectic theory the vacuum is at the origin, and the divergent phase is $e^{i\pi\phi}$ with
\begin{equation}
\label{eq:phiodd}
\phi=n\,(2M+m_7-m_8)(2\omega-m_7-m_8)\,.
\end{equation}
On the unitary side there are two possibilities. If both the fields are in $p_Q$, or both in $p_T$, the sums $S_Q$ and $S_T$ are not modified. In this case two fundamentals, or two antifundamentals, have opposite large masses, the vacuum is at the origin and we obtain \eqref{eq:idb}. If instead $m_7$ is in $p_Q$ and $m_8$ is in $p_T$ also the masses of the antisymmetrics are shifted, with $\tau_A\to\tau_A-\frac M{2n+1}$ and $\tau_{\At}\to\tau_{\At}+\frac M{2n+1}$. The Higgs flow corresponds to
\begin{equation}
\label{eq:shiftodd}
\sigma_i\to\sigma_i-\frac{n\,M}{2n+1}\quad(i=1,\dots,n+1)\,,\qquad\sigma_{n+1+i}\to\rho_i+\frac{(n+1)\,M}{2n+1}\quad(i=1,\dots,n)\,,
\end{equation}
that is compatible with the condition on the trace and leaves the bifundamentals massless. The gauge group is broken to $\mathrm S(\U(n+1)\times\U(n))$, with three light flavors charged under the first factor and one charged under the second one. With a further finite shift, that fixes the masses of the two bifundamentals to $\frac12m_X$, we obtain \eqref{eq:idc}. In both cases the divergent phase of the unitary theory, including the one of the singlets, is equal to \eqref{eq:phiodd} by using \eqref{eq:KKodd}. In all three flows the finite phases also cancel between the two sides, and no Chern--Simons or FI terms are generated.

\providecommand{\href}[2]{#2}\begingroup\raggedright\endgroup
\end{document}